\RequirePackage{fix-cm}
\ifdefined\anonmode
  \ifdefined\noreviewmode
    \documentclass[acmsmall,screen,anonymous,nonacm]{acmart}
  \else
    \documentclass[acmsmall,screen,review,anonymous,nonacm]{acmart}
  \fi
\else
  \documentclass[acmsmall]{acmart}
\fi

\usepackage{array}
\usepackage{colortbl}
\DeclareMathAlphabet{\mathpzc}{OT1}{pzc}{m}{it}
\usepackage{mathpartir}
\usepackage{fontawesome5}
\usepackage{listings}
\usepackage{subcaption}
\usepackage{float}
\usepackage{placeins}
\usepackage{xspace}
\usepackage{enumitem}
\usepackage{tikz}
\usetikzlibrary{patterns,matrix,calc}
\usepackage[para]{footmisc}

\newcommand*{\anonArticle}{an}

\ifdefined\finalmode\newcommand{\acceptchanges}{}\fi
\ifdefined\nonotesmode\providecommand{\acceptchanges}{}\fi
\newif\iflongversion
\longversionfalse
\usepackage{changebar}
\ifdefined\acceptchanges\nochangebars\fi

\newcommand*{\colonequalsraise}{0.05em}
\newcommand*{\grammarsize}{\footnotesize\renewcommand{\arraystretch}{0.92}}
\ifdefined\anonmode
  \newcommand*{\PurePy}{\anonName\xspace}
  \def\capitaliseFirst#1#2\relax{\MakeUppercase{#1}#2}
  \newcommand*{\aPurePy}{\anonArticle\ \PurePy}
  \newcommand*{\APurePy}{\expandafter\capitaliseFirst\anonArticle\relax\ \PurePy}
  \newcommand*{\Fluid}{[PyProv]\xspace}
  \newcommand*{\Cosi}{[PySci]\xspace}
  \newcommand*{\anononly}[1]{#1}
\else
  \newcommand*{\PurePy}{PurePy\xspace}
  \newcommand*{\aPurePy}{a \PurePy}
  \newcommand*{\APurePy}{A \PurePy}
  \newcommand*{\Fluid}{Fluid\xspace}
  \newcommand*{\Cosi}{Cosi\xspace}
  \newcommand*{\anononly}[1]{}
\fi
\newcommand*{\versionstring}{}
\newcommand*{\pythonVersion}{3.12}

\newcommand*{\mypyVersion}{2.3.1}

\newcommand*{\mechref}[1]{\ifcsname mechanisation:#1\endcsname\textcolor{base0B}{{\mechnamestyle\detokenize{#1}}}\else\errmessage{No mechanisation name #1}\fi}
\expandafter\def\csname mechanisation:EvalAssignAborts\endcsname{}
\expandafter\def\csname mechanisation:EvalAssignVal\endcsname{}
\expandafter\def\csname mechanisation:EvalBinOpAborts\endcsname{}
\expandafter\def\csname mechanisation:EvalBinOpVal\endcsname{}
\expandafter\def\csname mechanisation:EvalCompConsAborts\endcsname{}
\expandafter\def\csname mechanisation:EvalCompConsVal\endcsname{}
\expandafter\def\csname mechanisation:EvalEntriesConsAborts\endcsname{}
\expandafter\def\csname mechanisation:EvalEntriesConsVal\endcsname{}
\expandafter\def\csname mechanisation:EvalExprStmtAborts\endcsname{}
\expandafter\def\csname mechanisation:EvalExprStmtVal\endcsname{}
\expandafter\def\csname mechanisation:EvalExprsConsAborts\endcsname{}
\expandafter\def\csname mechanisation:EvalExprsConsVal\endcsname{}
\expandafter\def\csname mechanisation:EvalGenConsAborts\endcsname{}
\expandafter\def\csname mechanisation:EvalGenConsVal\endcsname{}
\expandafter\def\csname mechanisation:EvalPrintAborts\endcsname{}
\expandafter\def\csname mechanisation:EvalPrintVal\endcsname{}
\expandafter\def\csname mechanisation:EvalReturnAborts\endcsname{}
\expandafter\def\csname mechanisation:EvalReturnVal\endcsname{}
\expandafter\def\csname mechanisation:EvalSubscriptAborts\endcsname{}
\expandafter\def\csname mechanisation:EvalSubscriptVal\endcsname{}
\expandafter\def\csname mechanisation:EvalUnOpAborts\endcsname{}
\expandafter\def\csname mechanisation:EvalUnOpVal\endcsname{}
\expandafter\def\csname mechanisation:Fail\endcsname{}
\expandafter\def\csname mechanisation:Ok\endcsname{}
\expandafter\def\csname mechanisation:Ok_bind_sum\endcsname{}
\expandafter\def\csname mechanisation:Ok_in_set_map2\endcsname{}
\expandafter\def\csname mechanisation:UN_set_nth\endcsname{}
\expandafter\def\csname mechanisation:aborts\endcsname{}
\expandafter\def\csname mechanisation:adds_fixed\endcsname{}
\expandafter\def\csname mechanisation:aliases\endcsname{}
\expandafter\def\csname mechanisation:all_sum\endcsname{}
\expandafter\def\csname mechanisation:all_sum_Ok\endcsname{}
\expandafter\def\csname mechanisation:all_sum_map2_Ok\endcsname{}
\expandafter\def\csname mechanisation:all_sum_map_Ok\endcsname{}
\expandafter\def\csname mechanisation:all_sum_simps\endcsname{}
\expandafter\def\csname mechanisation:ancestor_args\endcsname{}
\expandafter\def\csname mechanisation:ancestor_args_compose\endcsname{}
\expandafter\def\csname mechanisation:ancestor_args_ext\endcsname{}
\expandafter\def\csname mechanisation:ancestor_args_head\endcsname{}
\expandafter\def\csname mechanisation:ancestor_args_inst\endcsname{}
\expandafter\def\csname mechanisation:ancestor_args_mem\endcsname{}
\expandafter\def\csname mechanisation:ancestor_args_params\endcsname{}
\expandafter\def\csname mechanisation:ancestor_args_subst\endcsname{}
\expandafter\def\csname mechanisation:ancestor_args_wf\endcsname{}
\expandafter\def\csname mechanisation:ancestor_fields\endcsname{}
\expandafter\def\csname mechanisation:ancestor_fields_names\endcsname{}
\expandafter\def\csname mechanisation:ancestor_fields_subst\endcsname{}
\expandafter\def\csname mechanisation:ancestor_fields_wf\endcsname{}
\expandafter\def\csname mechanisation:ancestors\endcsname{}
\expandafter\def\csname mechanisation:ancestors_antisym\endcsname{}
\expandafter\def\csname mechanisation:ancestors_comparable\endcsname{}
\expandafter\def\csname mechanisation:ancestors_dom\endcsname{}
\expandafter\def\csname mechanisation:ancestors_ext\endcsname{}
\expandafter\def\csname mechanisation:ancestors_head\endcsname{}
\expandafter\def\csname mechanisation:ancestors_instantiated\endcsname{}
\expandafter\def\csname mechanisation:and_fail_sound\endcsname{}
\expandafter\def\csname mechanisation:and_false_sound\endcsname{}
\expandafter\def\csname mechanisation:and_nonbool_sound\endcsname{}
\expandafter\def\csname mechanisation:and_true_sound\endcsname{}
\expandafter\def\csname mechanisation:arg_match\endcsname{}
\expandafter\def\csname mechanisation:args\endcsname{}
\expandafter\def\csname mechanisation:as_bool\endcsname{}
\expandafter\def\csname mechanisation:as_bool_None\endcsname{}
\expandafter\def\csname mechanisation:as_bool_Some\endcsname{}
\expandafter\def\csname mechanisation:as_bool_nonbool\endcsname{}
\expandafter\def\csname mechanisation:as_number\endcsname{}
\expandafter\def\csname mechanisation:assert_fail_sound\endcsname{}
\expandafter\def\csname mechanisation:assert_false_sound\endcsname{}
\expandafter\def\csname mechanisation:assert_msg_false_fail_sound\endcsname{}
\expandafter\def\csname mechanisation:assert_msg_nonstr_sound\endcsname{}
\expandafter\def\csname mechanisation:assert_nonbool_sound\endcsname{}
\expandafter\def\csname mechanisation:assert_sound\endcsname{}
\expandafter\def\csname mechanisation:assign_reason\endcsname{}
\expandafter\def\csname mechanisation:assign_sound\endcsname{}
\expandafter\def\csname mechanisation:assign_targets_stmt\endcsname{}
\expandafter\def\csname mechanisation:assign_targets_top\endcsname{}
\expandafter\def\csname mechanisation:assigns\endcsname{}
\expandafter\def\csname mechanisation:assigns_stmt\endcsname{}
\expandafter\def\csname mechanisation:assigns_stmt_binders\endcsname{}
\expandafter\def\csname mechanisation:assigns_stmt_binders_mem\endcsname{}
\expandafter\def\csname mechanisation:assigns_top\endcsname{}
\expandafter\def\csname mechanisation:assigns_top_binders\endcsname{}
\expandafter\def\csname mechanisation:attr_fail_sound\endcsname{}
\expandafter\def\csname mechanisation:attr_module\endcsname{}
\expandafter\def\csname mechanisation:attr_module_Ok\endcsname{}
\expandafter\def\csname mechanisation:attr_module_missing_sound\endcsname{}
\expandafter\def\csname mechanisation:attr_module_sound\endcsname{}
\expandafter\def\csname mechanisation:attr_module_typed\endcsname{}
\expandafter\def\csname mechanisation:attr_nonobject_sound\endcsname{}
\expandafter\def\csname mechanisation:attr_object_missing_sound\endcsname{}
\expandafter\def\csname mechanisation:attr_object_sound\endcsname{}
\expandafter\def\csname mechanisation:attr_typed\endcsname{}
\expandafter\def\csname mechanisation:attr_typed_object\endcsname{}
\expandafter\def\csname mechanisation:attribute_field\endcsname{}
\expandafter\def\csname mechanisation:attribute_type\endcsname{}
\expandafter\def\csname mechanisation:attribute_type_ext\endcsname{}
\expandafter\def\csname mechanisation:attribute_type_object_type\endcsname{}
\expandafter\def\csname mechanisation:attribute_type_wf\endcsname{}
\expandafter\def\csname mechanisation:base\endcsname{}
\expandafter\def\csname mechanisation:base_dom\endcsname{}
\expandafter\def\csname mechanisation:base_ext\endcsname{}
\expandafter\def\csname mechanisation:base_steps\endcsname{}
\expandafter\def\csname mechanisation:base_steps_add\endcsname{}
\expandafter\def\csname mechanisation:base_steps_cycle\endcsname{}
\expandafter\def\csname mechanisation:base_subst\endcsname{}
\expandafter\def\csname mechanisation:base_type\endcsname{}
\expandafter\def\csname mechanisation:base_type_lit\endcsname{}
\expandafter\def\csname mechanisation:base_type_lit_never\endcsname{}
\expandafter\def\csname mechanisation:base_type_lit_wf\endcsname{}
\expandafter\def\csname mechanisation:base_type_upper\endcsname{}
\expandafter\def\csname mechanisation:base_type_wf\endcsname{}
\expandafter\def\csname mechanisation:below_excluded\endcsname{}
\expandafter\def\csname mechanisation:below_excluded_mono\endcsname{}
\expandafter\def\csname mechanisation:bind_sum\endcsname{}
\expandafter\def\csname mechanisation:bind_sum_Ok\endcsname{}
\expandafter\def\csname mechanisation:bind_sum_OkE\endcsname{}
\expandafter\def\csname mechanisation:bind_sum_assoc\endcsname{}
\expandafter\def\csname mechanisation:bind_sum_cong\endcsname{}
\expandafter\def\csname mechanisation:bind_sum_if\endcsname{}
\expandafter\def\csname mechanisation:bind_sum_simps\endcsname{}
\expandafter\def\csname mechanisation:bind_sum_table\endcsname{}
\expandafter\def\csname mechanisation:binder_pos\endcsname{}
\expandafter\def\csname mechanisation:binders_imports\endcsname{}
\expandafter\def\csname mechanisation:binders_top\endcsname{}
\expandafter\def\csname mechanisation:bindings_at\endcsname{}
\expandafter\def\csname mechanisation:bindings_at_Ok\endcsname{}
\expandafter\def\csname mechanisation:bindings_at_append\endcsname{}
\expandafter\def\csname mechanisation:bindings_at_disjunct\endcsname{}
\expandafter\def\csname mechanisation:bindings_at_mono\endcsname{}
\expandafter\def\csname mechanisation:bindings_at_sound\endcsname{}
\expandafter\def\csname mechanisation:bindings_at_typed\endcsname{}
\expandafter\def\csname mechanisation:bindings_at_unbound\endcsname{}
\expandafter\def\csname mechanisation:bindings_at_wf\endcsname{}
\expandafter\def\csname mechanisation:bindings_of\endcsname{}
\expandafter\def\csname mechanisation:binds_pat\endcsname{}
\expandafter\def\csname mechanisation:binds_quals\endcsname{}
\expandafter\def\csname mechanisation:binds_stmt\endcsname{}
\expandafter\def\csname mechanisation:binds_top\endcsname{}
\expandafter\def\csname mechanisation:binop_fail_sound\endcsname{}
\expandafter\def\csname mechanisation:binop_meaning\endcsname{}
\expandafter\def\csname mechanisation:binop_meaning_typed\endcsname{}
\expandafter\def\csname mechanisation:binop_overload\endcsname{}
\expandafter\def\csname mechanisation:binop_overload_ext\endcsname{}
\expandafter\def\csname mechanisation:binop_overload_operands\endcsname{}
\expandafter\def\csname mechanisation:binop_overload_result\endcsname{}
\expandafter\def\csname mechanisation:binop_overload_sub\endcsname{}
\expandafter\def\csname mechanisation:binop_overloads\endcsname{}
\expandafter\def\csname mechanisation:binop_overloads_code\endcsname{}
\expandafter\def\csname mechanisation:binop_overloads_ext\endcsname{}
\expandafter\def\csname mechanisation:binop_simps\endcsname{}
\expandafter\def\csname mechanisation:binop_sound\endcsname{}
\expandafter\def\csname mechanisation:binop_union_typed\endcsname{}
\expandafter\def\csname mechanisation:body_result\endcsname{}
\expandafter\def\csname mechanisation:body_result_Done\endcsname{}
\expandafter\def\csname mechanisation:bool_operand\endcsname{}
\expandafter\def\csname mechanisation:bool_val\endcsname{}
\expandafter\def\csname mechanisation:bop\endcsname{}
\expandafter\def\csname mechanisation:builtins\endcsname{}
\expandafter\def\csname mechanisation:builtins_closed\endcsname{}
\expandafter\def\csname mechanisation:builtins_entry\endcsname{}
\expandafter\def\csname mechanisation:by_rule\endcsname{}
\expandafter\def\csname mechanisation:by_rule_Ok\endcsname{}
\expandafter\def\csname mechanisation:cad\endcsname{}
\expandafter\def\csname mechanisation:call_callable_exprI\endcsname{}
\expandafter\def\csname mechanisation:call_callee_typed\endcsname{}
\expandafter\def\csname mechanisation:call_cases\endcsname{}
\expandafter\def\csname mechanisation:call_def_arity_sound\endcsname{}
\expandafter\def\csname mechanisation:call_def_sound\endcsname{}
\expandafter\def\csname mechanisation:call_fail_args_sound\endcsname{}
\expandafter\def\csname mechanisation:call_fail_sound\endcsname{}
\expandafter\def\csname mechanisation:call_lambda_arity_sound\endcsname{}
\expandafter\def\csname mechanisation:call_lambda_sound\endcsname{}
\expandafter\def\csname mechanisation:call_lambda_typed\endcsname{}
\expandafter\def\csname mechanisation:call_nonfun_sound\endcsname{}
\expandafter\def\csname mechanisation:call_prim_sound\endcsname{}
\expandafter\def\csname mechanisation:call_stmt\endcsname{}
\expandafter\def\csname mechanisation:call_typed\endcsname{}
\expandafter\def\csname mechanisation:call_typed_callee\endcsname{}
\expandafter\def\csname mechanisation:callable_args\endcsname{}
\expandafter\def\csname mechanisation:callable_scheme\endcsname{}
\expandafter\def\csname mechanisation:callee\endcsname{}
\expandafter\def\csname mechanisation:callee_Ok_wf\endcsname{}
\expandafter\def\csname mechanisation:callee_entry\endcsname{}
\expandafter\def\csname mechanisation:callee_value\endcsname{}
\expandafter\def\csname mechanisation:captured\endcsname{}
\expandafter\def\csname mechanisation:captures_expr\endcsname{}
\expandafter\def\csname mechanisation:captures_quals\endcsname{}
\expandafter\def\csname mechanisation:card_fmdom_insert\endcsname{}
\expandafter\def\csname mechanisation:card_needs_eq_dom_pos\endcsname{}
\expandafter\def\csname mechanisation:LoadsTermination.chain\endcsname{}
\expandafter\def\csname mechanisation:TopLevel.chain\endcsname{}
\expandafter\def\csname mechanisation:LoadsTermination.chain_snoc\endcsname{}
\expandafter\def\csname mechanisation:TopLevel.chain_snoc\endcsname{}
\expandafter\def\csname mechanisation:chain_tree\endcsname{}
\expandafter\def\csname mechanisation:check_args\endcsname{}
\expandafter\def\csname mechanisation:check_args_typed\endcsname{}
\expandafter\def\csname mechanisation:check_assert\endcsname{}
\expandafter\def\csname mechanisation:check_assert_msg\endcsname{}
\expandafter\def\csname mechanisation:check_assignments_declared\endcsname{}
\expandafter\def\csname mechanisation:check_assignments_declared_top\endcsname{}
\expandafter\def\csname mechanisation:check_bound_once\endcsname{}
\expandafter\def\csname mechanisation:check_bound_once_Ok\endcsname{}
\expandafter\def\csname mechanisation:check_call_stmt\endcsname{}
\expandafter\def\csname mechanisation:check_call_stmt_callable\endcsname{}
\expandafter\def\csname mechanisation:check_call_stmt_mono\endcsname{}
\expandafter\def\csname mechanisation:check_call_stmt_synth\endcsname{}
\expandafter\def\csname mechanisation:check_dataclass_Ok\endcsname{}
\expandafter\def\csname mechanisation:check_def\endcsname{}
\expandafter\def\csname mechanisation:check_def_Ok\endcsname{}
\expandafter\def\csname mechanisation:check_def_at\endcsname{}
\expandafter\def\csname mechanisation:check_def_body_Ok\endcsname{}
\expandafter\def\csname mechanisation:check_elif\endcsname{}
\expandafter\def\csname mechanisation:check_elif_branch\endcsname{}
\expandafter\def\csname mechanisation:check_expr\endcsname{}
\expandafter\def\csname mechanisation:check_expr'\endcsname{}
\expandafter\def\csname mechanisation:check_expr_at\endcsname{}
\expandafter\def\csname mechanisation:check_expr_cases\endcsname{}
\expandafter\def\csname mechanisation:check_expr_stmt\endcsname{}
\expandafter\def\csname mechanisation:check_field_map\endcsname{}
\expandafter\def\csname mechanisation:check_field_map_Ok\endcsname{}
\expandafter\def\csname mechanisation:check_if\endcsname{}
\expandafter\def\csname mechanisation:check_imports\endcsname{}
\expandafter\def\csname mechanisation:check_imports_declares\endcsname{}
\expandafter\def\csname mechanisation:check_imports_dom\endcsname{}
\expandafter\def\csname mechanisation:check_loads\endcsname{}
\expandafter\def\csname mechanisation:check_match\endcsname{}
\expandafter\def\csname mechanisation:check_module\endcsname{}
\expandafter\def\csname mechanisation:check_module_body\endcsname{}
\expandafter\def\csname mechanisation:check_module_closed\endcsname{}
\expandafter\def\csname mechanisation:check_module_entries\endcsname{}
\expandafter\def\csname mechanisation:check_module_good\endcsname{}
\expandafter\def\csname mechanisation:check_module_loadable\endcsname{}
\expandafter\def\csname mechanisation:check_module_owners\endcsname{}
\expandafter\def\csname mechanisation:check_module_stable\endcsname{}
\expandafter\def\csname mechanisation:check_module_stub\endcsname{}
\expandafter\def\csname mechanisation:check_module_stub_name\endcsname{}
\expandafter\def\csname mechanisation:check_module_unique\endcsname{}
\expandafter\def\csname mechanisation:check_modules\endcsname{}
\expandafter\def\csname mechanisation:check_pat\endcsname{}
\expandafter\def\csname mechanisation:check_pat_at\endcsname{}
\expandafter\def\csname mechanisation:check_pat_at_node\endcsname{}
\expandafter\def\csname mechanisation:check_pat_at_sound\endcsname{}
\expandafter\def\csname mechanisation:check_pat_mono\endcsname{}
\expandafter\def\csname mechanisation:check_pat_sound\endcsname{}
\expandafter\def\csname mechanisation:check_pat_unbound\endcsname{}
\expandafter\def\csname mechanisation:check_pat_union\endcsname{}
\expandafter\def\csname mechanisation:check_pat_wf\endcsname{}
\expandafter\def\csname mechanisation:check_pattern_class\endcsname{}
\expandafter\def\csname mechanisation:check_pattern_class_dom\endcsname{}
\expandafter\def\csname mechanisation:check_predefined\endcsname{}
\expandafter\def\csname mechanisation:check_program\endcsname{}
\expandafter\def\csname mechanisation:check_program_loads_dom\endcsname{}
\expandafter\def\csname mechanisation:check_seq\endcsname{}
\expandafter\def\csname mechanisation:check_stmt\endcsname{}
\expandafter\def\csname mechanisation:check_stmt_at\endcsname{}
\expandafter\def\csname mechanisation:check_stmt_at_Ok\endcsname{}
\expandafter\def\csname mechanisation:check_stmt_at_wf_cxt\endcsname{}
\expandafter\def\csname mechanisation:check_stmt_at_wf_outcome\endcsname{}
\expandafter\def\csname mechanisation:check_stmt_bound\endcsname{}
\expandafter\def\csname mechanisation:check_stmt_entries\endcsname{}
\expandafter\def\csname mechanisation:check_stmt_if\endcsname{}
\expandafter\def\csname mechanisation:check_stmt_mono\endcsname{}
\expandafter\def\csname mechanisation:check_stmt_wf\endcsname{}
\expandafter\def\csname mechanisation:check_stmt_wf_cxt\endcsname{}
\expandafter\def\csname mechanisation:check_stmt_wf_outcome\endcsname{}
\expandafter\def\csname mechanisation:check_top_seq_fixed\endcsname{}
\expandafter\def\csname mechanisation:check_top_stmt\endcsname{}
\expandafter\def\csname mechanisation:check_top_stmt_adds\endcsname{}
\expandafter\def\csname mechanisation:check_top_stmt_bound\endcsname{}
\expandafter\def\csname mechanisation:check_top_stmt_dom\endcsname{}
\expandafter\def\csname mechanisation:check_top_stmt_entries\endcsname{}
\expandafter\def\csname mechanisation:check_top_stmt_fixed_closed\endcsname{}
\expandafter\def\csname mechanisation:check_top_stmt_mono\endcsname{}
\expandafter\def\csname mechanisation:check_top_stmt_wf\endcsname{}
\expandafter\def\csname mechanisation:check_type_def\endcsname{}
\expandafter\def\csname mechanisation:check_type_def_mono\endcsname{}
\expandafter\def\csname mechanisation:check_type_head\endcsname{}
\expandafter\def\csname mechanisation:check_unbound\endcsname{}
\expandafter\def\csname mechanisation:check_unbound_Ok\endcsname{}
\expandafter\def\csname mechanisation:checked\endcsname{}
\expandafter\def\csname mechanisation:checked_program_completeness\endcsname{}
\expandafter\def\csname mechanisation:class_callee\endcsname{}
\expandafter\def\csname mechanisation:class_callee_lambda\endcsname{}
\expandafter\def\csname mechanisation:class_context_wf\endcsname{}
\expandafter\def\csname mechanisation:class_entry\endcsname{}
\expandafter\def\csname mechanisation:class_of\endcsname{}
\expandafter\def\csname mechanisation:class_of_None\endcsname{}
\expandafter\def\csname mechanisation:class_of_Some\endcsname{}
\expandafter\def\csname mechanisation:class_of_name\endcsname{}
\expandafter\def\csname mechanisation:class_of_name_dom\endcsname{}
\expandafter\def\csname mechanisation:class_of_name_entry\endcsname{}
\expandafter\def\csname mechanisation:class_of_nonclass\endcsname{}
\expandafter\def\csname mechanisation:Contexts.class_table\endcsname{}
\expandafter\def\csname mechanisation:Types.class_table\endcsname{}
\expandafter\def\csname mechanisation:class_table_dom\endcsname{}
\expandafter\def\csname mechanisation:class_table_lookup\endcsname{}
\expandafter\def\csname mechanisation:class_type_args_sound\endcsname{}
\expandafter\def\csname mechanisation:closed_cxt\endcsname{}
\expandafter\def\csname mechanisation:closed_cxt_add\endcsname{}
\expandafter\def\csname mechanisation:closed_cxt_extend\endcsname{}
\expandafter\def\csname mechanisation:closed_cxt_mono\endcsname{}
\expandafter\def\csname mechanisation:closed_cxt_of_list\endcsname{}
\expandafter\def\csname mechanisation:closed_cxt_scope\endcsname{}
\expandafter\def\csname mechanisation:closed_cxt_single\endcsname{}
\expandafter\def\csname mechanisation:closed_cxt_submods\endcsname{}
\expandafter\def\csname mechanisation:closed_entry\endcsname{}
\expandafter\def\csname mechanisation:closed_entry_mono\endcsname{}
\expandafter\def\csname mechanisation:code_point_list\endcsname{}
\expandafter\def\csname mechanisation:code_point_list_of_string\endcsname{}
\expandafter\def\csname mechanisation:comp_cons_sound\endcsname{}
\expandafter\def\csname mechanisation:comp_fail_sound\endcsname{}
\expandafter\def\csname mechanisation:comp_fun_idem_fmupd\endcsname{}
\expandafter\def\csname mechanisation:comp_nil_sound\endcsname{}
\expandafter\def\csname mechanisation:comparable\endcsname{}
\expandafter\def\csname mechanisation:compare_numbers\endcsname{}
\expandafter\def\csname mechanisation:compare_strings\endcsname{}
\expandafter\def\csname mechanisation:completeness\endcsname{}
\expandafter\def\csname mechanisation:completeness_eventually\endcsname{}
\expandafter\def\csname mechanisation:completeness_top\endcsname{}
\expandafter\def\csname mechanisation:completeness_top_eventually\endcsname{}
\expandafter\def\csname mechanisation:completion\endcsname{}
\expandafter\def\csname mechanisation:composable\endcsname{}
\expandafter\def\csname mechanisation:composableI\endcsname{}
\expandafter\def\csname mechanisation:composable_equiv\endcsname{}
\expandafter\def\csname mechanisation:composable_subst_var\endcsname{}
\expandafter\def\csname mechanisation:composable_subty\endcsname{}
\expandafter\def\csname mechanisation:composable_upper\endcsname{}
\expandafter\def\csname mechanisation:composable_upper_list\endcsname{}
\expandafter\def\csname mechanisation:concat_list\endcsname{}
\expandafter\def\csname mechanisation:concat_map_singleton\endcsname{}
\expandafter\def\csname mechanisation:concat_pairs_image\endcsname{}
\expandafter\def\csname mechanisation:concat_str\endcsname{}
\expandafter\def\csname mechanisation:concat_tuple\endcsname{}
\expandafter\def\csname mechanisation:cond_fail_sound\endcsname{}
\expandafter\def\csname mechanisation:cond_false_sound\endcsname{}
\expandafter\def\csname mechanisation:cond_nonbool_sound\endcsname{}
\expandafter\def\csname mechanisation:cond_true_sound\endcsname{}
\expandafter\def\csname mechanisation:cond_typed\endcsname{}
\expandafter\def\csname mechanisation:constr_arity_sound\endcsname{}
\expandafter\def\csname mechanisation:constr_call_typed\endcsname{}
\expandafter\def\csname mechanisation:constr_exprI\endcsname{}
\expandafter\def\csname mechanisation:constr_fail_sound\endcsname{}
\expandafter\def\csname mechanisation:constr_sound\endcsname{}
\expandafter\def\csname mechanisation:constr_synth\endcsname{}
\expandafter\def\csname mechanisation:constr_type_args\endcsname{}
\expandafter\def\csname mechanisation:constructor_arg_wf\endcsname{}
\expandafter\def\csname mechanisation:constructor_args\endcsname{}
\expandafter\def\csname mechanisation:constructor_args_Ok\endcsname{}
\expandafter\def\csname mechanisation:constructor_args_elem\endcsname{}
\expandafter\def\csname mechanisation:constructor_args_exprs\endcsname{}
\expandafter\def\csname mechanisation:constructor_args_field\endcsname{}
\expandafter\def\csname mechanisation:constructor_class\endcsname{}
\expandafter\def\csname mechanisation:constructor_class_Ok\endcsname{}
\expandafter\def\csname mechanisation:constructor_class_Ok_entry\endcsname{}
\expandafter\def\csname mechanisation:constructor_class_entry\endcsname{}
\expandafter\def\csname mechanisation:constructor_class_mono\endcsname{}
\expandafter\def\csname mechanisation:cxt\endcsname{}
\expandafter\def\csname mechanisation:cxt_above\endcsname{}
\expandafter\def\csname mechanisation:cxt_above_refl\endcsname{}
\expandafter\def\csname mechanisation:cxt_above_trans\endcsname{}
\expandafter\def\csname mechanisation:cxt_entry\endcsname{}
\expandafter\def\csname mechanisation:declarations_imports\endcsname{}
\expandafter\def\csname mechanisation:declarations_imports_names\endcsname{}
\expandafter\def\csname mechanisation:declarations_stmt\endcsname{}
\expandafter\def\csname mechanisation:declarations_stmt_assigns\endcsname{}
\expandafter\def\csname mechanisation:declarations_top\endcsname{}
\expandafter\def\csname mechanisation:declare_sound\endcsname{}
\expandafter\def\csname mechanisation:declared_fields\endcsname{}
\expandafter\def\csname mechanisation:declared_fields_ext\endcsname{}
\expandafter\def\csname mechanisation:declared_fields_names\endcsname{}
\expandafter\def\csname mechanisation:declared_fields_subst\endcsname{}
\expandafter\def\csname mechanisation:declares_imports\endcsname{}
\expandafter\def\csname mechanisation:declares_module\endcsname{}
\expandafter\def\csname mechanisation:declares_stmt\endcsname{}
\expandafter\def\csname mechanisation:declares_top\endcsname{}
\expandafter\def\csname mechanisation:declares_top_assigns\endcsname{}
\expandafter\def\csname mechanisation:declares_top_simps\endcsname{}
\expandafter\def\csname mechanisation:def_name\endcsname{}
\expandafter\def\csname mechanisation:def_signature\endcsname{}
\expandafter\def\csname mechanisation:def_signature_Ok\endcsname{}
\expandafter\def\csname mechanisation:def_signature_disjoint\endcsname{}
\expandafter\def\csname mechanisation:def_signature_mono\endcsname{}
\expandafter\def\csname mechanisation:def_signature_wf\endcsname{}
\expandafter\def\csname mechanisation:def_signatures_arity\endcsname{}
\expandafter\def\csname mechanisation:def_signatures_callable\endcsname{}
\expandafter\def\csname mechanisation:defines_class\endcsname{}
\expandafter\def\csname mechanisation:defines_class_declares\endcsname{}
\expandafter\def\csname mechanisation:defs_checked\endcsname{}
\expandafter\def\csname mechanisation:defs_checked_wf\endcsname{}
\expandafter\def\csname mechanisation:defs_sound\endcsname{}
\expandafter\def\csname mechanisation:defs_wf\endcsname{}
\expandafter\def\csname mechanisation:determinism\endcsname{}
\expandafter\def\csname mechanisation:dict_comp_fail_quals_sound\endcsname{}
\expandafter\def\csname mechanisation:dict_comp_fail_sound\endcsname{}
\expandafter\def\csname mechanisation:dict_comp_sound\endcsname{}
\expandafter\def\csname mechanisation:dict_comp_typed\endcsname{}
\expandafter\def\csname mechanisation:dict_entries\endcsname{}
\expandafter\def\csname mechanisation:dict_entries_typed\endcsname{}
\expandafter\def\csname mechanisation:dict_fail_sound\endcsname{}
\expandafter\def\csname mechanisation:dict_has_values\endcsname{}
\expandafter\def\csname mechanisation:dict_nonstr_sound\endcsname{}
\expandafter\def\csname mechanisation:dict_sound\endcsname{}
\expandafter\def\csname mechanisation:dict_typed\endcsname{}
\expandafter\def\csname mechanisation:dict_values_typed\endcsname{}
\expandafter\def\csname mechanisation:disjuncts\endcsname{}
\expandafter\def\csname mechanisation:disjuncts_nonempty\endcsname{}
\expandafter\def\csname mechanisation:disjuncts_nonunion\endcsname{}
\expandafter\def\csname mechanisation:disjuncts_wf\endcsname{}
\expandafter\def\csname mechanisation:dispatch\endcsname{}
\expandafter\def\csname mechanisation:dispatch_sound\endcsname{}
\expandafter\def\csname mechanisation:distinct_concat_nth\endcsname{}
\expandafter\def\csname mechanisation:distinct_concat_perm\endcsname{}
\expandafter\def\csname mechanisation:distinct_cover\endcsname{}
\expandafter\def\csname mechanisation:distinct_setitem\endcsname{}
\expandafter\def\csname mechanisation:distinct_update\endcsname{}
\expandafter\def\csname mechanisation:dom_ext\endcsname{}
\expandafter\def\csname mechanisation:dotted_name\endcsname{}
\expandafter\def\csname mechanisation:elem_type\endcsname{}
\expandafter\def\csname mechanisation:elem_type_ext\endcsname{}
\expandafter\def\csname mechanisation:elem_type_fv\endcsname{}
\expandafter\def\csname mechanisation:elem_type_wf\endcsname{}
\expandafter\def\csname mechanisation:elements_join\endcsname{}
\expandafter\def\csname mechanisation:elements_join_Ok\endcsname{}
\expandafter\def\csname mechanisation:elements_join_Ok_wf\endcsname{}
\expandafter\def\csname mechanisation:elems\endcsname{}
\expandafter\def\csname mechanisation:elif_block\endcsname{}
\expandafter\def\csname mechanisation:elif_fail_sound\endcsname{}
\expandafter\def\csname mechanisation:elif_false_sound\endcsname{}
\expandafter\def\csname mechanisation:elif_nonbool_sound\endcsname{}
\expandafter\def\csname mechanisation:elif_true_sound\endcsname{}
\expandafter\def\csname mechanisation:else_sound\endcsname{}
\expandafter\def\csname mechanisation:ensure\endcsname{}
\expandafter\def\csname mechanisation:entries_cons_sound\endcsname{}
\expandafter\def\csname mechanisation:entries_fail_key_sound\endcsname{}
\expandafter\def\csname mechanisation:entries_fail_value_sound\endcsname{}
\expandafter\def\csname mechanisation:entries_nil_sound\endcsname{}
\expandafter\def\csname mechanisation:entries_nonstr_sound\endcsname{}
\expandafter\def\csname mechanisation:entry_above\endcsname{}
\expandafter\def\csname mechanisation:entry_above_refl\endcsname{}
\expandafter\def\csname mechanisation:entry_above_trans\endcsname{}
\expandafter\def\csname mechanisation:entry_aliases\endcsname{}
\expandafter\def\csname mechanisation:entry_of\endcsname{}
\expandafter\def\csname mechanisation:entry_of_attribute\endcsname{}
\expandafter\def\csname mechanisation:entry_of_expr_entry\endcsname{}
\expandafter\def\csname mechanisation:env\endcsname{}
\expandafter\def\csname mechanisation:eq\endcsname{}
\expandafter\def\csname mechanisation:eq_abort\endcsname{}
\expandafter\def\csname mechanisation:eq_elems\endcsname{}
\expandafter\def\csname mechanisation:eq_lit\endcsname{}
\expandafter\def\csname mechanisation:eq_lit_abort\endcsname{}
\expandafter\def\csname mechanisation:eq_lit_float\endcsname{}
\expandafter\def\csname mechanisation:eq_lit_same\endcsname{}
\expandafter\def\csname mechanisation:equal_float\endcsname{}
\expandafter\def\csname mechanisation:equal_str\endcsname{}
\expandafter\def\csname mechanisation:equal_var\endcsname{}
\expandafter\def\csname mechanisation:equality_type\endcsname{}
\expandafter\def\csname mechanisation:equality_type_ext\endcsname{}
\expandafter\def\csname mechanisation:equiv\endcsname{}
\expandafter\def\csname mechanisation:equiv_args_of_vars\endcsname{}
\expandafter\def\csname mechanisation:equiv_class_class\endcsname{}
\expandafter\def\csname mechanisation:eval_comp\endcsname{}
\expandafter\def\csname mechanisation:eval_elif\endcsname{}
\expandafter\def\csname mechanisation:eval_entries\endcsname{}
\expandafter\def\csname mechanisation:eval_expr\endcsname{}
\expandafter\def\csname mechanisation:eval_exprs\endcsname{}
\expandafter\def\csname mechanisation:eval_fun_induct\endcsname{}
\expandafter\def\csname mechanisation:eval_gen\endcsname{}
\expandafter\def\csname mechanisation:eval_intros\endcsname{}
\expandafter\def\csname mechanisation:eval_mod\endcsname{}
\expandafter\def\csname mechanisation:eval_mods\endcsname{}
\expandafter\def\csname mechanisation:eval_program\endcsname{}
\expandafter\def\csname mechanisation:eval_quals\endcsname{}
\expandafter\def\csname mechanisation:eval_rules\endcsname{}
\expandafter\def\csname mechanisation:eval_simps\endcsname{}
\expandafter\def\csname mechanisation:eval_stmt\endcsname{}
\expandafter\def\csname mechanisation:eval_top\endcsname{}
\expandafter\def\csname mechanisation:exhausts\endcsname{}
\expandafter\def\csname mechanisation:exhausts_mono\endcsname{}
\expandafter\def\csname mechanisation:expr\endcsname{}
\expandafter\def\csname mechanisation:expr_entry\endcsname{}
\expandafter\def\csname mechanisation:expr_entry_dotted\endcsname{}
\expandafter\def\csname mechanisation:expr_entry_simps\endcsname{}
\expandafter\def\csname mechanisation:expr_stmt_sound\endcsname{}
\expandafter\def\csname mechanisation:exprs_cons_sound\endcsname{}
\expandafter\def\csname mechanisation:exprs_fail_sound\endcsname{}
\expandafter\def\csname mechanisation:exprs_nil_sound\endcsname{}
\expandafter\def\csname mechanisation:ext_simps\endcsname{}
\expandafter\def\csname mechanisation:extend_cxt\endcsname{}
\expandafter\def\csname mechanisation:extend_cxt_dom\endcsname{}
\expandafter\def\csname mechanisation:extend_cxt_single\endcsname{}
\expandafter\def\csname mechanisation:extend_entry\endcsname{}
\expandafter\def\csname mechanisation:extend_env\endcsname{}
\expandafter\def\csname mechanisation:extend_env_single\endcsname{}
\expandafter\def\csname mechanisation:extend_val\endcsname{}
\expandafter\def\csname mechanisation:extend_wf\endcsname{}
\expandafter\def\csname mechanisation:false\endcsname{}
\expandafter\def\csname mechanisation:fbind\endcsname{}
\expandafter\def\csname mechanisation:fbind_Done\endcsname{}
\expandafter\def\csname mechanisation:fbind_cong\endcsname{}
\expandafter\def\csname mechanisation:fcard_fmdom_Suc\endcsname{}
\expandafter\def\csname mechanisation:field_map\endcsname{}
\expandafter\def\csname mechanisation:field_names\endcsname{}
\expandafter\def\csname mechanisation:field_names_base\endcsname{}
\expandafter\def\csname mechanisation:field_names_ext\endcsname{}
\expandafter\def\csname mechanisation:field_names_no_base\endcsname{}
\expandafter\def\csname mechanisation:field_patterns\endcsname{}
\expandafter\def\csname mechanisation:field_patterns_cover\endcsname{}
\expandafter\def\csname mechanisation:field_patterns_elem\endcsname{}
\expandafter\def\csname mechanisation:field_patterns_eq\endcsname{}
\expandafter\def\csname mechanisation:field_patterns_mono\endcsname{}
\expandafter\def\csname mechanisation:field_scheme\endcsname{}
\expandafter\def\csname mechanisation:field_types\endcsname{}
\expandafter\def\csname mechanisation:field_types_ext\endcsname{}
\expandafter\def\csname mechanisation:field_types_fv\endcsname{}
\expandafter\def\csname mechanisation:field_types_inst\endcsname{}
\expandafter\def\csname mechanisation:field_types_wf\endcsname{}
\expandafter\def\csname mechanisation:field_values_rel\endcsname{}
\expandafter\def\csname mechanisation:Syntax.fields\endcsname{}
\expandafter\def\csname mechanisation:Types.fields\endcsname{}
\expandafter\def\csname mechanisation:fields_ancestor_fields\endcsname{}
\expandafter\def\csname mechanisation:fields_ext\endcsname{}
\expandafter\def\csname mechanisation:fields_fv\endcsname{}
\expandafter\def\csname mechanisation:fields_fv_inst\endcsname{}
\expandafter\def\csname mechanisation:fields_of\endcsname{}
\expandafter\def\csname mechanisation:fields_of_None\endcsname{}
\expandafter\def\csname mechanisation:fields_of_Some\endcsname{}
\expandafter\def\csname mechanisation:fields_of_nonobject\endcsname{}
\expandafter\def\csname mechanisation:fields_wf\endcsname{}
\expandafter\def\csname mechanisation:finite_assigns_stmt\endcsname{}
\expandafter\def\csname mechanisation:finite_assigns_top\endcsname{}
\expandafter\def\csname mechanisation:finite_binds_pat\endcsname{}
\expandafter\def\csname mechanisation:finite_fv\endcsname{}
\expandafter\def\csname mechanisation:finite_needs_eq_dom\endcsname{}
\expandafter\def\csname mechanisation:fixed_call\endcsname{}
\expandafter\def\csname mechanisation:fixed_table\endcsname{}
\expandafter\def\csname mechanisation:flet\endcsname{}
\expandafter\def\csname mechanisation:flet_case\endcsname{}
\expandafter\def\csname mechanisation:flet_cong\endcsname{}
\expandafter\def\csname mechanisation:flet_outcome\endcsname{}
\expandafter\def\csname mechanisation:flet_outcome_case\endcsname{}
\expandafter\def\csname mechanisation:float_arith\endcsname{}
\expandafter\def\csname mechanisation:float_division\endcsname{}
\expandafter\def\csname mechanisation:float_floordiv\endcsname{}
\expandafter\def\csname mechanisation:float_has_values\endcsname{}
\expandafter\def\csname mechanisation:float_mod\endcsname{}
\expandafter\def\csname mechanisation:float_of\endcsname{}
\expandafter\def\csname mechanisation:float_operands\endcsname{}
\expandafter\def\csname mechanisation:float_power\endcsname{}
\expandafter\def\csname mechanisation:float_val\endcsname{}
\expandafter\def\csname mechanisation:fmadd_absorb\endcsname{}
\expandafter\def\csname mechanisation:fmconst\endcsname{}
\expandafter\def\csname mechanisation:fmconst_code\endcsname{}
\expandafter\def\csname mechanisation:fmconst_entry\endcsname{}
\expandafter\def\csname mechanisation:fmconst_map\endcsname{}
\expandafter\def\csname mechanisation:fmdom'_fold_fmadd\endcsname{}
\expandafter\def\csname mechanisation:fmlookup_add_in\endcsname{}
\expandafter\def\csname mechanisation:fmlookup_fmconst\endcsname{}
\expandafter\def\csname mechanisation:fmmap_keys_cong\endcsname{}
\expandafter\def\csname mechanisation:fmsubset_antisym\endcsname{}
\expandafter\def\csname mechanisation:fmsubset_dom\endcsname{}
\expandafter\def\csname mechanisation:fmsubset_lookup\endcsname{}
\expandafter\def\csname mechanisation:fmsubset_refl\endcsname{}
\expandafter\def\csname mechanisation:fmsubset_trans\endcsname{}
\expandafter\def\csname mechanisation:fold_class_table_dom\endcsname{}
\expandafter\def\csname mechanisation:fold_class_table_fixed\endcsname{}
\expandafter\def\csname mechanisation:fold_class_table_in\endcsname{}
\expandafter\def\csname mechanisation:fold_class_table_notin\endcsname{}
\expandafter\def\csname mechanisation:fold_fmadd_dom\endcsname{}
\expandafter\def\csname mechanisation:fold_fmadd_lookup\endcsname{}
\expandafter\def\csname mechanisation:fold_fmadd_lookup_notin\endcsname{}
\expandafter\def\csname mechanisation:fold_fmadd_lookup_nth\endcsname{}
\expandafter\def\csname mechanisation:fold_fmadd_out\endcsname{}
\expandafter\def\csname mechanisation:foldl_variables\endcsname{}
\expandafter\def\csname mechanisation:foldr_fmadd_dom'\endcsname{}
\expandafter\def\csname mechanisation:foldr_fmadd_lookup_agree\endcsname{}
\expandafter\def\csname mechanisation:foldr_join_cxt_lookup\endcsname{}
\expandafter\def\csname mechanisation:foldr_join_cxt_wf\endcsname{}
\expandafter\def\csname mechanisation:foldr_match_Aborts\endcsname{}
\expandafter\def\csname mechanisation:foldr_match_Match\endcsname{}
\expandafter\def\csname mechanisation:foldr_match_NoMatch\endcsname{}
\expandafter\def\csname mechanisation:foldr_match_append\endcsname{}
\expandafter\def\csname mechanisation:fresh\endcsname{}
\expandafter\def\csname mechanisation:from_names\endcsname{}
\expandafter\def\csname mechanisation:fseq\endcsname{}
\expandafter\def\csname mechanisation:fseq_case\endcsname{}
\expandafter\def\csname mechanisation:fst_case_prod\endcsname{}
\expandafter\def\csname mechanisation:fst_setitem\endcsname{}
\expandafter\def\csname mechanisation:fuelled\endcsname{}
\expandafter\def\csname mechanisation:func\endcsname{}
\expandafter\def\csname mechanisation:fv_base_type\endcsname{}
\expandafter\def\csname mechanisation:fv_base_type_lit\endcsname{}
\expandafter\def\csname mechanisation:fv_entry\endcsname{}
\expandafter\def\csname mechanisation:fv_expr\endcsname{}
\expandafter\def\csname mechanisation:fv_inst\endcsname{}
\expandafter\def\csname mechanisation:fv_join\endcsname{}
\expandafter\def\csname mechanisation:fv_join_elem\endcsname{}
\expandafter\def\csname mechanisation:fv_joins\endcsname{}
\expandafter\def\csname mechanisation:fv_meet\endcsname{}
\expandafter\def\csname mechanisation:fv_meet_elem\endcsname{}
\expandafter\def\csname mechanisation:fv_quals\endcsname{}
\expandafter\def\csname mechanisation:fv_scheme\endcsname{}
\expandafter\def\csname mechanisation:fv_subst\endcsname{}
\expandafter\def\csname mechanisation:fv_subst_minus\endcsname{}
\expandafter\def\csname mechanisation:fv_ty\endcsname{}
\expandafter\def\csname mechanisation:gen_cons_sound\endcsname{}
\expandafter\def\csname mechanisation:gen_fail_sound\endcsname{}
\expandafter\def\csname mechanisation:gen_nil_sound\endcsname{}
\expandafter\def\csname mechanisation:getitem\endcsname{}
\expandafter\def\csname mechanisation:getitem_elems\endcsname{}
\expandafter\def\csname mechanisation:good\endcsname{}
\expandafter\def\csname mechanisation:has_dict_values\endcsname{}
\expandafter\def\csname mechanisation:has_dict_values_ext\endcsname{}
\expandafter\def\csname mechanisation:has_float_values\endcsname{}
\expandafter\def\csname mechanisation:has_float_values_disjunct\endcsname{}
\expandafter\def\csname mechanisation:has_float_values_ext\endcsname{}
\expandafter\def\csname mechanisation:has_type\endcsname{}
\expandafter\def\csname mechanisation:has_type_at\endcsname{}
\expandafter\def\csname mechanisation:has_type_check_at\endcsname{}
\expandafter\def\csname mechanisation:has_type_synth_at\endcsname{}
\expandafter\def\csname mechanisation:has_type_wf\endcsname{}
\expandafter\def\csname mechanisation:has_values\endcsname{}
\expandafter\def\csname mechanisation:has_values_disjunct\endcsname{}
\expandafter\def\csname mechanisation:has_values_ext\endcsname{}
\expandafter\def\csname mechanisation:has_values_mono\endcsname{}
\expandafter\def\csname mechanisation:has_values_union\endcsname{}
\expandafter\def\csname mechanisation:hd_variables\endcsname{}
\expandafter\def\csname mechanisation:head\endcsname{}
\expandafter\def\csname mechanisation:head_typed\endcsname{}
\expandafter\def\csname mechanisation:head_typed_mono\endcsname{}
\expandafter\def\csname mechanisation:if_fail_sound\endcsname{}
\expandafter\def\csname mechanisation:if_false_sound\endcsname{}
\expandafter\def\csname mechanisation:if_nonbool_sound\endcsname{}
\expandafter\def\csname mechanisation:if_none_sound\endcsname{}
\expandafter\def\csname mechanisation:if_true_sound\endcsname{}
\expandafter\def\csname mechanisation:ill_formed\endcsname{}
\expandafter\def\csname mechanisation:import\endcsname{}
\expandafter\def\csname mechanisation:import_bindings\endcsname{}
\expandafter\def\csname mechanisation:import_bindings_env\endcsname{}
\expandafter\def\csname mechanisation:import_env\endcsname{}
\expandafter\def\csname mechanisation:import_loads\endcsname{}
\expandafter\def\csname mechanisation:import_loads_dom\endcsname{}
\expandafter\def\csname mechanisation:imports_entries\endcsname{}
\expandafter\def\csname mechanisation:imports_entries_fixed\endcsname{}
\expandafter\def\csname mechanisation:imports_entries_length\endcsname{}
\expandafter\def\csname mechanisation:imports_entry\endcsname{}
\expandafter\def\csname mechanisation:imports_env\endcsname{}
\expandafter\def\csname mechanisation:imports_env_wf\endcsname{}
\expandafter\def\csname mechanisation:imports_loads\endcsname{}
\expandafter\def\csname mechanisation:LoadsTermination.imports_loads_dom\endcsname{}
\expandafter\def\csname mechanisation:TopLevel.imports_loads_dom\endcsname{}
\expandafter\def\csname mechanisation:imports_loads_dom_in\endcsname{}
\expandafter\def\csname mechanisation:imports_loads_list\endcsname{}
\expandafter\def\csname mechanisation:in_elems\endcsname{}
\expandafter\def\csname mechanisation:in_elems_abort\endcsname{}
\expandafter\def\csname mechanisation:in_op\endcsname{}
\expandafter\def\csname mechanisation:inferred_type_args\endcsname{}
\expandafter\def\csname mechanisation:inferred_type_args_Ok_wf\endcsname{}
\expandafter\def\csname mechanisation:inferred_type_args_fv\endcsname{}
\expandafter\def\csname mechanisation:inferred_type_args_length\endcsname{}
\expandafter\def\csname mechanisation:inferred_type_args_mono\endcsname{}
\expandafter\def\csname mechanisation:inferred_type_args_wf\endcsname{}
\expandafter\def\csname mechanisation:inherits_within\endcsname{}
\expandafter\def\csname mechanisation:inherits_within_ext\endcsname{}
\expandafter\def\csname mechanisation:inherits_within_mono\endcsname{}
\expandafter\def\csname mechanisation:inherits_within_steps\endcsname{}
\expandafter\def\csname mechanisation:inst\endcsname{}
\expandafter\def\csname mechanisation:inst_TyVar\endcsname{}
\expandafter\def\csname mechanisation:inst_as_subst\endcsname{}
\expandafter\def\csname mechanisation:inst_as_subst_pair\endcsname{}
\expandafter\def\csname mechanisation:inst_closed\endcsname{}
\expandafter\def\csname mechanisation:inst_closed_ty\endcsname{}
\expandafter\def\csname mechanisation:inst_cong\endcsname{}
\expandafter\def\csname mechanisation:inst_entry\endcsname{}
\expandafter\def\csname mechanisation:inst_entry_closed\endcsname{}
\expandafter\def\csname mechanisation:inst_entry_cong\endcsname{}
\expandafter\def\csname mechanisation:inst_entry_signature_entry\endcsname{}
\expandafter\def\csname mechanisation:inst_entry_wf\endcsname{}
\expandafter\def\csname mechanisation:inst_field_types\endcsname{}
\expandafter\def\csname mechanisation:inst_inst_params\endcsname{}
\expandafter\def\csname mechanisation:inst_params\endcsname{}
\expandafter\def\csname mechanisation:inst_params_notin\endcsname{}
\expandafter\def\csname mechanisation:inst_params_wf\endcsname{}
\expandafter\def\csname mechanisation:inst_scheme\endcsname{}
\expandafter\def\csname mechanisation:inst_scheme_closed\endcsname{}
\expandafter\def\csname mechanisation:inst_subst\endcsname{}
\expandafter\def\csname mechanisation:inst_subst_closed\endcsname{}
\expandafter\def\csname mechanisation:inst_subst_cover\endcsname{}
\expandafter\def\csname mechanisation:inst_subst_eq\endcsname{}
\expandafter\def\csname mechanisation:inst_subty\endcsname{}
\expandafter\def\csname mechanisation:inst_wf\endcsname{}
\expandafter\def\csname mechanisation:inst_wf_ty\endcsname{}
\expandafter\def\csname mechanisation:instance_above\endcsname{}
\expandafter\def\csname mechanisation:instance_above_ext\endcsname{}
\expandafter\def\csname mechanisation:instance_above_wf\endcsname{}
\expandafter\def\csname mechanisation:instance_at\endcsname{}
\expandafter\def\csname mechanisation:instance_at_class_wf\endcsname{}
\expandafter\def\csname mechanisation:instance_at_comparable\endcsname{}
\expandafter\def\csname mechanisation:instance_at_ext\endcsname{}
\expandafter\def\csname mechanisation:instance_at_none\endcsname{}
\expandafter\def\csname mechanisation:instance_at_sub\endcsname{}
\expandafter\def\csname mechanisation:instance_at_wf\endcsname{}
\expandafter\def\csname mechanisation:instance_at_wf_elem\endcsname{}
\expandafter\def\csname mechanisation:instance_at_wf_ext\endcsname{}
\expandafter\def\csname mechanisation:instance_below\endcsname{}
\expandafter\def\csname mechanisation:instance_below_ext\endcsname{}
\expandafter\def\csname mechanisation:instance_below_length\endcsname{}
\expandafter\def\csname mechanisation:instance_below_wf\endcsname{}
\expandafter\def\csname mechanisation:instances\endcsname{}
\expandafter\def\csname mechanisation:instantiate\endcsname{}
\expandafter\def\csname mechanisation:instantiate_fields\endcsname{}
\expandafter\def\csname mechanisation:instantiate_fields_ancestor\endcsname{}
\expandafter\def\csname mechanisation:instantiate_fields_base\endcsname{}
\expandafter\def\csname mechanisation:instantiate_fields_subst\endcsname{}
\expandafter\def\csname mechanisation:instantiate_fields_upto\endcsname{}
\expandafter\def\csname mechanisation:instantiated_ancestors\endcsname{}
\expandafter\def\csname mechanisation:instantiated_ancestors_base\endcsname{}
\expandafter\def\csname mechanisation:instantiated_ancestors_distinct\endcsname{}
\expandafter\def\csname mechanisation:instantiated_ancestors_ext\endcsname{}
\expandafter\def\csname mechanisation:instantiated_ancestors_suffix\endcsname{}
\expandafter\def\csname mechanisation:instantiated_ancestors_upto\endcsname{}
\expandafter\def\csname mechanisation:instantiated_ancestors_upto_distinct\endcsname{}
\expandafter\def\csname mechanisation:instantiated_ancestors_upto_ext\endcsname{}
\expandafter\def\csname mechanisation:instantiated_ancestors_upto_mono\endcsname{}
\expandafter\def\csname mechanisation:instantiated_ancestors_upto_names\endcsname{}
\expandafter\def\csname mechanisation:instantiated_ancestors_upto_steps\endcsname{}
\expandafter\def\csname mechanisation:instantiated_ancestors_upto_subst\endcsname{}
\expandafter\def\csname mechanisation:instantiated_ancestors_upto_suffix\endcsname{}
\expandafter\def\csname mechanisation:instantiated_ancestors_upto_wf\endcsname{}
\expandafter\def\csname mechanisation:instantiated_ancestors_wf\endcsname{}
\expandafter\def\csname mechanisation:int_arith\endcsname{}
\expandafter\def\csname mechanisation:int_division\endcsname{}
\expandafter\def\csname mechanisation:int_power\endcsname{}
\expandafter\def\csname mechanisation:int_quotient\endcsname{}
\expandafter\def\csname mechanisation:is_bool\endcsname{}
\expandafter\def\csname mechanisation:is_class\endcsname{}
\expandafter\def\csname mechanisation:is_closure\endcsname{}
\expandafter\def\csname mechanisation:is_float\endcsname{}
\expandafter\def\csname mechanisation:is_infinite\endcsname{}
\expandafter\def\csname mechanisation:is_int_lit\endcsname{}
\expandafter\def\csname mechanisation:is_loaded_module\endcsname{}
\expandafter\def\csname mechanisation:is_nan\endcsname{}
\expandafter\def\csname mechanisation:is_nan_val\endcsname{}
\expandafter\def\csname mechanisation:is_number\endcsname{}
\expandafter\def\csname mechanisation:is_object\endcsname{}
\expandafter\def\csname mechanisation:is_opaque_builtin\endcsname{}
\expandafter\def\csname mechanisation:is_prim\endcsname{}
\expandafter\def\csname mechanisation:is_union\endcsname{}
\expandafter\def\csname mechanisation:iter\endcsname{}
\expandafter\def\csname mechanisation:iter_defined\endcsname{}
\expandafter\def\csname mechanisation:iter_range\endcsname{}
\expandafter\def\csname mechanisation:iter_sized\endcsname{}
\expandafter\def\csname mechanisation:iter_typed\endcsname{}
\expandafter\def\csname mechanisation:join\endcsname{}
\expandafter\def\csname mechanisation:join_cxt\endcsname{}
\expandafter\def\csname mechanisation:join_cxt_ext\endcsname{}
\expandafter\def\csname mechanisation:join_cxt_lookup\endcsname{}
\expandafter\def\csname mechanisation:join_cxt_wf\endcsname{}
\expandafter\def\csname mechanisation:join_ext\endcsname{}
\expandafter\def\csname mechanisation:join_upper\endcsname{}
\expandafter\def\csname mechanisation:join_wf\endcsname{}
\expandafter\def\csname mechanisation:joins\endcsname{}
\expandafter\def\csname mechanisation:joins_ext\endcsname{}
\expandafter\def\csname mechanisation:joins_upper\endcsname{}
\expandafter\def\csname mechanisation:joins_wf\endcsname{}
\expandafter\def\csname mechanisation:judgement\endcsname{}
\expandafter\def\csname mechanisation:kw_pattern_single\endcsname{}
\expandafter\def\csname mechanisation:kw_perm\endcsname{}
\expandafter\def\csname mechanisation:kw_set\endcsname{}
\expandafter\def\csname mechanisation:lambda_args\endcsname{}
\expandafter\def\csname mechanisation:lambda_args_Ok_wf\endcsname{}
\expandafter\def\csname mechanisation:lambda_of\endcsname{}
\expandafter\def\csname mechanisation:lambda_of_size\endcsname{}
\expandafter\def\csname mechanisation:lambda_sound\endcsname{}
\expandafter\def\csname mechanisation:last_pos\endcsname{}
\expandafter\def\csname mechanisation:length_field_types\endcsname{}
\expandafter\def\csname mechanisation:length_filter_eq_one\endcsname{}
\expandafter\def\csname mechanisation:list_all2_interleave\endcsname{}
\expandafter\def\csname mechanisation:list_all2_keys\endcsname{}
\expandafter\def\csname mechanisation:list_at_nonlist\endcsname{}
\expandafter\def\csname mechanisation:list_comp_fail_quals_sound\endcsname{}
\expandafter\def\csname mechanisation:list_comp_fail_sound\endcsname{}
\expandafter\def\csname mechanisation:list_comp_sound\endcsname{}
\expandafter\def\csname mechanisation:list_comp_typed\endcsname{}
\expandafter\def\csname mechanisation:list_elems\endcsname{}
\expandafter\def\csname mechanisation:list_fail_sound\endcsname{}
\expandafter\def\csname mechanisation:list_has_values\endcsname{}
\expandafter\def\csname mechanisation:list_sound\endcsname{}
\expandafter\def\csname mechanisation:list_typed\endcsname{}
\expandafter\def\csname mechanisation:lit\endcsname{}
\expandafter\def\csname mechanisation:lit_comparable\endcsname{}
\expandafter\def\csname mechanisation:lit_subty_base\endcsname{}
\expandafter\def\csname mechanisation:literal_false\endcsname{}
\expandafter\def\csname mechanisation:literal_sound\endcsname{}
\expandafter\def\csname mechanisation:literal_type\endcsname{}
\expandafter\def\csname mechanisation:loadable\endcsname{}
\expandafter\def\csname mechanisation:loaded\endcsname{}
\expandafter\def\csname mechanisation:loaded_module\endcsname{}
\expandafter\def\csname mechanisation:loaded_upd\endcsname{}
\expandafter\def\csname mechanisation:loaded_wf_inst\endcsname{}
\expandafter\def\csname mechanisation:loads\endcsname{}
\expandafter\def\csname mechanisation:loads_all\endcsname{}
\expandafter\def\csname mechanisation:loads_all_Nil\endcsname{}
\expandafter\def\csname mechanisation:loads_all_in\endcsname{}
\expandafter\def\csname mechanisation:loads_completeness_eventually\endcsname{}
\expandafter\def\csname mechanisation:Correctness.loads_dom\endcsname{}
\expandafter\def\csname mechanisation:TopLevel.loads_dom\endcsname{}
\expandafter\def\csname mechanisation:loads_dom_body\endcsname{}
\expandafter\def\csname mechanisation:loads_dom_skip\endcsname{}
\expandafter\def\csname mechanisation:Correctness.loads_domintros\endcsname{}
\expandafter\def\csname mechanisation:LoadsTermination.loads_domintros\endcsname{}
\expandafter\def\csname mechanisation:TopLevel.loads_domintros\endcsname{}
\expandafter\def\csname mechanisation:loads_fresh\endcsname{}
\expandafter\def\csname mechanisation:loads_imports_dom\endcsname{}
\expandafter\def\csname mechanisation:loads_list\endcsname{}
\expandafter\def\csname mechanisation:loads_member\endcsname{}
\expandafter\def\csname mechanisation:loads_ordered\endcsname{}
\expandafter\def\csname mechanisation:loads_prefix\endcsname{}
\expandafter\def\csname mechanisation:Correctness.loads_psimps\endcsname{}
\expandafter\def\csname mechanisation:TopLevel.loads_psimps\endcsname{}
\expandafter\def\csname mechanisation:loads_set\endcsname{}
\expandafter\def\csname mechanisation:loads_soundness\endcsname{}
\expandafter\def\csname mechanisation:locate\endcsname{}
\expandafter\def\csname mechanisation:locate_Ok\endcsname{}
\expandafter\def\csname mechanisation:locate_in\endcsname{}
\expandafter\def\csname mechanisation:locate_in_Ok\endcsname{}
\expandafter\def\csname mechanisation:locate_reason\endcsname{}
\expandafter\def\csname mechanisation:located\endcsname{}
\expandafter\def\csname mechanisation:lookup\endcsname{}
\expandafter\def\csname mechanisation:lookup_add_module\endcsname{}
\expandafter\def\csname mechanisation:lookup_ext\endcsname{}
\expandafter\def\csname mechanisation:lookup_qualified_fv\endcsname{}
\expandafter\def\csname mechanisation:lookup_root\endcsname{}
\expandafter\def\csname mechanisation:lookup_scheme\endcsname{}
\expandafter\def\csname mechanisation:lookup_wf\endcsname{}
\expandafter\def\csname mechanisation:main\endcsname{}
\expandafter\def\csname mechanisation:map2_replicate\endcsname{}
\expandafter\def\csname mechanisation:map_fst_instantiate\endcsname{}
\expandafter\def\csname mechanisation:map_fuelled_Done\endcsname{}
\expandafter\def\csname mechanisation:map_of_filter_key\endcsname{}
\expandafter\def\csname mechanisation:map_of_keys\endcsname{}
\expandafter\def\csname mechanisation:Util.map_of_list_all2\endcsname{}
\expandafter\def\csname mechanisation:TopLevel.map_of_list_all2\endcsname{}
\expandafter\def\csname mechanisation:map_of_map_snd\endcsname{}
\expandafter\def\csname mechanisation:map_of_nth\endcsname{}
\expandafter\def\csname mechanisation:map_of_zip_map\endcsname{}
\expandafter\def\csname mechanisation:map_of_zip_map_snd\endcsname{}
\expandafter\def\csname mechanisation:map_subst_subst\endcsname{}
\expandafter\def\csname mechanisation:map_sum_bind\endcsname{}
\expandafter\def\csname mechanisation:map_sum_id_Ok\endcsname{}
\expandafter\def\csname mechanisation:map_sum_pair_Ok\endcsname{}
\expandafter\def\csname mechanisation:match\endcsname{}
\expandafter\def\csname mechanisation:match_abort_sound\endcsname{}
\expandafter\def\csname mechanisation:match_all\endcsname{}
\expandafter\def\csname mechanisation:match_all_foldr\endcsname{}
\expandafter\def\csname mechanisation:match_args\endcsname{}
\expandafter\def\csname mechanisation:match_args_bound\endcsname{}
\expandafter\def\csname mechanisation:match_args_clash\endcsname{}
\expandafter\def\csname mechanisation:match_args_seq_Incomparable\endcsname{}
\expandafter\def\csname mechanisation:match_args_seq_Matched\endcsname{}
\expandafter\def\csname mechanisation:match_args_seq_bound\endcsname{}
\expandafter\def\csname mechanisation:match_args_seq_bound_elems\endcsname{}
\expandafter\def\csname mechanisation:match_args_seq_length\endcsname{}
\expandafter\def\csname mechanisation:match_args_unique\endcsname{}
\expandafter\def\csname mechanisation:match_branches\endcsname{}
\expandafter\def\csname mechanisation:match_branches_member\endcsname{}
\expandafter\def\csname mechanisation:match_cases\endcsname{}
\expandafter\def\csname mechanisation:match_cases_entries\endcsname{}
\expandafter\def\csname mechanisation:match_cases_length\endcsname{}
\expandafter\def\csname mechanisation:match_cases_mono\endcsname{}
\expandafter\def\csname mechanisation:match_cases_unbound\endcsname{}
\expandafter\def\csname mechanisation:match_cases_wf\endcsname{}
\expandafter\def\csname mechanisation:match_cases_wf_cxt\endcsname{}
\expandafter\def\csname mechanisation:match_dict\endcsname{}
\expandafter\def\csname mechanisation:match_dict_foldr\endcsname{}
\expandafter\def\csname mechanisation:match_directly\endcsname{}
\expandafter\def\csname mechanisation:match_fail_sound\endcsname{}
\expandafter\def\csname mechanisation:match_fields\endcsname{}
\expandafter\def\csname mechanisation:match_kws\endcsname{}
\expandafter\def\csname mechanisation:match_kws_foldr\endcsname{}
\expandafter\def\csname mechanisation:match_result\endcsname{}
\expandafter\def\csname mechanisation:match_shape\endcsname{}
\expandafter\def\csname mechanisation:match_shape_mono\endcsname{}
\expandafter\def\csname mechanisation:match_shape_upto\endcsname{}
\expandafter\def\csname mechanisation:match_shape_wf\endcsname{}
\expandafter\def\csname mechanisation:match_shapes\endcsname{}
\expandafter\def\csname mechanisation:match_shapes_mono\endcsname{}
\expandafter\def\csname mechanisation:match_shapes_wf\endcsname{}
\expandafter\def\csname mechanisation:match_sound\endcsname{}
\expandafter\def\csname mechanisation:matched_as\endcsname{}
\expandafter\def\csname mechanisation:matched_as_as\endcsname{}
\expandafter\def\csname mechanisation:matched_as_constr\endcsname{}
\expandafter\def\csname mechanisation:matched_as_constr_mono\endcsname{}
\expandafter\def\csname mechanisation:matched_as_constr_wf\endcsname{}
\expandafter\def\csname mechanisation:matched_as_constr_wf_ty\endcsname{}
\expandafter\def\csname mechanisation:matched_as_lift\endcsname{}
\expandafter\def\csname mechanisation:matched_as_literal\endcsname{}
\expandafter\def\csname mechanisation:matched_as_mono\endcsname{}
\expandafter\def\csname mechanisation:matched_as_var\endcsname{}
\expandafter\def\csname mechanisation:matched_as_wf\endcsname{}
\expandafter\def\csname mechanisation:matched_as_wf_ty\endcsname{}
\expandafter\def\csname mechanisation:matched_as_wild\endcsname{}
\expandafter\def\csname mechanisation:may_fail\endcsname{}
\expandafter\def\csname mechanisation:meet\endcsname{}
\expandafter\def\csname mechanisation:meet_class\endcsname{}
\expandafter\def\csname mechanisation:meet_ext\endcsname{}
\expandafter\def\csname mechanisation:meet_float\endcsname{}
\expandafter\def\csname mechanisation:meet_incomparable\endcsname{}
\expandafter\def\csname mechanisation:meet_literal\endcsname{}
\expandafter\def\csname mechanisation:meet_mono\endcsname{}
\expandafter\def\csname mechanisation:meet_wf\endcsname{}
\expandafter\def\csname mechanisation:member\endcsname{}
\expandafter\def\csname mechanisation:member_wf\endcsname{}
\expandafter\def\csname mechanisation:merge\endcsname{}
\expandafter\def\csname mechanisation:merge_above\endcsname{}
\expandafter\def\csname mechanisation:merge_cxt_entry\endcsname{}
\expandafter\def\csname mechanisation:merge_cxt_entry_cases\endcsname{}
\expandafter\def\csname mechanisation:merge_dom\endcsname{}
\expandafter\def\csname mechanisation:merge_entry_TypeVar\endcsname{}
\expandafter\def\csname mechanisation:merge_entry_above\endcsname{}
\expandafter\def\csname mechanisation:merge_entry_above_both\endcsname{}
\expandafter\def\csname mechanisation:merge_entry_fv\endcsname{}
\expandafter\def\csname mechanisation:merge_entry_mono\endcsname{}
\expandafter\def\csname mechanisation:merge_entry_unbound\endcsname{}
\expandafter\def\csname mechanisation:merge_entry_var\endcsname{}
\expandafter\def\csname mechanisation:merge_entry_wf\endcsname{}
\expandafter\def\csname mechanisation:merge_fold_mono\endcsname{}
\expandafter\def\csname mechanisation:merge_fold_wf\endcsname{}
\expandafter\def\csname mechanisation:merge_lookup\endcsname{}
\expandafter\def\csname mechanisation:merge_match\endcsname{}
\expandafter\def\csname mechanisation:merge_match_Matched\endcsname{}
\expandafter\def\csname mechanisation:merge_mono\endcsname{}
\expandafter\def\csname mechanisation:merge_outcome\endcsname{}
\expandafter\def\csname mechanisation:merge_outcome_above\endcsname{}
\expandafter\def\csname mechanisation:merge_outcome_dom\endcsname{}
\expandafter\def\csname mechanisation:merge_outcome_mono\endcsname{}
\expandafter\def\csname mechanisation:merge_outcome_tyvars\endcsname{}
\expandafter\def\csname mechanisation:merge_outcome_var\endcsname{}
\expandafter\def\csname mechanisation:merge_outcome_wf\endcsname{}
\expandafter\def\csname mechanisation:merge_tyvars\endcsname{}
\expandafter\def\csname mechanisation:merge_var\endcsname{}
\expandafter\def\csname mechanisation:merge_wf\endcsname{}
\expandafter\def\csname mechanisation:merges\endcsname{}
\expandafter\def\csname mechanisation:merges_Ok\endcsname{}
\expandafter\def\csname mechanisation:merges_above\endcsname{}
\expandafter\def\csname mechanisation:merges_dom\endcsname{}
\expandafter\def\csname mechanisation:merges_mono\endcsname{}
\expandafter\def\csname mechanisation:merges_tyvars\endcsname{}
\expandafter\def\csname mechanisation:merges_var\endcsname{}
\expandafter\def\csname mechanisation:merges_wf\endcsname{}
\expandafter\def\csname mechanisation:mismatch\endcsname{}
\expandafter\def\csname mechanisation:mismatch_ext\endcsname{}
\expandafter\def\csname mechanisation:mlet_case\endcsname{}
\expandafter\def\csname mechanisation:mlet_outcome\endcsname{}
\expandafter\def\csname mechanisation:mlet_outcome_case\endcsname{}
\expandafter\def\csname mechanisation:mlet_result\endcsname{}
\expandafter\def\csname mechanisation:mod_completeness_eventually\endcsname{}
\expandafter\def\csname mechanisation:mod_det\endcsname{}
\expandafter\def\csname mechanisation:mod_sound\endcsname{}
\expandafter\def\csname mechanisation:mod_soundness\endcsname{}
\expandafter\def\csname mechanisation:mods_completeness_eventually\endcsname{}
\expandafter\def\csname mechanisation:mods_det\endcsname{}
\expandafter\def\csname mechanisation:mods_sound\endcsname{}
\expandafter\def\csname mechanisation:mods_soundness\endcsname{}
\expandafter\def\csname mechanisation:module_attr_entry\endcsname{}
\expandafter\def\csname mechanisation:module_attribute\endcsname{}
\expandafter\def\csname mechanisation:module_attribute_Ok\endcsname{}
\expandafter\def\csname mechanisation:module_attribute_wf\endcsname{}
\expandafter\def\csname mechanisation:module_body\endcsname{}
\expandafter\def\csname mechanisation:module_env\endcsname{}
\expandafter\def\csname mechanisation:module_env_definite\endcsname{}
\expandafter\def\csname mechanisation:module_env_full\endcsname{}
\expandafter\def\csname mechanisation:module_env_inst\endcsname{}
\expandafter\def\csname mechanisation:module_env_lookup\endcsname{}
\expandafter\def\csname mechanisation:module_env_of\endcsname{}
\expandafter\def\csname mechanisation:module_env_of_None\endcsname{}
\expandafter\def\csname mechanisation:module_env_of_Some\endcsname{}
\expandafter\def\csname mechanisation:module_env_of_nonmodule\endcsname{}
\expandafter\def\csname mechanisation:module_member\endcsname{}
\expandafter\def\csname mechanisation:module_member_TypeVar\endcsname{}
\expandafter\def\csname mechanisation:mypy_only_if\endcsname{}
\expandafter\def\csname mechanisation:name\endcsname{}
\expandafter\def\csname mechanisation:name_binding\endcsname{}
\expandafter\def\csname mechanisation:name_of\endcsname{}
\expandafter\def\csname mechanisation:needs\endcsname{}
\expandafter\def\csname mechanisation:needs_eq\endcsname{}
\expandafter\def\csname mechanisation:needs_eq_class\endcsname{}
\expandafter\def\csname mechanisation:needs_eq_dom\endcsname{}
\expandafter\def\csname mechanisation:needs_eq_dom_ext\endcsname{}
\expandafter\def\csname mechanisation:needs_eq_dom_mem\endcsname{}
\expandafter\def\csname mechanisation:needs_eq_ext\endcsname{}
\expandafter\def\csname mechanisation:needs_eq_mono\endcsname{}
\expandafter\def\csname mechanisation:neg_zero\endcsname{}
\expandafter\def\csname mechanisation:negate\endcsname{}
\expandafter\def\csname mechanisation:no_pos\endcsname{}
\expandafter\def\csname mechanisation:nonunion_subty_union\endcsname{}
\expandafter\def\csname mechanisation:not_Returns\endcsname{}
\expandafter\def\csname mechanisation:not_type_name\endcsname{}
\expandafter\def\csname mechanisation:notin_others\endcsname{}
\expandafter\def\csname mechanisation:number_comparable_float\endcsname{}
\expandafter\def\csname mechanisation:numeric_literal\endcsname{}
\expandafter\def\csname mechanisation:object_attribute\endcsname{}
\expandafter\def\csname mechanisation:object_field\endcsname{}
\expandafter\def\csname mechanisation:object_type\endcsname{}
\expandafter\def\csname mechanisation:object_type_inst\endcsname{}
\expandafter\def\csname mechanisation:object_type_subst\endcsname{}
\expandafter\def\csname mechanisation:object_type_subty\endcsname{}
\expandafter\def\csname mechanisation:or_else\endcsname{}
\expandafter\def\csname mechanisation:or_fail_sound\endcsname{}
\expandafter\def\csname mechanisation:or_false_sound\endcsname{}
\expandafter\def\csname mechanisation:or_nonbool_sound\endcsname{}
\expandafter\def\csname mechanisation:or_true_sound\endcsname{}
\expandafter\def\csname mechanisation:ordered\endcsname{}
\expandafter\def\csname mechanisation:ordered_append\endcsname{}
\expandafter\def\csname mechanisation:ordered_mono\endcsname{}
\expandafter\def\csname mechanisation:outcome\endcsname{}
\expandafter\def\csname mechanisation:overload\endcsname{}
\expandafter\def\csname mechanisation:overloads\endcsname{}
\expandafter\def\csname mechanisation:override_Assigns\endcsname{}
\expandafter\def\csname mechanisation:override_outcome\endcsname{}
\expandafter\def\csname mechanisation:params_cxt\endcsname{}
\expandafter\def\csname mechanisation:params_cxt_Ok_wf\endcsname{}
\expandafter\def\csname mechanisation:params_cxt_wf\endcsname{}
\expandafter\def\csname mechanisation:pass_sound\endcsname{}
\expandafter\def\csname mechanisation:pat\endcsname{}
\expandafter\def\csname mechanisation:pat_bound_stmt\endcsname{}
\expandafter\def\csname mechanisation:pat_bound_top\endcsname{}
\expandafter\def\csname mechanisation:pat_sound\endcsname{}
\expandafter\def\csname mechanisation:pat_sound_lift\endcsname{}
\expandafter\def\csname mechanisation:pattern_bindings\endcsname{}
\expandafter\def\csname mechanisation:pattern_bindings_Ok\endcsname{}
\expandafter\def\csname mechanisation:pattern_bindings_check\endcsname{}
\expandafter\def\csname mechanisation:pattern_bindings_check_wf\endcsname{}
\expandafter\def\csname mechanisation:pattern_bindings_dom\endcsname{}
\expandafter\def\csname mechanisation:pattern_bindings_map2_dom\endcsname{}
\expandafter\def\csname mechanisation:pattern_bindings_map_dom\endcsname{}
\expandafter\def\csname mechanisation:pattern_bindings_sound\endcsname{}
\expandafter\def\csname mechanisation:pattern_bindings_wf\endcsname{}
\expandafter\def\csname mechanisation:pattern_class_value\endcsname{}
\expandafter\def\csname mechanisation:pos\endcsname{}
\expandafter\def\csname mechanisation:possibly_unassigned\endcsname{}
\expandafter\def\csname mechanisation:possibly_unassigned_above\endcsname{}
\expandafter\def\csname mechanisation:possibly_unassigned_unbound\endcsname{}
\expandafter\def\csname mechanisation:possibly_unassigned_wf\endcsname{}
\expandafter\def\csname mechanisation:predefined_classes\endcsname{}
\expandafter\def\csname mechanisation:predefined_cxt_closed\endcsname{}
\expandafter\def\csname mechanisation:predefined_cxt_wf\endcsname{}
\expandafter\def\csname mechanisation:predefined_env\endcsname{}
\expandafter\def\csname mechanisation:predefined_lists\endcsname{}
\expandafter\def\csname mechanisation:predefined_not_unbound\endcsname{}
\expandafter\def\csname mechanisation:predefined_typings\endcsname{}
\expandafter\def\csname mechanisation:prefix_of\endcsname{}
\expandafter\def\csname mechanisation:prevented\endcsname{}
\expandafter\def\csname mechanisation:prim\endcsname{}
\expandafter\def\csname mechanisation:prim_entry_callable\endcsname{}
\expandafter\def\csname mechanisation:prim_entry_types\endcsname{}
\expandafter\def\csname mechanisation:prim_exit_typed\endcsname{}
\expandafter\def\csname mechanisation:prim_len_typed\endcsname{}
\expandafter\def\csname mechanisation:prim_meaning\endcsname{}
\expandafter\def\csname mechanisation:prim_meaning_typed\endcsname{}
\expandafter\def\csname mechanisation:prim_name\endcsname{}
\expandafter\def\csname mechanisation:prim_of_name\endcsname{}
\expandafter\def\csname mechanisation:prim_operand\endcsname{}
\expandafter\def\csname mechanisation:prim_round_typed\endcsname{}
\expandafter\def\csname mechanisation:prim_subtype\endcsname{}
\expandafter\def\csname mechanisation:prim_subtype_subty\endcsname{}
\expandafter\def\csname mechanisation:prim_ty\endcsname{}
\expandafter\def\csname mechanisation:prim_typed\endcsname{}
\expandafter\def\csname mechanisation:print_sound\endcsname{}
\expandafter\def\csname mechanisation:program\endcsname{}
\expandafter\def\csname mechanisation:program_completeness\endcsname{}
\expandafter\def\csname mechanisation:program_det\endcsname{}
\expandafter\def\csname mechanisation:program_soundness\endcsname{}
\expandafter\def\csname mechanisation:proper_prefix_of\endcsname{}
\expandafter\def\csname mechanisation:proper_prefixes\endcsname{}
\expandafter\def\csname mechanisation:LoadsTermination.proper_prefixes_chain\endcsname{}
\expandafter\def\csname mechanisation:TopLevel.proper_prefixes_chain\endcsname{}
\expandafter\def\csname mechanisation:qual_generator_fail_sound\endcsname{}
\expandafter\def\csname mechanisation:qual_generator_nonseq_sound\endcsname{}
\expandafter\def\csname mechanisation:qual_generator_sound\endcsname{}
\expandafter\def\csname mechanisation:qual_guard_fail_sound\endcsname{}
\expandafter\def\csname mechanisation:qual_guard_false_sound\endcsname{}
\expandafter\def\csname mechanisation:qual_guard_nonbool_sound\endcsname{}
\expandafter\def\csname mechanisation:qual_guard_true_sound\endcsname{}
\expandafter\def\csname mechanisation:qualifier\endcsname{}
\expandafter\def\csname mechanisation:quals\endcsname{}
\expandafter\def\csname mechanisation:quals_Ok_wf\endcsname{}
\expandafter\def\csname mechanisation:quals_nil_sound\endcsname{}
\expandafter\def\csname mechanisation:range_ancestors\endcsname{}
\expandafter\def\csname mechanisation:range_base\endcsname{}
\expandafter\def\csname mechanisation:range_class\endcsname{}
\expandafter\def\csname mechanisation:Extension.range_class_wf\endcsname{}
\expandafter\def\csname mechanisation:ValueTyping.range_class_wf\endcsname{}
\expandafter\def\csname mechanisation:range_dom\endcsname{}
\expandafter\def\csname mechanisation:range_fields\endcsname{}
\expandafter\def\csname mechanisation:range_has_values\endcsname{}
\expandafter\def\csname mechanisation:range_lookup\endcsname{}
\expandafter\def\csname mechanisation:range_not_ancestor\endcsname{}
\expandafter\def\csname mechanisation:range_not_ancestor_upto\endcsname{}
\expandafter\def\csname mechanisation:Extension.range_params\endcsname{}
\expandafter\def\csname mechanisation:Match.range_params\endcsname{}
\expandafter\def\csname mechanisation:range_seq\endcsname{}
\expandafter\def\csname mechanisation:reason\endcsname{}
\expandafter\def\csname mechanisation:redeclaration\endcsname{}
\expandafter\def\csname mechanisation:redeclared\endcsname{}
\expandafter\def\csname mechanisation:redeclared_None\endcsname{}
\expandafter\def\csname mechanisation:region_table\endcsname{}
\expandafter\def\csname mechanisation:region_table_classes\endcsname{}
\expandafter\def\csname mechanisation:region_table_subset\endcsname{}
\expandafter\def\csname mechanisation:region_table_wf\endcsname{}
\expandafter\def\csname mechanisation:rel_option_map_of_zip\endcsname{}
\expandafter\def\csname mechanisation:remaining\endcsname{}
\expandafter\def\csname mechanisation:remaining_as\endcsname{}
\expandafter\def\csname mechanisation:remaining_constr\endcsname{}
\expandafter\def\csname mechanisation:remaining_constr_mono\endcsname{}
\expandafter\def\csname mechanisation:remaining_dict\endcsname{}
\expandafter\def\csname mechanisation:remaining_lift\endcsname{}
\expandafter\def\csname mechanisation:remaining_list\endcsname{}
\expandafter\def\csname mechanisation:remaining_literal_bool\endcsname{}
\expandafter\def\csname mechanisation:remaining_literal_none\endcsname{}
\expandafter\def\csname mechanisation:remaining_literal_other\endcsname{}
\expandafter\def\csname mechanisation:remaining_literal_prim\endcsname{}
\expandafter\def\csname mechanisation:remaining_mono\endcsname{}
\expandafter\def\csname mechanisation:remaining_tuple_other\endcsname{}
\expandafter\def\csname mechanisation:remaining_wf\endcsname{}
\expandafter\def\csname mechanisation:repeat_list\endcsname{}
\expandafter\def\csname mechanisation:repeat_str\endcsname{}
\expandafter\def\csname mechanisation:resolve\endcsname{}
\expandafter\def\csname mechanisation:resolve_binop\endcsname{}
\expandafter\def\csname mechanisation:resolve_binop_ext\endcsname{}
\expandafter\def\csname mechanisation:resolve_binop_overload\endcsname{}
\expandafter\def\csname mechanisation:resolve_binop_union\endcsname{}
\expandafter\def\csname mechanisation:resolve_binop_union_cases\endcsname{}
\expandafter\def\csname mechanisation:resolve_binop_union_ext\endcsname{}
\expandafter\def\csname mechanisation:resolve_binop_union_wf\endcsname{}
\expandafter\def\csname mechanisation:resolve_name\endcsname{}
\expandafter\def\csname mechanisation:resolve_name_TypeVar\endcsname{}
\expandafter\def\csname mechanisation:resolve_name_fv\endcsname{}
\expandafter\def\csname mechanisation:resolve_name_lookup\endcsname{}
\expandafter\def\csname mechanisation:resolve_name_wf\endcsname{}
\expandafter\def\csname mechanisation:resolve_type\endcsname{}
\expandafter\def\csname mechanisation:resolve_type'\endcsname{}
\expandafter\def\csname mechanisation:resolve_type'_ext\endcsname{}
\expandafter\def\csname mechanisation:resolve_type'_wf\endcsname{}
\expandafter\def\csname mechanisation:resolve_type_class\endcsname{}
\expandafter\def\csname mechanisation:resolve_type_ext\endcsname{}
\expandafter\def\csname mechanisation:resolve_type_fun_mono\endcsname{}
\expandafter\def\csname mechanisation:resolve_type_head\endcsname{}
\expandafter\def\csname mechanisation:resolve_type_subscript_class\endcsname{}
\expandafter\def\csname mechanisation:resolve_type_wf\endcsname{}
\expandafter\def\csname mechanisation:resolve_unop\endcsname{}
\expandafter\def\csname mechanisation:resolve_unop_ext\endcsname{}
\expandafter\def\csname mechanisation:resolve_unop_overload\endcsname{}
\expandafter\def\csname mechanisation:resolve_unop_wf\endcsname{}
\expandafter\def\csname mechanisation:result\endcsname{}
\expandafter\def\csname mechanisation:result_of\endcsname{}
\expandafter\def\csname mechanisation:result_typed\endcsname{}
\expandafter\def\csname mechanisation:result_typed_sub\endcsname{}
\expandafter\def\csname mechanisation:results_typed\endcsname{}
\expandafter\def\csname mechanisation:return_none_sound\endcsname{}
\expandafter\def\csname mechanisation:return_sound\endcsname{}
\expandafter\def\csname mechanisation:returns\endcsname{}
\expandafter\def\csname mechanisation:root\endcsname{}
\expandafter\def\csname mechanisation:TopLevel.root_variables\endcsname{}
\expandafter\def\csname mechanisation:WellFormedTopLevel.root_variables\endcsname{}
\expandafter\def\csname mechanisation:roots\endcsname{}
\expandafter\def\csname mechanisation:roots_from_names_disjoint\endcsname{}
\expandafter\def\csname mechanisation:round_even\endcsname{}
\expandafter\def\csname mechanisation:rule\endcsname{}
\expandafter\def\csname mechanisation:rule_sound\endcsname{}
\expandafter\def\csname mechanisation:run_comp\endcsname{}
\expandafter\def\csname mechanisation:run_comp_step\endcsname{}
\expandafter\def\csname mechanisation:run_elif\endcsname{}
\expandafter\def\csname mechanisation:run_elif_step\endcsname{}
\expandafter\def\csname mechanisation:run_entries\endcsname{}
\expandafter\def\csname mechanisation:run_entries_step\endcsname{}
\expandafter\def\csname mechanisation:run_expr\endcsname{}
\expandafter\def\csname mechanisation:run_expr_step\endcsname{}
\expandafter\def\csname mechanisation:run_exprs\endcsname{}
\expandafter\def\csname mechanisation:run_exprs_step\endcsname{}
\expandafter\def\csname mechanisation:run_fuel_code\endcsname{}
\expandafter\def\csname mechanisation:run_gen\endcsname{}
\expandafter\def\csname mechanisation:run_gen_step\endcsname{}
\expandafter\def\csname mechanisation:run_import_loads\endcsname{}
\expandafter\def\csname mechanisation:run_import_loads_step\endcsname{}
\expandafter\def\csname mechanisation:run_imports_loads\endcsname{}
\expandafter\def\csname mechanisation:run_imports_loads_step\endcsname{}
\expandafter\def\csname mechanisation:run_loads\endcsname{}
\expandafter\def\csname mechanisation:run_loads_fuel_code\endcsname{}
\expandafter\def\csname mechanisation:run_loads_induct\endcsname{}
\expandafter\def\csname mechanisation:run_loads_step\endcsname{}
\expandafter\def\csname mechanisation:run_loads_step_code\endcsname{}
\expandafter\def\csname mechanisation:run_loads_steps_def\endcsname{}
\expandafter\def\csname mechanisation:run_mod\endcsname{}
\expandafter\def\csname mechanisation:run_mods\endcsname{}
\expandafter\def\csname mechanisation:run_program\endcsname{}
\expandafter\def\csname mechanisation:run_quals\endcsname{}
\expandafter\def\csname mechanisation:run_quals_step\endcsname{}
\expandafter\def\csname mechanisation:run_step_code\endcsname{}
\expandafter\def\csname mechanisation:run_steps_def\endcsname{}
\expandafter\def\csname mechanisation:run_stmt\endcsname{}
\expandafter\def\csname mechanisation:run_stmt_step\endcsname{}
\expandafter\def\csname mechanisation:run_submod_loads\endcsname{}
\expandafter\def\csname mechanisation:run_submod_loads_step\endcsname{}
\expandafter\def\csname mechanisation:run_top\endcsname{}
\expandafter\def\csname mechanisation:scheme_instance_typed\endcsname{}
\expandafter\def\csname mechanisation:scheme_of\endcsname{}
\expandafter\def\csname mechanisation:scheme_of_Some\endcsname{}
\expandafter\def\csname mechanisation:scheme_of_name\endcsname{}
\expandafter\def\csname mechanisation:scheme_of_name_wf\endcsname{}
\expandafter\def\csname mechanisation:scope_stmt\endcsname{}
\expandafter\def\csname mechanisation:scope_stmt_Some\endcsname{}
\expandafter\def\csname mechanisation:scope_top\endcsname{}
\expandafter\def\csname mechanisation:scope_top_Some\endcsname{}
\expandafter\def\csname mechanisation:select\endcsname{}
\expandafter\def\csname mechanisation:seq_compose\endcsname{}
\expandafter\def\csname mechanisation:seq_compose_match\endcsname{}
\expandafter\def\csname mechanisation:seq_exit_sound\endcsname{}
\expandafter\def\csname mechanisation:seq_result\endcsname{}
\expandafter\def\csname mechanisation:seq_result_match_wf\endcsname{}
\expandafter\def\csname mechanisation:seq_result_wf\endcsname{}
\expandafter\def\csname mechanisation:seq_sound\endcsname{}
\expandafter\def\csname mechanisation:sequence_kind\endcsname{}
\expandafter\def\csname mechanisation:set_setitem\endcsname{}
\expandafter\def\csname mechanisation:set_update\endcsname{}
\expandafter\def\csname mechanisation:setitem\endcsname{}
\expandafter\def\csname mechanisation:settled\endcsname{}
\expandafter\def\csname mechanisation:settled_good\endcsname{}
\expandafter\def\csname mechanisation:settled_predefined\endcsname{}
\expandafter\def\csname mechanisation:shadow\endcsname{}
\expandafter\def\csname mechanisation:shadow_Nil\endcsname{}
\expandafter\def\csname mechanisation:shadow_wf\endcsname{}
\expandafter\def\csname mechanisation:shape\endcsname{}
\expandafter\def\csname mechanisation:shape_type\endcsname{}
\expandafter\def\csname mechanisation:shape_typed\endcsname{}
\expandafter\def\csname mechanisation:shapes\endcsname{}
\expandafter\def\csname mechanisation:shapes_mono\endcsname{}
\expandafter\def\csname mechanisation:shapes_result\endcsname{}
\expandafter\def\csname mechanisation:shapes_result_wf\endcsname{}
\expandafter\def\csname mechanisation:shapes_seq\endcsname{}
\expandafter\def\csname mechanisation:shapes_seq_mono\endcsname{}
\expandafter\def\csname mechanisation:shapes_seq_wf\endcsname{}
\expandafter\def\csname mechanisation:shapes_wf\endcsname{}
\expandafter\def\csname mechanisation:shapes_wfD\endcsname{}
\expandafter\def\csname mechanisation:short_name\endcsname{}
\expandafter\def\csname mechanisation:signature_entry\endcsname{}
\expandafter\def\csname mechanisation:signature_entry_fv\endcsname{}
\expandafter\def\csname mechanisation:signature_entry_var\endcsname{}
\expandafter\def\csname mechanisation:signature_not_module\endcsname{}
\expandafter\def\csname mechanisation:size_fmap_lookup\endcsname{}
\expandafter\def\csname mechanisation:size_list_elem\endcsname{}
\expandafter\def\csname mechanisation:size_list_fst\endcsname{}
\expandafter\def\csname mechanisation:size_list_node_fst\endcsname{}
\expandafter\def\csname mechanisation:size_list_node_snd\endcsname{}
\expandafter\def\csname mechanisation:size_list_snd\endcsname{}
\expandafter\def\csname mechanisation:size_list_snd_elem\endcsname{}
\expandafter\def\csname mechanisation:size_list_snd_elem'\endcsname{}
\expandafter\def\csname mechanisation:size_list_zip_elem\endcsname{}
\expandafter\def\csname mechanisation:size_located_measure\endcsname{}
\expandafter\def\csname mechanisation:size_located_node\endcsname{}
\expandafter\def\csname mechanisation:size_node_as\endcsname{}
\expandafter\def\csname mechanisation:size_node_elem\endcsname{}
\expandafter\def\csname mechanisation:size_node_pair_fst_elem\endcsname{}
\expandafter\def\csname mechanisation:size_node_pair_snd_elem\endcsname{}
\expandafter\def\csname mechanisation:size_node_snd_elem\endcsname{}
\expandafter\def\csname mechanisation:size_node_snd_elem'\endcsname{}
\expandafter\def\csname mechanisation:size_prod_pair\endcsname{}
\expandafter\def\csname mechanisation:size_sub_pat\endcsname{}
\expandafter\def\csname mechanisation:sized\endcsname{}
\expandafter\def\csname mechanisation:sized_subst\endcsname{}
\expandafter\def\csname mechanisation:sorted_list_of_fmap_lookup\endcsname{}
\expandafter\def\csname mechanisation:sorted_list_of_fmap_lookupI\endcsname{}
\expandafter\def\csname mechanisation:sound_comp\endcsname{}
\expandafter\def\csname mechanisation:sound_compD\endcsname{}
\expandafter\def\csname mechanisation:sound_elif\endcsname{}
\expandafter\def\csname mechanisation:sound_elifI\endcsname{}
\expandafter\def\csname mechanisation:sound_entries\endcsname{}
\expandafter\def\csname mechanisation:sound_entriesD\endcsname{}
\expandafter\def\csname mechanisation:sound_expr\endcsname{}
\expandafter\def\csname mechanisation:sound_exprI\endcsname{}
\expandafter\def\csname mechanisation:sound_expr_check_at\endcsname{}
\expandafter\def\csname mechanisation:sound_expr_class\endcsname{}
\expandafter\def\csname mechanisation:sound_expr_has_type_at\endcsname{}
\expandafter\def\csname mechanisation:sound_expr_module\endcsname{}
\expandafter\def\csname mechanisation:sound_expr_module_env\endcsname{}
\expandafter\def\csname mechanisation:sound_expr_name\endcsname{}
\expandafter\def\csname mechanisation:sound_expr_synthI\endcsname{}
\expandafter\def\csname mechanisation:sound_expr_synth_at\endcsname{}
\expandafter\def\csname mechanisation:sound_expr_typedI\endcsname{}
\expandafter\def\csname mechanisation:sound_exprs\endcsname{}
\expandafter\def\csname mechanisation:sound_exprs_abort\endcsname{}
\expandafter\def\csname mechanisation:sound_exprs_typed\endcsname{}
\expandafter\def\csname mechanisation:sound_gen\endcsname{}
\expandafter\def\csname mechanisation:sound_name\endcsname{}
\expandafter\def\csname mechanisation:sound_name_None\endcsname{}
\expandafter\def\csname mechanisation:sound_name_attr\endcsname{}
\expandafter\def\csname mechanisation:sound_name_module\endcsname{}
\expandafter\def\csname mechanisation:sound_quals\endcsname{}
\expandafter\def\csname mechanisation:sound_stmt\endcsname{}
\expandafter\def\csname mechanisation:sound_stmtI\endcsname{}
\expandafter\def\csname mechanisation:sound_stmt_at\endcsname{}
\expandafter\def\csname mechanisation:Correctness.soundness\endcsname{}
\expandafter\def\csname mechanisation:TopLevel.soundness\endcsname{}
\expandafter\def\csname mechanisation:soundness_top\endcsname{}
\expandafter\def\csname mechanisation:split\endcsname{}
\expandafter\def\csname mechanisation:split_constr_constr_mono\endcsname{}
\expandafter\def\csname mechanisation:split_constr_constr_wf\endcsname{}
\expandafter\def\csname mechanisation:split_mono\endcsname{}
\expandafter\def\csname mechanisation:split_rest_constr_mono\endcsname{}
\expandafter\def\csname mechanisation:split_rest_constr_wf\endcsname{}
\expandafter\def\csname mechanisation:split_wf\endcsname{}
\expandafter\def\csname mechanisation:splits\endcsname{}
\expandafter\def\csname mechanisation:stable\endcsname{}
\expandafter\def\csname mechanisation:stableD\endcsname{}
\expandafter\def\csname mechanisation:stable_bind\endcsname{}
\expandafter\def\csname mechanisation:stable_bind_table\endcsname{}
\expandafter\def\csname mechanisation:stable_check_module_pair\endcsname{}
\expandafter\def\csname mechanisation:stable_guard\endcsname{}
\expandafter\def\csname mechanisation:stable_locate_in\endcsname{}
\expandafter\def\csname mechanisation:stable_map_sum\endcsname{}
\expandafter\def\csname mechanisation:stable_module\endcsname{}
\expandafter\def\csname mechanisation:stable_module_mono\endcsname{}
\expandafter\def\csname mechanisation:stable_pair\endcsname{}
\expandafter\def\csname mechanisation:stable_return\endcsname{}
\expandafter\def\csname mechanisation:stable_wrap\endcsname{}
\expandafter\def\csname mechanisation:static_outcome\endcsname{}
\expandafter\def\csname mechanisation:stmt\endcsname{}
\expandafter\def\csname mechanisation:str\endcsname{}
\expandafter\def\csname mechanisation:str_elems\endcsname{}
\expandafter\def\csname mechanisation:str_operand\endcsname{}
\expandafter\def\csname mechanisation:stub_needed\endcsname{}
\expandafter\def\csname mechanisation:submod\endcsname{}
\expandafter\def\csname mechanisation:submod_env\endcsname{}
\expandafter\def\csname mechanisation:submod_loads\endcsname{}
\expandafter\def\csname mechanisation:LoadsTermination.submod_loads_dom\endcsname{}
\expandafter\def\csname mechanisation:TopLevel.submod_loads_dom\endcsname{}
\expandafter\def\csname mechanisation:submod_loads_list\endcsname{}
\expandafter\def\csname mechanisation:submods_env\endcsname{}
\expandafter\def\csname mechanisation:submods_lookup\endcsname{}
\expandafter\def\csname mechanisation:submods_of_list\endcsname{}
\expandafter\def\csname mechanisation:submodules\endcsname{}
\expandafter\def\csname mechanisation:subscript_args\endcsname{}
\expandafter\def\csname mechanisation:subscript_fail_sound\endcsname{}
\expandafter\def\csname mechanisation:subscript_result\endcsname{}
\expandafter\def\csname mechanisation:subscript_sound\endcsname{}
\expandafter\def\csname mechanisation:subscript_str\endcsname{}
\expandafter\def\csname mechanisation:subscript_type\endcsname{}
\expandafter\def\csname mechanisation:subscript_type_ext\endcsname{}
\expandafter\def\csname mechanisation:subscript_type_wf\endcsname{}
\expandafter\def\csname mechanisation:subst\endcsname{}
\expandafter\def\csname mechanisation:subst_Nil\endcsname{}
\expandafter\def\csname mechanisation:subst_TyVar\endcsname{}
\expandafter\def\csname mechanisation:subst_base_type_lit\endcsname{}
\expandafter\def\csname mechanisation:subst_closed\endcsname{}
\expandafter\def\csname mechanisation:subst_composable\endcsname{}
\expandafter\def\csname mechanisation:subst_cong\endcsname{}
\expandafter\def\csname mechanisation:subst_equiv\endcsname{}
\expandafter\def\csname mechanisation:Types.subst_fresh\endcsname{}
\expandafter\def\csname mechanisation:Instances.subst_fresh\endcsname{}
\expandafter\def\csname mechanisation:subst_subst\endcsname{}
\expandafter\def\csname mechanisation:subst_subty\endcsname{}
\expandafter\def\csname mechanisation:subty\endcsname{}
\expandafter\def\csname mechanisation:subty_ancestor\endcsname{}
\expandafter\def\csname mechanisation:subty_ancestors_upto\endcsname{}
\expandafter\def\csname mechanisation:subty_callable_inv\endcsname{}
\expandafter\def\csname mechanisation:subty_callable_inv'\endcsname{}
\expandafter\def\csname mechanisation:subty_class_class\endcsname{}
\expandafter\def\csname mechanisation:subty_class_fields\endcsname{}
\expandafter\def\csname mechanisation:subty_class_inv\endcsname{}
\expandafter\def\csname mechanisation:subty_class_inv'\endcsname{}
\expandafter\def\csname mechanisation:subty_composable\endcsname{}
\expandafter\def\csname mechanisation:subty_dict_inv\endcsname{}
\expandafter\def\csname mechanisation:subty_dict_inv'\endcsname{}
\expandafter\def\csname mechanisation:subty_ext\endcsname{}
\expandafter\def\csname mechanisation:subty_ext_imp\endcsname{}
\expandafter\def\csname mechanisation:subty_ext_rev\endcsname{}
\expandafter\def\csname mechanisation:subty_list_iff\endcsname{}
\expandafter\def\csname mechanisation:subty_list_inv\endcsname{}
\expandafter\def\csname mechanisation:subty_list_inv'\endcsname{}
\expandafter\def\csname mechanisation:subty_literal_inv\endcsname{}
\expandafter\def\csname mechanisation:subty_literal_inv'\endcsname{}
\expandafter\def\csname mechanisation:subty_never_inv\endcsname{}
\expandafter\def\csname mechanisation:subty_prim_iff\endcsname{}
\expandafter\def\csname mechanisation:subty_prim_prim\endcsname{}
\expandafter\def\csname mechanisation:subty_range\endcsname{}
\expandafter\def\csname mechanisation:subty_sized_inv\endcsname{}
\expandafter\def\csname mechanisation:subty_structured_inv\endcsname{}
\expandafter\def\csname mechanisation:subty_subtype_cases\endcsname{}
\expandafter\def\csname mechanisation:subty_supertype_cases\endcsname{}
\expandafter\def\csname mechanisation:subty_trans\endcsname{}
\expandafter\def\csname mechanisation:subty_tuple_inv\endcsname{}
\expandafter\def\csname mechanisation:subty_tuple_inv'\endcsname{}
\expandafter\def\csname mechanisation:subtyping_rule\endcsname{}
\expandafter\def\csname mechanisation:subtyping_rule_ext\endcsname{}
\expandafter\def\csname mechanisation:subtys\endcsname{}
\expandafter\def\csname mechanisation:subtys_Nil\endcsname{}
\expandafter\def\csname mechanisation:subtys_list_all2\endcsname{}
\expandafter\def\csname mechanisation:synth_Ok_wf\endcsname{}
\expandafter\def\csname mechanisation:synth_at_Ok_wf\endcsname{}
\expandafter\def\csname mechanisation:synth_at_wf_ty\endcsname{}
\expandafter\def\csname mechanisation:synth_call\endcsname{}
\expandafter\def\csname mechanisation:synth_call_Ok_wf\endcsname{}
\expandafter\def\csname mechanisation:synth_call_callable\endcsname{}
\expandafter\def\csname mechanisation:synth_cond\endcsname{}
\expandafter\def\csname mechanisation:synth_expr\endcsname{}
\expandafter\def\csname mechanisation:synth_expr_at\endcsname{}
\expandafter\def\csname mechanisation:synth_failure\endcsname{}
\expandafter\def\csname mechanisation:synth_mono\endcsname{}
\expandafter\def\csname mechanisation:synth_wf\endcsname{}
\expandafter\def\csname mechanisation:synth_wf_ty\endcsname{}
\expandafter\def\csname mechanisation:termination_kind\endcsname{}
\expandafter\def\csname mechanisation:the_elems\endcsname{}
\expandafter\def\csname mechanisation:the_int\endcsname{}
\expandafter\def\csname mechanisation:the_str\endcsname{}
\expandafter\def\csname mechanisation:those_Some\endcsname{}
\expandafter\def\csname mechanisation:those_sum\endcsname{}
\expandafter\def\csname mechanisation:those_sum_Ok\endcsname{}
\expandafter\def\csname mechanisation:those_sum_all_Ok\endcsname{}
\expandafter\def\csname mechanisation:those_sum_append\endcsname{}
\expandafter\def\csname mechanisation:those_sum_eq\endcsname{}
\expandafter\def\csname mechanisation:those_sum_map_Ok\endcsname{}
\expandafter\def\csname mechanisation:those_sum_map_Ok_all\endcsname{}
\expandafter\def\csname mechanisation:those_sum_map_Ok_elem\endcsname{}
\expandafter\def\csname mechanisation:those_sum_map_Ok_id\endcsname{}
\expandafter\def\csname mechanisation:tl_variables_snoc\endcsname{}
\expandafter\def\csname mechanisation:to_float\endcsname{}
\expandafter\def\csname mechanisation:top_det\endcsname{}
\expandafter\def\csname mechanisation:top_sound\endcsname{}
\expandafter\def\csname mechanisation:top_stmt\endcsname{}
\expandafter\def\csname mechanisation:tree\endcsname{}
\expandafter\def\csname mechanisation:tree_extend\endcsname{}
\expandafter\def\csname mechanisation:tree_module\endcsname{}
\expandafter\def\csname mechanisation:tree_upd\endcsname{}
\expandafter\def\csname mechanisation:tree_wf\endcsname{}
\expandafter\def\csname mechanisation:true\endcsname{}
\expandafter\def\csname mechanisation:trunc\endcsname{}
\expandafter\def\csname mechanisation:tuple_at_nontuple\endcsname{}
\expandafter\def\csname mechanisation:tuple_fail_sound\endcsname{}
\expandafter\def\csname mechanisation:tuple_has_values\endcsname{}
\expandafter\def\csname mechanisation:tuple_overload\endcsname{}
\expandafter\def\csname mechanisation:tuple_sound\endcsname{}
\expandafter\def\csname mechanisation:tuple_typed\endcsname{}
\expandafter\def\csname mechanisation:ty\endcsname{}
\expandafter\def\csname mechanisation:ty_expr\endcsname{}
\expandafter\def\csname mechanisation:ty_scheme\endcsname{}
\expandafter\def\csname mechanisation:type_args\endcsname{}
\expandafter\def\csname mechanisation:type_args_bindings_wf\endcsname{}
\expandafter\def\csname mechanisation:type_args_class_range\endcsname{}
\expandafter\def\csname mechanisation:type_args_ext\endcsname{}
\expandafter\def\csname mechanisation:type_args_induct\endcsname{}
\expandafter\def\csname mechanisation:type_args_mono\endcsname{}
\expandafter\def\csname mechanisation:Semantics.type_args_of\endcsname{}
\expandafter\def\csname mechanisation:Subtyping.type_args_of\endcsname{}
\expandafter\def\csname mechanisation:type_args_of_elem\endcsname{}
\expandafter\def\csname mechanisation:type_args_of_length\endcsname{}
\expandafter\def\csname mechanisation:type_args_of_nth\endcsname{}
\expandafter\def\csname mechanisation:type_args_range\endcsname{}
\expandafter\def\csname mechanisation:type_args_seq\endcsname{}
\expandafter\def\csname mechanisation:type_args_seq_ext\endcsname{}
\expandafter\def\csname mechanisation:type_args_union_left_range\endcsname{}
\expandafter\def\csname mechanisation:type_args_union_range\endcsname{}
\expandafter\def\csname mechanisation:type_args_wf\endcsname{}
\expandafter\def\csname mechanisation:type_context\endcsname{}
\expandafter\def\csname mechanisation:type_context_alias\endcsname{}
\expandafter\def\csname mechanisation:type_context_class\endcsname{}
\expandafter\def\csname mechanisation:type_context_dataclass_wf\endcsname{}
\expandafter\def\csname mechanisation:type_context_tyvars\endcsname{}
\expandafter\def\csname mechanisation:type_context_wf\endcsname{}
\expandafter\def\csname mechanisation:type_def\endcsname{}
\expandafter\def\csname mechanisation:type_def_name\endcsname{}
\expandafter\def\csname mechanisation:type_entry\endcsname{}
\expandafter\def\csname mechanisation:type_entry_TypeVar\endcsname{}
\expandafter\def\csname mechanisation:type_entry_fv\endcsname{}
\expandafter\def\csname mechanisation:type_entry_wf\endcsname{}
\expandafter\def\csname mechanisation:type_expr_of\endcsname{}
\expandafter\def\csname mechanisation:type_expr_of_subscript\endcsname{}
\expandafter\def\csname mechanisation:type_of\endcsname{}
\expandafter\def\csname mechanisation:type_params\endcsname{}
\expandafter\def\csname mechanisation:type_params_ext\endcsname{}
\expandafter\def\csname mechanisation:type_params_mono\endcsname{}
\expandafter\def\csname mechanisation:type_soundness\endcsname{}
\expandafter\def\csname mechanisation:type_value\endcsname{}
\expandafter\def\csname mechanisation:typed_by_rule\endcsname{}
\expandafter\def\csname mechanisation:typed_by_rule_wf\endcsname{}
\expandafter\def\csname mechanisation:typed_heads\endcsname{}
\expandafter\def\csname mechanisation:typed_heads_mono\endcsname{}
\expandafter\def\csname mechanisation:typed_heads_wf\endcsname{}
\expandafter\def\csname mechanisation:tyvars\endcsname{}
\expandafter\def\csname mechanisation:tyvars_TypeVar\endcsname{}
\expandafter\def\csname mechanisation:tyvars_add\endcsname{}
\expandafter\def\csname mechanisation:tyvars_add3\endcsname{}
\expandafter\def\csname mechanisation:tyvars_bound\endcsname{}
\expandafter\def\csname mechanisation:tyvars_empty\endcsname{}
\expandafter\def\csname mechanisation:tyvars_empty_entries\endcsname{}
\expandafter\def\csname mechanisation:tyvars_entry\endcsname{}
\expandafter\def\csname mechanisation:tyvars_fmconst\endcsname{}
\expandafter\def\csname mechanisation:tyvars_fmempty\endcsname{}
\expandafter\def\csname mechanisation:tyvars_single\endcsname{}
\expandafter\def\csname mechanisation:unbound_entry\endcsname{}
\expandafter\def\csname mechanisation:unbound_entry_iff\endcsname{}
\expandafter\def\csname mechanisation:unbound_entry_inst\endcsname{}
\expandafter\def\csname mechanisation:unique_to\endcsname{}
\expandafter\def\csname mechanisation:unlocated\endcsname{}
\expandafter\def\csname mechanisation:unop_meaning\endcsname{}
\expandafter\def\csname mechanisation:unop_meaning_typed\endcsname{}
\expandafter\def\csname mechanisation:unop_overload\endcsname{}
\expandafter\def\csname mechanisation:unop_overload_ext\endcsname{}
\expandafter\def\csname mechanisation:unop_overload_sub\endcsname{}
\expandafter\def\csname mechanisation:unop_overload_types\endcsname{}
\expandafter\def\csname mechanisation:unop_overloads\endcsname{}
\expandafter\def\csname mechanisation:unop_overloads_code\endcsname{}
\expandafter\def\csname mechanisation:unop_overloads_ext\endcsname{}
\expandafter\def\csname mechanisation:unop_sound\endcsname{}
\expandafter\def\csname mechanisation:uop\endcsname{}
\expandafter\def\csname mechanisation:update\endcsname{}
\expandafter\def\csname mechanisation:val\endcsname{}
\expandafter\def\csname mechanisation:var\endcsname{}
\expandafter\def\csname mechanisation:var_entry\endcsname{}
\expandafter\def\csname mechanisation:var_inject\endcsname{}
\expandafter\def\csname mechanisation:var_reason\endcsname{}
\expandafter\def\csname mechanisation:var_scheme\endcsname{}
\expandafter\def\csname mechanisation:var_scheme_None\endcsname{}
\expandafter\def\csname mechanisation:var_scheme_mono\endcsname{}
\expandafter\def\csname mechanisation:var_sound\endcsname{}
\expandafter\def\csname mechanisation:var_ty\endcsname{}
\expandafter\def\csname mechanisation:var_ty_Some\endcsname{}
\expandafter\def\csname mechanisation:var_ty_wf\endcsname{}
\expandafter\def\csname mechanisation:var_unbound_sound\endcsname{}
\expandafter\def\csname mechanisation:var_unknown_sound\endcsname{}
\expandafter\def\csname mechanisation:variables\endcsname{}
\expandafter\def\csname mechanisation:LoadsTermination.variables_nonempty\endcsname{}
\expandafter\def\csname mechanisation:WellFormedTopLevel.variables_nonempty\endcsname{}
\expandafter\def\csname mechanisation:variables_root\endcsname{}
\expandafter\def\csname mechanisation:violates\endcsname{}
\expandafter\def\csname mechanisation:wf_bindings\endcsname{}
\expandafter\def\csname mechanisation:wf_bindings_empty\endcsname{}
\expandafter\def\csname mechanisation:wf_bool\endcsname{}
\expandafter\def\csname mechanisation:wf_callable\endcsname{}
\expandafter\def\csname mechanisation:wf_class_table\endcsname{}
\expandafter\def\csname mechanisation:wf_class_table_base\endcsname{}
\expandafter\def\csname mechanisation:wf_class_table_baseD\endcsname{}
\expandafter\def\csname mechanisation:wf_class_table_dataclass\endcsname{}
\expandafter\def\csname mechanisation:wf_class_table_declared_fields\endcsname{}
\expandafter\def\csname mechanisation:wf_class_table_declared_fields_wf\endcsname{}
\expandafter\def\csname mechanisation:wf_class_table_distinct\endcsname{}
\expandafter\def\csname mechanisation:wf_class_table_distinct_params\endcsname{}
\expandafter\def\csname mechanisation:wf_class_table_inherits\endcsname{}
\expandafter\def\csname mechanisation:wf_class_table_predefined\endcsname{}
\expandafter\def\csname mechanisation:wf_class_ty\endcsname{}
\expandafter\def\csname mechanisation:wf_completion\endcsname{}
\expandafter\def\csname mechanisation:wf_completion_bindings\endcsname{}
\expandafter\def\csname mechanisation:wf_cxt\endcsname{}
\expandafter\def\csname mechanisation:wf_cxt_add\endcsname{}
\expandafter\def\csname mechanisation:wf_cxt_empty\endcsname{}
\expandafter\def\csname mechanisation:wf_cxt_ext\endcsname{}
\expandafter\def\csname mechanisation:wf_cxt_fmconst\endcsname{}
\expandafter\def\csname mechanisation:wf_cxt_iff\endcsname{}
\expandafter\def\csname mechanisation:wf_cxt_lookup\endcsname{}
\expandafter\def\csname mechanisation:wf_cxt_of_list\endcsname{}
\expandafter\def\csname mechanisation:wf_cxt_upd\endcsname{}
\expandafter\def\csname mechanisation:wf_def\endcsname{}
\expandafter\def\csname mechanisation:wf_def_entry\endcsname{}
\expandafter\def\csname mechanisation:wf_dict\endcsname{}
\expandafter\def\csname mechanisation:wf_dict_sub\endcsname{}
\expandafter\def\csname mechanisation:wf_dict_update\endcsname{}
\expandafter\def\csname mechanisation:wf_elems\endcsname{}
\expandafter\def\csname mechanisation:wf_entries\endcsname{}
\expandafter\def\csname mechanisation:wf_entry\endcsname{}
\expandafter\def\csname mechanisation:wf_entry_PUScheme\endcsname{}
\expandafter\def\csname mechanisation:wf_entry_mono\endcsname{}
\expandafter\def\csname mechanisation:wf_entry_wf_cxt_mono\endcsname{}
\expandafter\def\csname mechanisation:wf_env\endcsname{}
\expandafter\def\csname mechanisation:wf_env_add\endcsname{}
\expandafter\def\csname mechanisation:wf_env_add_env\endcsname{}
\expandafter\def\csname mechanisation:wf_env_defs\endcsname{}
\expandafter\def\csname mechanisation:wf_env_inst\endcsname{}
\expandafter\def\csname mechanisation:wf_env_lookup\endcsname{}
\expandafter\def\csname mechanisation:wf_env_merge\endcsname{}
\expandafter\def\csname mechanisation:wf_env_of_list\endcsname{}
\expandafter\def\csname mechanisation:wf_env_params\endcsname{}
\expandafter\def\csname mechanisation:wf_env_resolve\endcsname{}
\expandafter\def\csname mechanisation:wf_env_scheme\endcsname{}
\expandafter\def\csname mechanisation:wf_env_type_params\endcsname{}
\expandafter\def\csname mechanisation:wf_env_unbound\endcsname{}
\expandafter\def\csname mechanisation:wf_env_upd\endcsname{}
\expandafter\def\csname mechanisation:wf_env_upd_cxt\endcsname{}
\expandafter\def\csname mechanisation:wf_env_wf_cxt\endcsname{}
\expandafter\def\csname mechanisation:wf_env_wf_inst\endcsname{}
\expandafter\def\csname mechanisation:wf_envs\endcsname{}
\expandafter\def\csname mechanisation:wf_float\endcsname{}
\expandafter\def\csname mechanisation:wf_head\endcsname{}
\expandafter\def\csname mechanisation:wf_heads\endcsname{}
\expandafter\def\csname mechanisation:wf_inst\endcsname{}
\expandafter\def\csname mechanisation:wf_int\endcsname{}
\expandafter\def\csname mechanisation:wf_int_float\endcsname{}
\expandafter\def\csname mechanisation:wf_int_lit\endcsname{}
\expandafter\def\csname mechanisation:wf_list\endcsname{}
\expandafter\def\csname mechanisation:wf_list_sub\endcsname{}
\expandafter\def\csname mechanisation:wf_lit\endcsname{}
\expandafter\def\csname mechanisation:wf_lit_bool\endcsname{}
\expandafter\def\csname mechanisation:wf_lit_sub\endcsname{}
\expandafter\def\csname mechanisation:wf_mod_checked\endcsname{}
\expandafter\def\csname mechanisation:wf_mod_env\endcsname{}
\expandafter\def\csname mechanisation:wf_mod_loaded\endcsname{}
\expandafter\def\csname mechanisation:wf_none\endcsname{}
\expandafter\def\csname mechanisation:wf_object\endcsname{}
\expandafter\def\csname mechanisation:wf_object_type\endcsname{}
\expandafter\def\csname mechanisation:wf_outcome\endcsname{}
\expandafter\def\csname mechanisation:wf_outcome_merge_if\endcsname{}
\expandafter\def\csname mechanisation:wf_outcome_merges\endcsname{}
\expandafter\def\csname mechanisation:wf_prim_lit\endcsname{}
\expandafter\def\csname mechanisation:wf_range_sub\endcsname{}
\expandafter\def\csname mechanisation:wf_result\endcsname{}
\expandafter\def\csname mechanisation:wf_return\endcsname{}
\expandafter\def\csname mechanisation:wf_shape\endcsname{}
\expandafter\def\csname mechanisation:wf_static_outcome\endcsname{}
\expandafter\def\csname mechanisation:wf_str\endcsname{}
\expandafter\def\csname mechanisation:wf_str_char\endcsname{}
\expandafter\def\csname mechanisation:wf_stub\endcsname{}
\expandafter\def\csname mechanisation:wf_tuple\endcsname{}
\expandafter\def\csname mechanisation:wf_tuple_sub\endcsname{}
\expandafter\def\csname mechanisation:wf_ty\endcsname{}
\expandafter\def\csname mechanisation:wf_ty_ext\endcsname{}
\expandafter\def\csname mechanisation:wf_ty_inst_inv\endcsname{}
\expandafter\def\csname mechanisation:wf_ty_mono\endcsname{}
\expandafter\def\csname mechanisation:wf_ty_subst\endcsname{}
\expandafter\def\csname mechanisation:wf_type_entry\endcsname{}
\expandafter\def\csname mechanisation:wf_unbound\endcsname{}
\expandafter\def\csname mechanisation:wf_unbound_ty\endcsname{}
\expandafter\def\csname mechanisation:wf_val\endcsname{}
\expandafter\def\csname mechanisation:wf_val_bool\endcsname{}
\expandafter\def\csname mechanisation:wf_val_float\endcsname{}
\expandafter\def\csname mechanisation:wf_val_inst\endcsname{}
\expandafter\def\csname mechanisation:wf_val_inst_disjunct\endcsname{}
\expandafter\def\csname mechanisation:wf_val_inst_sub\endcsname{}
\expandafter\def\csname mechanisation:wf_val_list\endcsname{}
\expandafter\def\csname mechanisation:wf_val_lit\endcsname{}
\expandafter\def\csname mechanisation:wf_val_never\endcsname{}
\expandafter\def\csname mechanisation:wf_val_none\endcsname{}
\expandafter\def\csname mechanisation:wf_val_pu\endcsname{}
\expandafter\def\csname mechanisation:wf_val_scheme\endcsname{}
\expandafter\def\csname mechanisation:wf_val_stub\endcsname{}
\expandafter\def\csname mechanisation:wf_val_sub\endcsname{}
\expandafter\def\csname mechanisation:wf_val_tuple\endcsname{}
\expandafter\def\csname mechanisation:wf_val_ty\endcsname{}
\expandafter\def\csname mechanisation:wf_val_unbound\endcsname{}
\expandafter\def\csname mechanisation:wf_val_union\endcsname{}
\expandafter\def\csname mechanisation:wf_vals_tys\endcsname{}
\expandafter\def\csname mechanisation:with_keys\endcsname{}
\expandafter\def\csname mechanisation:with_keys_wf\endcsname{}
\expandafter\def\csname mechanisation:without_rule\endcsname{}
\expandafter\def\csname mechanisation:x\endcsname{}

\newcommand*{\conformanceCount}[1]{\ifcsname conformance:#1\endcsname\csname conformance:#1\endcsname\else\errmessage{No conformance count #1}\fi}
\expandafter\def\csname conformance:python-rejects/parser-rejects\endcsname{17}
\expandafter\def\csname conformance:python-rejects/typing-rejects\endcsname{2}
\expandafter\def\csname conformance:python-rejects/excluded-for-now\endcsname{1}
\expandafter\def\csname conformance:python-rejects/undefined\endcsname{0}
\expandafter\def\csname conformance:python-rejects/agrees\endcsname{0}
\expandafter\def\csname conformance:python-rejects\endcsname{20}
\expandafter\def\csname conformance:python-raises/parser-rejects\endcsname{4}
\expandafter\def\csname conformance:python-raises/typing-rejects\endcsname{100}
\expandafter\def\csname conformance:python-raises/excluded-for-now\endcsname{3}
\expandafter\def\csname conformance:python-raises/undefined\endcsname{3}
\expandafter\def\csname conformance:python-raises/agrees\endcsname{29}
\expandafter\def\csname conformance:python-raises\endcsname{139}
\expandafter\def\csname conformance:python-succeeds/parser-rejects\endcsname{29}
\expandafter\def\csname conformance:python-succeeds/typing-rejects\endcsname{311}
\expandafter\def\csname conformance:python-succeeds/excluded-for-now\endcsname{74}
\expandafter\def\csname conformance:python-succeeds/undefined\endcsname{7}
\expandafter\def\csname conformance:python-succeeds/agrees\endcsname{316}
\expandafter\def\csname conformance:python-succeeds\endcsname{737}
\expandafter\def\csname conformance:parser-rejects\endcsname{50}
\expandafter\def\csname conformance:typing-rejects\endcsname{413}
\expandafter\def\csname conformance:excluded-for-now\endcsname{78}
\expandafter\def\csname conformance:undefined\endcsname{10}
\expandafter\def\csname conformance:agrees\endcsname{345}
\expandafter\def\csname conformance:tests\endcsname{896}
\expandafter\def\csname conformance:rules\endcsname{81}
\expandafter\def\csname conformance:judgements\endcsname{6}

\ifdefined\specmode
  \newcommand*{\paperonly}[1]{}
  \newcommand*{\speconly}[1]{#1}
  \newcommand*{\paperinput}[1]{}
  \newcommand*{\specinput}[1]{\input{#1}}
  \newenvironment{specdefinition}[1]{\begin{definition}[#1]}{\end{definition}}
\else
  \newcommand*{\paperonly}[1]{#1}
  \newcommand*{\speconly}[1]{}
  \newcommand*{\paperinput}[1]{\input{#1}}
  \newcommand*{\specinput}[1]{}
  \newenvironment{specdefinition}[1]{\ignorespaces}{\unskip}
\fi


\makeatletter
\newenvironment{defalign}
  {\edef\defalign@baselineskip{\the\baselineskip}\small\baselineskip=\defalign@baselineskip
   \setlength{\jot}{1pt}\csname alignat*\endcsname{2}}
  {\csname endalignat*\endcsname}
\makeatother
\ifdefined\anonmode

\else

\fi
\newcommand*{\specurl}{https://purepy-org.github.io/purepy-spec/v\versionstring/PurePy-spec.pdf}
\ifdefined\anonmode
  \newcommand*{\speclink}[2]{#2}
  \newcommand*{\specdoclink}[1]{#1}
\else
  \newcommand*{\speclink}[2]{\href{\specurl\#nameddest=#1}{#2}}
  \newcommand*{\specdoclink}[1]{\href{\specurl}{#1}}
\fi
\newcommand*{\specmark}{\,\raisebox{0.15ex}{\scriptsize\faExternalLink*}}
\newcommand*{\specnum}[1]{\speclink{#1}{\ref*{S-#1}\specmark}}
\ifdefined\specmode
  \newcommand*{\specfigref}[1]{\figref{#1}}
  \newcommand*{\specfigrefTwo}[2]{\figrefTwo{#1}{#2}}
  \newcommand*{\specfigrefThree}[3]{\figrefThree{#1}{#2}{#3}}
  \newcommand*{\specref}[1]{\S\ref{#1}}
\else
  \newcommand*{\specfigref}[1]{Figure~\specnum{fig:#1}}
  \newcommand*{\specfigrefTwo}[2]{Figures~\specnum{fig:#1} and \specnum{fig:#2}}
  \newcommand*{\specfigrefThree}[3]{Figures~\specnum{fig:#1}, \specnum{fig:#2} and \specnum{fig:#3}}
  \newcommand*{\specref}[1]{\S\specnum{#1}}
\fi
\newcommand*{\version}[3]{%
  \gdef\versionstring{#1.#2.#3}%
}

\ifdefined\anonmode
  
\else
  
\fi
\newcommand*{\figref}[1]{Figure~\ref{fig:#1}}
\newcommand*{\figrefTwo}[2]{Figures~\ref{fig:#1} and \ref{fig:#2}}

\newcommand*{\rqref}[1]{\ref*{rq:#1}}
\newcommand*{\secref}[1]{\S\ref{sec:#1}}

\providecommand*{\thisdoc}{paper}

\ifdefined\nonotesmode

\else

\fi

\definecolor{shadecolor}{rgb}{0.9,0.9,0.9}
\newcommand*{\ruleName}[1]{\textcolor{gray}{\textnormal{\textsf{#1}}}}

\newcommand*{\bind}[2]{#1\mathord{:}\,#2}
\newcommand*{\concat}{\mathbin{{+}\mkern-3mu{+}}}

\newcommand*{\cons}{\cdot}

\newcommand*{\seq}[1]{\smash[t]{\vec{#1}}}
\newcommand*{\set}[1]{\{#1\}}

\newcommand*{\exAnd}[2]{#1\;\pyinline{and}\;#2}
\newcommand*{\exAttr}[2]{#1\mathord{.}#2}
\newcommand*{\exBinOp}[3]{#1 \mathbin{#2} #3}
\newcommand*{\exCall}[2]{#1(#2)}
\newcommand*{\exCondExpr}[3]{#1\;\pyinline{if}\;#2\;\pyinline{else}\;#3}
\newcommand*{\exDict}[1]{\{#1\}}
\newcommand*{\exDictComp}[3]{\{\bind{#1}{#2}\;#3\}}
\newcommand*{\exLambda}[2]{\pyinline{lambda}\;#1\mathord{:}\;#2}
\newcommand*{\exList}[1]{[#1]}
\newcommand*{\exListComp}[2]{[\,#1\;#2]}
\newcommand*{\exOr}[2]{#1\;\pyinline{or}\;#2}
\newcommand*{\exSubscript}[2]{#1[#2]}

\newcommand*{\exUnOp}[2]{#1\,#2}

\newcommand*{\qualGenerator}[2]{\pyinline{for}\;#1\;\pyinline{in}\;#2}
\newcommand*{\qualGuard}[1]{\pyinline{if}\;#1}

\newcommand*{\exAssert}[1]{\pyinline{assert}\;#1}
\newcommand*{\exAssertMsg}[2]{\pyinline{assert}\;#1, #2}
\newcommand*{\exAssign}[2]{#1 = #2}
\newcommand*{\exCase}[2]{\pyinline{case}\;#1\mathord{:}\;#2}
\newcommand*{\exElif}[2]{\pyinline{elif}\;#1:\;#2}
\newcommand*{\exIf}[3]{\pyinline{if}\;#1:\;#2\;#3}
\newcommand*{\exIfElse}[4]{\pyinline{if}\;#1:\;#2\;#3\;\pyinline{else}:\;#4}
\newcommand*{\exMatch}[2]{\pyinline{match}\;#1\mathord{:}\;#2}
\newcommand*{\exPass}{\pyinline{pass}}
\newcommand*{\exReturn}[1]{\pyinline{return}\;#1}
\newcommand*{\exPrint}[1]{\pyinline{print}(#1)}
\newcommand*{\exReturnNone}{\pyinline{return}}
\newcommand*{\exSeq}[2]{#1\,#2}

\newcommand*{\exDataclass}[2]{@\pyinline{dataclass}\;\pyinline{class}\;#1:\;#2}
\newcommand*{\exDataclassExtend}[3]{@\pyinline{dataclass}\;\pyinline{class}\;#1(#2):\;#3}
\newcommand*{\exDef}[4]{\pyinline{def}\;#1(#2)\,#3\mathord{:}\;#4}
\newcommand*{\exField}[2]{#1\exAnnot{#2}}
\newcommand*{\exFromImport}[2]{\pyinline{from}\;#1\;\pyinline{import}\;#2}
\newcommand*{\exImport}[1]{\pyinline{import}\;#1}
\newcommand*{\exTypeAlias}[2]{\pyinline{type}\;#1 = #2}

\newcommand*{\exAnnot}[1]{\mathord{:}\;#1}
\newcommand*{\exRetAnnot}[1]{\;\pymath{-\raisebox{-0.15ex}{>}}\;#1}

\newcommand*{\tyBool}{\pyinline{bool}}
\newcommand*{\tyCallable}[2]{\pyinline{Callable}[[#1], #2]}
\newcommand*{\tyDict}[1]{\pyinline{dict}[\tyStr, #1]}
\newcommand*{\tyFloat}{\pyinline{float}}
\newcommand*{\tyInt}{\pyinline{int}}
\newcommand*{\tyList}[1]{\pyinline{list}[#1]}
\newcommand*{\tyLiteral}[1]{\pyinline{Literal}[#1]}
\newcommand*{\tyNever}{\pyinline{Never}}
\newcommand*{\tyNone}{\pyinline{None}}
\newcommand*{\tyObject}{\pyinline{object}}
\newcommand*{\tySized}{\pyinline{Sized}}
\newcommand*{\tyStr}{\pyinline{str}}
\newcommand*{\tyTuple}[1]{\pyinline{tuple}[#1]}
\newcommand*{\tyUnion}[2]{#1 \mathbin{|} #2}

\newcommand*{\scheme}[2]{\forall #1.\, #2}

\newcommand*{\patConstr}[2]{#1(#2)}
\newcommand*{\patDict}[1]{\{#1\}}
\newcommand*{\patList}[1]{[#1]}

\newcommand*{\patWild}{\text{\pytext{\textunderscore}}}

\newcommand*{\DU}[1]{\mathsf{DU}(#1)}

\newcommand*{\Unbound}{\mathsf{Unbound}}

\newcommand*{\binding}{\mathrel{\dashv}}
\newcommand*{\checks}{\mathrel{\triangleleft}}

\newcommand*{\joinTy}[3]{#2 \vee_{#1} #3}

\newcommand*{\merge}{\mathbin{\oplus}}

\newcommand*{\override}{\otimes}

\newcommand*{\shapeAny}[2]{#1 \setminus #2}

\newcommand*{\shapes}[1]{\mathrm{shapes}_{#1}}

\newcommand*{\subty}{\mathrel{<:}}
\newcommand*{\synth}{\mathrel{\triangleright}}
\newcommand*{\tyEquiv}{\mathrel{\equiv}}

\newcommand*{\aborts}[1]{\mathsf{aborts}(#1)}
\newcommand*{\errAssert}[1]{\errAssertNoMsg(#1)}
\newcommand*{\errAssertNoMsg}{\mathsf{AssertionError}}
\newcommand*{\errAttr}{\mathsf{AttributeError}}
\newcommand*{\errExcluded}{\textcolor{red}{\mathsf{excluded}}}
\newcommand*{\errExit}[1]{\mathsf{SystemExit}(#1)}
\newcommand*{\errIndex}{\mathsf{IndexError}}
\newcommand*{\errKey}{\mathsf{KeyError}}
\newcommand*{\errName}{\mathsf{NameError}}
\newcommand*{\errOverflow}{\mathsf{OverflowError}}
\newcommand*{\errType}{\mathsf{TypeError}}
\newcommand*{\errUndef}{\textcolor{magenta}{\mathsf{undef}}}
\newcommand*{\errValue}{\mathsf{ValueError}}
\newcommand*{\errZeroDiv}{\mathsf{ZeroDivisionError}}

\newcommand*{\val}[1]{\mathsf{val}(#1)}

\newcommand*{\Assigns}[1]{\mathsf{Assigns}(#1)}
\newcommand{\assigns}[1]{\mathsf{assigns}(#1)}
\newcommand*{\Returns}{\mathsf{Returns}}
\newcommand{\returns}[1]{\mathsf{returns}(#1)}
\newcommand{\outcome}[2]{(#1, #2)}

\newcommand*{\fv}{\mathrm{fv}}
\newcommand*{\nan}{\mathsf{nan}}

\newcommand*{\nameOf}{\mathrm{name}}
\newcommand*{\clausegap}{\\*[2mm]}

\newcommand*{\dispatch}{\mathrm{dispatch}}
\newcommand*{\result}{\mathrm{result}}

\newcommand*{\matchOk}[1]{\mathsf{match}(#1)}
\newcommand*{\noMatch}{\mathsf{no}\text{-}\mathsf{match}}

\providecommand*{\codecolor}{base05}
\newif\ifcodeinmarkup
\ifdefined\acceptchanges
  
  \newcommand{\deleted}[1]{}
  
\else
  \definecolor{addedcolor}{RGB}{0,160,0}
  \definecolor{deletedcolor}{RGB}{180,180,180}
  \DeclareRobustCommand{\markupcolor}[2]{\textcolor{#1}{\codeinmarkuptrue\renewcommand*{\codecolor}{#1}#2}}
  
  \newcommand{\deleted}[1]{\markupcolor{deletedcolor}{#1}}
  
\fi

\ifdefined\acceptchanges
  
  \newcommand{\Deleted}[1]{}
  
  \newenvironment{DeletedBlock}{\setbox0\vbox\bgroup\renewcommand*{\ref}[1]{}%
    \renewenvironment{figure}[1][]{\setbox1\vbox\bgroup\renewcommand{\caption}[2][]{}}{\egroup}%
    \renewenvironment{figure*}[1][]{\setbox1\vbox\bgroup\renewcommand{\caption}[2][]{}}{\egroup}}{\egroup}
  \newenvironment{AddedBlock}{\par}{\par}
\else
  
  \newcommand{\Deleted}[1]{\leavevmode\protect\cbstart\deleted{#1}\protect\cbend\xspace}
  
\fi

\makeatletter
\newcommand{\cboff}{\let\end@dblfloat\ltx@end@dblfloat}
\newcommand{\cbon}{\let\end@dblfloat\cb@end@dblfloat}
\makeatother

\definecolor{grammarheadcolor}{gray}{0.93}

\newlength{\padWidth}

\makeatletter
\newcommand*{\funccasesgroup}[1]{%
  \begingroup\lineskiplimit=-\baselineskip
  \setlength{\abovedisplayskip}{\dimexpr\abovedisplayskip - \baselineskip\relax}%
  \setlength{\abovedisplayshortskip}{\dimexpr\abovedisplayshortskip - \baselineskip\relax}%
  \def\fc@body{}\def\fc@sep{}%
  \@for\fc@name:=#1\do{%
    \edef\fc@body{\unexpanded\expandafter{\fc@body}\unexpanded\expandafter{\fc@sep}%
      \noexpand\begin{aligned}\noexpand\input{spec/functions/\fc@name}\noexpand\end{aligned}}%
    \def\fc@sep{\clausegap}}%
  \begin{gather*}\fc@body\end{gather*}\endgroup}
\makeatother

\providecommand*{\grammarsize}{\small}
\providecommand*{\coloncolonkern}{0.9mu}
\providecommand*{\colonequalskern}{0mu}
\providecommand*{\colonequalsraise}{0pt}
\makeatletter
\newcommand*{\coloncolon@raised}{%
  \settoheight{\dimen@}{$=$}\settodepth{\dimen@ii}{$=$}%
  \@tempdima=\dimexpr(\dimen@-\dimen@ii)/2\relax
  \settoheight{\dimen@}{$:$}\settodepth{\dimen@ii}{$:$}%
  \@tempdimb=\dimexpr(\dimen@-\dimen@ii)/2\relax
  \raisebox{\dimexpr\@tempdima-\@tempdimb+\colonequalsraise\relax}{$:\mkern-\coloncolonkern:$}}
\newcommand*{\coloncolonequals}{\mathrel{\coloncolon@raised\mkern-\colonequalskern{=}}}
\makeatother
\newcommand*{\grammarGroup}[1]{\rowcolor{grammarheadcolor}\multicolumn{4}{l}{#1}}

\ifdefined\nonotesmode
  
  \let\accepteddeleted\deleted

  \let\acceptedDeleted\Deleted

  \renewcommand{\deleted}[1]{\typeout{Change markup: deleted}\accepteddeleted{#1}}

  \renewcommand{\Deleted}[1]{\typeout{Change markup: Deleted}\acceptedDeleted{#1}}
  
  \AddToHook{env/AddedBlock/begin}{\typeout{Change markup: AddedBlock}}
  \AddToHook{env/DeletedBlock/begin}{\typeout{Change markup: DeletedBlock}}
\fi
\ifdefined\anonmode
  \newcommand*{\artifact}{the supplementary material\xspace}
  \newcommand*{\siteurl}{https://ourlang.dev}
  \newcommand*{\specpdfurl}{\siteurl/spec-anon.pdf}
  \renewcommand*{\speclink}[2]{\href{\specpdfurl\#nameddest=#1}{#2}}
  \renewcommand*{\specdoclink}[1]{\href{\specpdfurl}{#1}}
\else
  \newcommand*{\artifact}{the artifact\xspace}
  \newcommand*{\siteurl}{https://purepy-org.github.io}
  \newcommand*{\specpdfurl}{\specurl}
\fi
\newcommand*{\conformanceSuiteUrl}{\siteurl/conformance-suite}
\makeatletter
\newcount\pythonfile@line
\let\pythonfile@url\@empty
\lst@AddToHook{EveryPar}{\ifx\pythonfile@url\@empty\else
  \global\advance\pythonfile@line\@ne
  \ifnum\pythonfile@line=\pythonfile@target
    \rlap{\hbox to\linewidth{\hfill\href{\pythonfile@url}{\raisebox{0.15ex}{\scriptsize\faCode}}}}%
    \global\let\pythonfile@url\@empty
  \fi\fi}
\NewDocumentCommand{\pythonfile}{s D<>{1} O{} m}{%
  \IfBooleanTF{#1}{\global\let\pythonfile@url\@empty}{%
    \xdef\pythonfile@url{\exampleurl{#4}}\global\pythonfile@line\z@ \def\pythonfile@target{#2}}%
  {\lstset{style=base16python}\if@minipage\lstset{aboveskip=-3pt}\else\lstset{xleftmargin=\parindent}\fi
   \lstinputlisting[#3]{paper/examples/#4}}}
\makeatother
\definecolor{base00}{HTML}{ffffff} % Background
\definecolor{base01}{HTML}{e0e0e0} % Lighter background
\definecolor{base02}{HTML}{d6d6d6} % Selection
\definecolor{base03}{HTML}{8e908c} % Comments
\definecolor{base04}{HTML}{969896} % Dark foreground
\definecolor{base05}{HTML}{4d4d4c} % Default foreground
\definecolor{base06}{HTML}{282a2e} % Light foreground
\definecolor{base07}{HTML}{1d1f21} % Black
\definecolor{base08}{HTML}{c82829} % Red
\definecolor{base09}{HTML}{f5871f} % Orange
\definecolor{base0A}{HTML}{eab700} % Yellow
\definecolor{base0B}{HTML}{718c00} % Green
\definecolor{base0C}{HTML}{3e999f} % Cyan
\definecolor{base0D}{HTML}{4271ae} % Blue
\definecolor{base0E}{HTML}{8959a8} % Purple
\definecolor{base0F}{HTML}{a3685a} % Brown

\makeatletter
\newcommand*{\pylistingsize}{\small\fontsize{\strip@pt\dimexpr\f@size pt*19/20\relax}{\strip@pt\dimexpr\f@baselineskip*9/10\relax}\selectfont}
\makeatother

\lstdefinestyle{base16python}{
  language=Python,
  morekeywords={nonlocal,match,case},
  backgroundcolor=\color{base00},
  basicstyle={\renewcommand\ttdefault{cmtt}\ttfamily\pylistingsize\color{base05}},
  keywordstyle=\color{base0E},
  commentstyle=\color{base03},
  stringstyle=\color{base0B},
  numberstyle=\scriptsize\color{base03},
  identifierstyle=\color{base05},
  showstringspaces=false,
  breaklines=true,
  postbreak=\space,
  frame=none,
  rulecolor=\color{base01},
  tabsize=4,
  columns=fullflexible,
  keepspaces=true,
  moredelim=[l][\color{base0B}]{@},
}

\makeatletter
\DeclareRobustCommand*{\pyinlinesize}{\fontsize{\strip@pt\dimexpr\f@size pt*19/20\relax}{\f@baselineskip}\selectfont}
\makeatother
\newcommand*{\pyinlinestyle}{\renewcommand\ttdefault{cmtt}\ttfamily}
\DeclareRobustCommand*{\mechnamestyle}{\pyinlinestyle\upshape\pyinlinesize}
\newcommand*{\filename}[1]{{\pyinlinesize\pyinlinestyle #1}}

\makeatletter
\lstnewenvironment{python}[1][]{\lstset{style=base16python}\if@minipage\lstset{aboveskip=-3pt}\else\lstset{xleftmargin=\parindent}\fi\lstset{#1}}{}
\makeatother

\makeatletter
\newcount\listing@cols
\newdimen\listing@ht
\newdimen\listing@dp
\@for\listing@i:={1,2,3,4}\do{\expandafter\newbox\csname listing@box\listing@i\endcsname}
\newcommand*{\listing@box}[1]{\csname listing@box#1\endcsname}
\newif\iflisting@rule
\newenvironment{listingrow}{\par\global\listing@cols=0\relax\listing@ruletrue}{\listing@typeset}
\newenvironment{listingrow*}{\par\global\listing@cols=0\relax\listing@rulefalse}{\listing@typeset}
\newcommand*{\listing@typeset}{%
  \listing@ht=0pt\relax \listing@dp=0pt\relax
  \count@=0\relax
  \loop\ifnum\count@<\listing@cols \advance\count@ 1\relax
    \ifdim\ht\listing@box{\the\count@}>\listing@ht \listing@ht=\ht\listing@box{\the\count@}\fi
    \ifdim\dp\listing@box{\the\count@}>\listing@dp \listing@dp=\dp\listing@box{\the\count@}\fi
  \repeat
  \noindent\count@=0\relax
  \loop\ifnum\count@<\listing@cols \advance\count@ 1\relax
    \ifnum\count@>1 \hfill\iflisting@rule\listing@rule\hfill\fi\fi
    \box\listing@box{\the\count@}%
  \repeat
  \par\medskip}
\newcommand*{\listing@rule}{%
  \tikz[baseline=0pt]\draw[base03, densely dotted, line width=0.5pt]
    (0pt,\the\listing@ht) -- (0pt,-\the\listing@dp);}
\newenvironment{listingcol}[1]
  {\global\advance\listing@cols 1\relax
   \global\setbox\listing@box{\the\listing@cols}=\hbox\bgroup\begin{minipage}[t]{#1}}
  {\end{minipage}\egroup}
\makeatother

\providecommand*{\codecolor}{base05}

\newcommand{\pytext}[1]{%
  {\renewcommand\ttdefault{cmtt}\ttfamily\small\color{\codecolor}#1}%
}
\newcommand{\pyinlinetext}[2]{\text{{\pyinlinestyle\upshape#1\pyinlinesize\color{\codecolor}#2}}}
\newcommand*{\pymath}[1]{%
  \mathchoice
    {\pyinlinetext{}{#1}}%
    {\pyinlinetext{}{#1}}%
    {\pyinlinetext{\scriptsize}{#1}}%
    {\pyinlinetext{\tiny}{#1}}%
}
\newcommand{\pyinline}[1]{%
  \ifmmode \pymath{#1}\else
    \ifcodeinmarkup
      {\pyinlinesize\mbox{\lstinline[style=base16python,basicstyle={\pyinlinestyle\color{\codecolor}},keywordstyle=\color{\codecolor},stringstyle=\color{\codecolor},identifierstyle=\color{\codecolor}]{#1}}}%
    \else
      {\pyinlinesize\mbox{\lstinline[style=base16python,basicstyle={\pyinlinestyle\color{base05}}]{#1}}}%
    \fi
  \fi
}

\newtheorem{theorem}{Theorem}

\newtheorem{definition}{Definition}

\newcounter{rq}
\renewcommand*{\therq}{RQ\arabic{rq}}
\newcommand*{\rqdef}[1]{\refstepcounter{rq}\label{rq:#1}\textbf{\therq}}

\makeatletter
\renewcommand\paragraph{\def\@toclevel{4}%
  \@startsection{paragraph}{4}{\parindent}{\z@}{-3.5\p@}{\ACM@NRadjust{\@parfont\@adddotafter}}}
\let\ACM@origparagraph\paragraph
\makeatother

\setlist[itemize]{leftmargin=*, nosep, topsep=2mm}
\setlist[enumerate]{nosep}
\acmJournal{PACMPL}
\acmVolume{10}
\acmNumber{PLDI}
\acmArticle{1}
\acmArticleSeq{0}
\acmYear{2026}
\acmMonth{6}
\setcopyright{none}
\usepackage{soul}

\begin{document}

\ifdefined\anonmode
  \title{A Pure Functional Subset of Python for Scientific Computing}
\else
  \title{\PurePy: A Functional Subset of Python for Scientific Computing}
\fi
\version{0}{27}{13}

% Generated by conformance-urls.py
\newcommand*{\conformanceTest}[1]{\ifcsname conformance-test:#1\endcsname\href{\conformanceSuiteUrl/\csname conformance-test:#1\endcsname}{\texttt{\csname conformance-test:#1\endcsname}}\else\errmessage{No conformance test #1}\fi}
\catcode`\_=12
\expandafter\def\csname conformance-test:python-raises/agrees/assert_false\endcsname{python-raises/agrees/assert_false}
\expandafter\def\csname conformance-test:python-raises/agrees/assert_literal_false_module\endcsname{python-raises/agrees/assert_literal_false_module}
\expandafter\def\csname conformance-test:python-raises/agrees/assert_msg_false\endcsname{python-raises/agrees/assert_msg_false}
\expandafter\def\csname conformance-test:python-raises/agrees/divide_by_zero\endcsname{python-raises/agrees/divide_by_zero}
\expandafter\def\csname conformance-test:python-raises/agrees/eval_order_args\endcsname{python-raises/agrees/eval_order_args}
\expandafter\def\csname conformance-test:python-raises/agrees/eval_order_binop\endcsname{python-raises/agrees/eval_order_binop}
\expandafter\def\csname conformance-test:python-raises/agrees/eval_order_callee\endcsname{python-raises/agrees/eval_order_callee}
\expandafter\def\csname conformance-test:python-raises/agrees/eval_order_dict_key\endcsname{python-raises/agrees/eval_order_dict_key}
\expandafter\def\csname conformance-test:python-raises/agrees/float_mod_by_zero\endcsname{python-raises/agrees/float_mod_by_zero}
\expandafter\def\csname conformance-test:python-raises/agrees/floor_div_by_zero\endcsname{python-raises/agrees/floor_div_by_zero}
\expandafter\def\csname conformance-test:python-raises/agrees/from_import_both_fail\endcsname{python-raises/agrees/from_import_both_fail}
\expandafter\def\csname conformance-test:python-raises/agrees/from_import_failing_containing\endcsname{python-raises/agrees/from_import_failing_containing}
\expandafter\def\csname conformance-test:python-raises/agrees/from_import_submodule_fails\endcsname{python-raises/agrees/from_import_submodule_fails}
\expandafter\def\csname conformance-test:python-raises/agrees/from_import_target_fails\endcsname{python-raises/agrees/from_import_target_fails}
\expandafter\def\csname conformance-test:python-raises/agrees/import_both_fail\endcsname{python-raises/agrees/import_both_fail}
\expandafter\def\csname conformance-test:python-raises/agrees/import_chain_fails\endcsname{python-raises/agrees/import_chain_fails}
\expandafter\def\csname conformance-test:python-raises/agrees/import_failing_containing\endcsname{python-raises/agrees/import_failing_containing}
\expandafter\def\csname conformance-test:python-raises/agrees/import_prefix_fails\endcsname{python-raises/agrees/import_prefix_fails}
\expandafter\def\csname conformance-test:python-raises/agrees/import_target_fails\endcsname{python-raises/agrees/import_target_fails}
\expandafter\def\csname conformance-test:python-raises/agrees/key_error\endcsname{python-raises/agrees/key_error}
\expandafter\def\csname conformance-test:python-raises/agrees/mod_by_zero\endcsname{python-raises/agrees/mod_by_zero}
\expandafter\def\csname conformance-test:python-raises/agrees/overflow_int_to_float\endcsname{python-raises/agrees/overflow_int_to_float}
\expandafter\def\csname conformance-test:python-raises/agrees/power_zero_negative\endcsname{python-raises/agrees/power_zero_negative}
\expandafter\def\csname conformance-test:python-raises/agrees/print_then_assert\endcsname{python-raises/agrees/print_then_assert}
\expandafter\def\csname conformance-test:python-raises/agrees/round_infinite\endcsname{python-raises/agrees/round_infinite}
\expandafter\def\csname conformance-test:python-raises/agrees/round_nan\endcsname{python-raises/agrees/round_nan}
\expandafter\def\csname conformance-test:python-raises/agrees/subscript_negative_out_of_range\endcsname{python-raises/agrees/subscript_negative_out_of_range}
\expandafter\def\csname conformance-test:python-raises/agrees/subscript_out_of_range\endcsname{python-raises/agrees/subscript_out_of_range}
\expandafter\def\csname conformance-test:python-raises/agrees/true_div_overflow\endcsname{python-raises/agrees/true_div_overflow}
\expandafter\def\csname conformance-test:python-raises/excluded-for-now/lambda_default_arg_zero_division\endcsname{python-raises/excluded-for-now/lambda_default_arg_zero_division}
\expandafter\def\csname conformance-test:python-raises/excluded-for-now/pat_head_int_two_positional\endcsname{python-raises/excluded-for-now/pat_head_int_two_positional}
\expandafter\def\csname conformance-test:python-raises/excluded-for-now/with_stmt_missing_file\endcsname{python-raises/excluded-for-now/with_stmt_missing_file}
\expandafter\def\csname conformance-test:python-raises/parser-rejects/augmented_assign_key_error\endcsname{python-raises/parser-rejects/augmented_assign_key_error}
\expandafter\def\csname conformance-test:python-raises/parser-rejects/delete_name_error\endcsname{python-raises/parser-rejects/delete_name_error}
\expandafter\def\csname conformance-test:python-raises/parser-rejects/for_loop_index_error\endcsname{python-raises/parser-rejects/for_loop_index_error}
\expandafter\def\csname conformance-test:python-raises/parser-rejects/while_loop_zero_division\endcsname{python-raises/parser-rejects/while_loop_zero_division}
\expandafter\def\csname conformance-test:python-raises/typing-rejects/alias_args_on_plain_alias\endcsname{python-raises/typing-rejects/alias_args_on_plain_alias}
\expandafter\def\csname conformance-test:python-raises/typing-rejects/alias_as_base\endcsname{python-raises/typing-rejects/alias_as_base}
\expandafter\def\csname conformance-test:python-raises/typing-rejects/annotation_args_on_plain_class\endcsname{python-raises/typing-rejects/annotation_args_on_plain_class}
\expandafter\def\csname conformance-test:python-raises/typing-rejects/annotation_too_many_type_args\endcsname{python-raises/typing-rejects/annotation_too_many_type_args}
\expandafter\def\csname conformance-test:python-raises/typing-rejects/annotation_unknown_class\endcsname{python-raises/typing-rejects/annotation_unknown_class}
\expandafter\def\csname conformance-test:python-raises/typing-rejects/assert_false_msg_type\endcsname{python-raises/typing-rejects/assert_false_msg_type}
\expandafter\def\csname conformance-test:python-raises/typing-rejects/assert_falsy\endcsname{python-raises/typing-rejects/assert_falsy}
\expandafter\def\csname conformance-test:python-raises/typing-rejects/assert_msg_falsy\endcsname{python-raises/typing-rejects/assert_msg_falsy}
\expandafter\def\csname conformance-test:python-raises/typing-rejects/assert_msg_nonstr_fails\endcsname{python-raises/typing-rejects/assert_msg_nonstr_fails}
\expandafter\def\csname conformance-test:python-raises/typing-rejects/assert_msg_undefined\endcsname{python-raises/typing-rejects/assert_msg_undefined}
\expandafter\def\csname conformance-test:python-raises/typing-rejects/attr_missing\endcsname{python-raises/typing-rejects/attr_missing}
\expandafter\def\csname conformance-test:python-raises/typing-rejects/attr_non_object\endcsname{python-raises/typing-rejects/attr_non_object}
\expandafter\def\csname conformance-test:python-raises/typing-rejects/attr_unknown_member\endcsname{python-raises/typing-rejects/attr_unknown_member}
\expandafter\def\csname conformance-test:python-raises/typing-rejects/base_class_later\endcsname{python-raises/typing-rejects/base_class_later}
\expandafter\def\csname conformance-test:python-raises/typing-rejects/base_type_arg_unbound\endcsname{python-raises/typing-rejects/base_type_arg_unbound}
\expandafter\def\csname conformance-test:python-raises/typing-rejects/base_type_param\endcsname{python-raises/typing-rejects/base_type_param}
\expandafter\def\csname conformance-test:python-raises/typing-rejects/binop_non_number\endcsname{python-raises/typing-rejects/binop_non_number}
\expandafter\def\csname conformance-test:python-raises/typing-rejects/binop_union_none\endcsname{python-raises/typing-rejects/binop_union_none}
\expandafter\def\csname conformance-test:python-raises/typing-rejects/call_keyword_arg\endcsname{python-raises/typing-rejects/call_keyword_arg}
\expandafter\def\csname conformance-test:python-raises/typing-rejects/call_non_callable_typed\endcsname{python-raises/typing-rejects/call_non_callable_typed}
\expandafter\def\csname conformance-test:python-raises/typing-rejects/call_result_not_callable\endcsname{python-raises/typing-rejects/call_result_not_callable}
\expandafter\def\csname conformance-test:python-raises/typing-rejects/call_too_few_args\endcsname{python-raises/typing-rejects/call_too_few_args}
\expandafter\def\csname conformance-test:python-raises/typing-rejects/call_too_many_args\endcsname{python-raises/typing-rejects/call_too_many_args}
\expandafter\def\csname conformance-test:python-raises/typing-rejects/callable_not_imported\endcsname{python-raises/typing-rejects/callable_not_imported}
\expandafter\def\csname conformance-test:python-raises/typing-rejects/class_before_alias\endcsname{python-raises/typing-rejects/class_before_alias}
\expandafter\def\csname conformance-test:python-raises/typing-rejects/class_extend_arity\endcsname{python-raises/typing-rejects/class_extend_arity}
\expandafter\def\csname conformance-test:python-raises/typing-rejects/class_field_names_later_class\endcsname{python-raises/typing-rejects/class_field_names_later_class}
\expandafter\def\csname conformance-test:python-raises/typing-rejects/class_redeclared_identity\endcsname{python-raises/typing-rejects/class_redeclared_identity}
\expandafter\def\csname conformance-test:python-raises/typing-rejects/comprehension_guard_before_generator\endcsname{python-raises/typing-rejects/comprehension_guard_before_generator}
\expandafter\def\csname conformance-test:python-raises/typing-rejects/constr_explicit_arity\endcsname{python-raises/typing-rejects/constr_explicit_arity}
\expandafter\def\csname conformance-test:python-raises/typing-rejects/constructor_arity\endcsname{python-raises/typing-rejects/constructor_arity}
\expandafter\def\csname conformance-test:python-raises/typing-rejects/constructor_bad_keyword\endcsname{python-raises/typing-rejects/constructor_bad_keyword}
\expandafter\def\csname conformance-test:python-raises/typing-rejects/constructor_keyword_positional\endcsname{python-raises/typing-rejects/constructor_keyword_positional}
\expandafter\def\csname conformance-test:python-raises/typing-rejects/constructor_oversaturated\endcsname{python-raises/typing-rejects/constructor_oversaturated}
\expandafter\def\csname conformance-test:python-raises/typing-rejects/cycle\endcsname{python-raises/typing-rejects/cycle}
\expandafter\def\csname conformance-test:python-raises/typing-rejects/dataclass_not_imported\endcsname{python-raises/typing-rejects/dataclass_not_imported}
\expandafter\def\csname conformance-test:python-raises/typing-rejects/dataclass_unknown_base\endcsname{python-raises/typing-rejects/dataclass_unknown_base}
\expandafter\def\csname conformance-test:python-raises/typing-rejects/declared_not_assigned_use\endcsname{python-raises/typing-rejects/declared_not_assigned_use}
\expandafter\def\csname conformance-test:python-raises/typing-rejects/dict_list_key\endcsname{python-raises/typing-rejects/dict_list_key}
\expandafter\def\csname conformance-test:python-raises/typing-rejects/forward_alias_top\endcsname{python-raises/typing-rejects/forward_alias_top}
\expandafter\def\csname conformance-test:python-raises/typing-rejects/forward_base\endcsname{python-raises/typing-rejects/forward_base}
\expandafter\def\csname conformance-test:python-raises/typing-rejects/forward_class_in_signature\endcsname{python-raises/typing-rejects/forward_class_in_signature}
\expandafter\def\csname conformance-test:python-raises/typing-rejects/forward_class_top\endcsname{python-raises/typing-rejects/forward_class_top}
\expandafter\def\csname conformance-test:python-raises/typing-rejects/from_import_arity\endcsname{python-raises/typing-rejects/from_import_arity}
\expandafter\def\csname conformance-test:python-raises/typing-rejects/from_import_bad_containing\endcsname{python-raises/typing-rejects/from_import_bad_containing}
\expandafter\def\csname conformance-test:python-raises/typing-rejects/from_import_unassigned\endcsname{python-raises/typing-rejects/from_import_unassigned}
\expandafter\def\csname conformance-test:python-raises/typing-rejects/from_import_unknown_member\endcsname{python-raises/typing-rejects/from_import_unknown_member}
\expandafter\def\csname conformance-test:python-raises/typing-rejects/generic_constr_arity\endcsname{python-raises/typing-rejects/generic_constr_arity}
\expandafter\def\csname conformance-test:python-raises/typing-rejects/import_bad_containing\endcsname{python-raises/typing-rejects/import_bad_containing}
\expandafter\def\csname conformance-test:python-raises/typing-rejects/iterate_non_sequence\endcsname{python-raises/typing-rejects/iterate_non_sequence}
\expandafter\def\csname conformance-test:python-raises/typing-rejects/lambda_applied_arity\endcsname{python-raises/typing-rejects/lambda_applied_arity}
\expandafter\def\csname conformance-test:python-raises/typing-rejects/len_int\endcsname{python-raises/typing-rejects/len_int}
\expandafter\def\csname conformance-test:python-raises/typing-rejects/list_repeat_float\endcsname{python-raises/typing-rejects/list_repeat_float}
\expandafter\def\csname conformance-test:python-raises/typing-rejects/literal_not_imported\endcsname{python-raises/typing-rejects/literal_not_imported}
\expandafter\def\csname conformance-test:python-raises/typing-rejects/member_builtin\endcsname{python-raises/typing-rejects/member_builtin}
\expandafter\def\csname conformance-test:python-raises/typing-rejects/membership_str_int\endcsname{python-raises/typing-rejects/membership_str_int}
\expandafter\def\csname conformance-test:python-raises/typing-rejects/missing_module\endcsname{python-raises/typing-rejects/missing_module}
\expandafter\def\csname conformance-test:python-raises/typing-rejects/mutual_split_by_call\endcsname{python-raises/typing-rejects/mutual_split_by_call}
\expandafter\def\csname conformance-test:python-raises/typing-rejects/ordering_str_int\endcsname{python-raises/typing-rejects/ordering_str_int}
\expandafter\def\csname conformance-test:python-raises/typing-rejects/pat_constr_excess_subpatterns\endcsname{python-raises/typing-rejects/pat_constr_excess_subpatterns}
\expandafter\def\csname conformance-test:python-raises/typing-rejects/pat_constr_keyword_positional\endcsname{python-raises/typing-rejects/pat_constr_keyword_positional}
\expandafter\def\csname conformance-test:python-raises/typing-rejects/pat_constr_unknown\endcsname{python-raises/typing-rejects/pat_constr_unknown}
\expandafter\def\csname conformance-test:python-raises/typing-rejects/pat_head_closure\endcsname{python-raises/typing-rejects/pat_head_closure}
\expandafter\def\csname conformance-test:python-raises/typing-rejects/pat_head_module\endcsname{python-raises/typing-rejects/pat_head_module}
\expandafter\def\csname conformance-test:python-raises/typing-rejects/pat_head_sized\endcsname{python-raises/typing-rejects/pat_head_sized}
\expandafter\def\csname conformance-test:python-raises/typing-rejects/pat_head_variable\endcsname{python-raises/typing-rejects/pat_head_variable}
\expandafter\def\csname conformance-test:python-raises/typing-rejects/pat_list_on_tuple_component\endcsname{python-raises/typing-rejects/pat_list_on_tuple_component}
\expandafter\def\csname conformance-test:python-raises/typing-rejects/pattern_var_before_match\endcsname{python-raises/typing-rejects/pattern_var_before_match}
\expandafter\def\csname conformance-test:python-raises/typing-rejects/qualified_class_unknown\endcsname{python-raises/typing-rejects/qualified_class_unknown}
\expandafter\def\csname conformance-test:python-raises/typing-rejects/range_pattern\endcsname{python-raises/typing-rejects/range_pattern}
\expandafter\def\csname conformance-test:python-raises/typing-rejects/range_str_arg\endcsname{python-raises/typing-rejects/range_str_arg}
\expandafter\def\csname conformance-test:python-raises/typing-rejects/round_str\endcsname{python-raises/typing-rejects/round_str}
\expandafter\def\csname conformance-test:python-raises/typing-rejects/self_import\endcsname{python-raises/typing-rejects/self_import}
\expandafter\def\csname conformance-test:python-raises/typing-rejects/self_referential_field\endcsname{python-raises/typing-rejects/self_referential_field}
\expandafter\def\csname conformance-test:python-raises/typing-rejects/shadowed_dict\endcsname{python-raises/typing-rejects/shadowed_dict}
\expandafter\def\csname conformance-test:python-raises/typing-rejects/shadowed_list\endcsname{python-raises/typing-rejects/shadowed_list}
\expandafter\def\csname conformance-test:python-raises/typing-rejects/shadowed_tuple\endcsname{python-raises/typing-rejects/shadowed_tuple}
\expandafter\def\csname conformance-test:python-raises/typing-rejects/sized_not_imported\endcsname{python-raises/typing-rejects/sized_not_imported}
\expandafter\def\csname conformance-test:python-raises/typing-rejects/str_repeat_float\endcsname{python-raises/typing-rejects/str_repeat_float}
\expandafter\def\csname conformance-test:python-raises/typing-rejects/subclass_arity\endcsname{python-raises/typing-rejects/subclass_arity}
\expandafter\def\csname conformance-test:python-raises/typing-rejects/submodule_not_imported\endcsname{python-raises/typing-rejects/submodule_not_imported}
\expandafter\def\csname conformance-test:python-raises/typing-rejects/subscript_bad_index\endcsname{python-raises/typing-rejects/subscript_bad_index}
\expandafter\def\csname conformance-test:python-raises/typing-rejects/subscript_dict_bad_key\endcsname{python-raises/typing-rejects/subscript_dict_bad_key}
\expandafter\def\csname conformance-test:python-raises/typing-rejects/subscript_non_list\endcsname{python-raises/typing-rejects/subscript_non_list}
\expandafter\def\csname conformance-test:python-raises/typing-rejects/subscript_str_bad_index\endcsname{python-raises/typing-rejects/subscript_str_bad_index}
\expandafter\def\csname conformance-test:python-raises/typing-rejects/subscript_tuple_str_index\endcsname{python-raises/typing-rejects/subscript_tuple_str_index}
\expandafter\def\csname conformance-test:python-raises/typing-rejects/top_level_assert_false\endcsname{python-raises/typing-rejects/top_level_assert_false}
\expandafter\def\csname conformance-test:python-raises/typing-rejects/top_level_assert_false_then_print\endcsname{python-raises/typing-rejects/top_level_assert_false_then_print}
\expandafter\def\csname conformance-test:python-raises/typing-rejects/tuple_index_neg_range\endcsname{python-raises/typing-rejects/tuple_index_neg_range}
\expandafter\def\csname conformance-test:python-raises/typing-rejects/tuple_index_range\endcsname{python-raises/typing-rejects/tuple_index_range}
\expandafter\def\csname conformance-test:python-raises/typing-rejects/type_alias_as_pattern\endcsname{python-raises/typing-rejects/type_alias_as_pattern}
\expandafter\def\csname conformance-test:python-raises/typing-rejects/type_alias_param_scope\endcsname{python-raises/typing-rejects/type_alias_param_scope}
\expandafter\def\csname conformance-test:python-raises/typing-rejects/type_param_of_other_class\endcsname{python-raises/typing-rejects/type_param_of_other_class}
\expandafter\def\csname conformance-test:python-raises/typing-rejects/unary_non_number\endcsname{python-raises/typing-rejects/unary_non_number}
\expandafter\def\csname conformance-test:python-raises/typing-rejects/unassigned_member\endcsname{python-raises/typing-rejects/unassigned_member}
\expandafter\def\csname conformance-test:python-raises/typing-rejects/unbound_local\endcsname{python-raises/typing-rejects/unbound_local}
\expandafter\def\csname conformance-test:python-raises/typing-rejects/unknown_module\endcsname{python-raises/typing-rejects/unknown_module}
\expandafter\def\csname conformance-test:python-raises/typing-rejects/unknown_submodule\endcsname{python-raises/typing-rejects/unknown_submodule}
\expandafter\def\csname conformance-test:python-raises/typing-rejects/use_before_declaration_top\endcsname{python-raises/typing-rejects/use_before_declaration_top}
\expandafter\def\csname conformance-test:python-raises/typing-rejects/use_before_if_declaration\endcsname{python-raises/typing-rejects/use_before_if_declaration}
\expandafter\def\csname conformance-test:python-raises/undefined/eq_function_object_then_index_error\endcsname{python-raises/undefined/eq_function_object_then_index_error}
\expandafter\def\csname conformance-test:python-raises/undefined/eq_nan_container_then_zero_division\endcsname{python-raises/undefined/eq_nan_container_then_zero_division}
\expandafter\def\csname conformance-test:python-raises/undefined/power_overflow\endcsname{python-raises/undefined/power_overflow}
\expandafter\def\csname conformance-test:python-rejects/excluded-for-now/callable_ellipsis_before_unreachable_case\endcsname{python-rejects/excluded-for-now/callable_ellipsis_before_unreachable_case}
\expandafter\def\csname conformance-test:python-rejects/parser-rejects/break_outside_loop\endcsname{python-rejects/parser-rejects/break_outside_loop}
\expandafter\def\csname conformance-test:python-rejects/parser-rejects/call_dup_keyword\endcsname{python-rejects/parser-rejects/call_dup_keyword}
\expandafter\def\csname conformance-test:python-rejects/parser-rejects/class_dup_type_param\endcsname{python-rejects/parser-rejects/class_dup_type_param}
\expandafter\def\csname conformance-test:python-rejects/parser-rejects/constructor_dup_keyword\endcsname{python-rejects/parser-rejects/constructor_dup_keyword}
\expandafter\def\csname conformance-test:python-rejects/parser-rejects/continue_outside_loop\endcsname{python-rejects/parser-rejects/continue_outside_loop}
\expandafter\def\csname conformance-test:python-rejects/parser-rejects/duplicate_param\endcsname{python-rejects/parser-rejects/duplicate_param}
\expandafter\def\csname conformance-test:python-rejects/parser-rejects/duplicate_type_param\endcsname{python-rejects/parser-rejects/duplicate_type_param}
\expandafter\def\csname conformance-test:python-rejects/parser-rejects/lambda_applied_duplicate_param\endcsname{python-rejects/parser-rejects/lambda_applied_duplicate_param}
\expandafter\def\csname conformance-test:python-rejects/parser-rejects/lambda_duplicate_param\endcsname{python-rejects/parser-rejects/lambda_duplicate_param}
\expandafter\def\csname conformance-test:python-rejects/parser-rejects/nonlinear_pattern\endcsname{python-rejects/parser-rejects/nonlinear_pattern}
\expandafter\def\csname conformance-test:python-rejects/parser-rejects/pat_as_nonlinear\endcsname{python-rejects/parser-rejects/pat_as_nonlinear}
\expandafter\def\csname conformance-test:python-rejects/parser-rejects/pat_constr_dup_keyword\endcsname{python-rejects/parser-rejects/pat_constr_dup_keyword}
\expandafter\def\csname conformance-test:python-rejects/parser-rejects/pat_dict_dup_key\endcsname{python-rejects/parser-rejects/pat_dict_dup_key}
\expandafter\def\csname conformance-test:python-rejects/parser-rejects/pat_dict_nonlinear\endcsname{python-rejects/parser-rejects/pat_dict_nonlinear}
\expandafter\def\csname conformance-test:python-rejects/parser-rejects/pat_dup_variable\endcsname{python-rejects/parser-rejects/pat_dup_variable}
\expandafter\def\csname conformance-test:python-rejects/parser-rejects/return_in_top_level_if\endcsname{python-rejects/parser-rejects/return_in_top_level_if}
\expandafter\def\csname conformance-test:python-rejects/parser-rejects/top_level_return\endcsname{python-rejects/parser-rejects/top_level_return}
\expandafter\def\csname conformance-test:python-rejects/typing-rejects/match_catchall_unreachable\endcsname{python-rejects/typing-rejects/match_catchall_unreachable}
\expandafter\def\csname conformance-test:python-rejects/typing-rejects/match_wildcard_unreachable\endcsname{python-rejects/typing-rejects/match_wildcard_unreachable}
\expandafter\def\csname conformance-test:python-succeeds/agrees/alias_later_class_args\endcsname{python-succeeds/agrees/alias_later_class_args}
\expandafter\def\csname conformance-test:python-succeeds/agrees/annotated_assign\endcsname{python-succeeds/agrees/annotated_assign}
\expandafter\def\csname conformance-test:python-succeeds/agrees/argv\endcsname{python-succeeds/agrees/argv}
\expandafter\def\csname conformance-test:python-succeeds/agrees/assert_false\endcsname{python-succeeds/agrees/assert_false}
\expandafter\def\csname conformance-test:python-succeeds/agrees/assert_false_function_branch\endcsname{python-succeeds/agrees/assert_false_function_branch}
\expandafter\def\csname conformance-test:python-succeeds/agrees/assert_false_module_branch\endcsname{python-succeeds/agrees/assert_false_module_branch}
\expandafter\def\csname conformance-test:python-succeeds/agrees/assert_false_msg\endcsname{python-succeeds/agrees/assert_false_msg}
\expandafter\def\csname conformance-test:python-succeeds/agrees/attr_access\endcsname{python-succeeds/agrees/attr_access}
\expandafter\def\csname conformance-test:python-succeeds/agrees/attr_field_type\endcsname{python-succeeds/agrees/attr_field_type}
\expandafter\def\csname conformance-test:python-succeeds/agrees/binop_int_at_float\endcsname{python-succeeds/agrees/binop_int_at_float}
\expandafter\def\csname conformance-test:python-succeeds/agrees/binop_union_below_float\endcsname{python-succeeds/agrees/binop_union_below_float}
\expandafter\def\csname conformance-test:python-succeeds/agrees/binop_union_left\endcsname{python-succeeds/agrees/binop_union_left}
\expandafter\def\csname conformance-test:python-succeeds/agrees/binop_union_right\endcsname{python-succeeds/agrees/binop_union_right}
\expandafter\def\csname conformance-test:python-succeeds/agrees/bool_chain_and\endcsname{python-succeeds/agrees/bool_chain_and}
\expandafter\def\csname conformance-test:python-succeeds/agrees/bool_chain_or\endcsname{python-succeeds/agrees/bool_chain_or}
\expandafter\def\csname conformance-test:python-succeeds/agrees/bool_op\endcsname{python-succeeds/agrees/bool_op}
\expandafter\def\csname conformance-test:python-succeeds/agrees/builtin_shadow\endcsname{python-succeeds/agrees/builtin_shadow}
\expandafter\def\csname conformance-test:python-succeeds/agrees/call_stmt_callable_param\endcsname{python-succeeds/agrees/call_stmt_callable_param}
\expandafter\def\csname conformance-test:python-succeeds/agrees/call_stmt_union_mixed\endcsname{python-succeeds/agrees/call_stmt_union_mixed}
\expandafter\def\csname conformance-test:python-succeeds/agrees/call_stmt_union_none\endcsname{python-succeeds/agrees/call_stmt_union_none}
\expandafter\def\csname conformance-test:python-succeeds/agrees/callable_param_contravariant\endcsname{python-succeeds/agrees/callable_param_contravariant}
\expandafter\def\csname conformance-test:python-succeeds/agrees/callable_result_covariant\endcsname{python-succeeds/agrees/callable_result_covariant}
\expandafter\def\csname conformance-test:python-succeeds/agrees/child_after_parent\endcsname{python-succeeds/agrees/child_after_parent}
\expandafter\def\csname conformance-test:python-succeeds/agrees/child_imports_parent\endcsname{python-succeeds/agrees/child_imports_parent}
\expandafter\def\csname conformance-test:python-succeeds/agrees/class_shadowed_call\endcsname{python-succeeds/agrees/class_shadowed_call}
\expandafter\def\csname conformance-test:python-succeeds/agrees/class_type_across_modules\endcsname{python-succeeds/agrees/class_type_across_modules}
\expandafter\def\csname conformance-test:python-succeeds/agrees/comp_over_dict\endcsname{python-succeeds/agrees/comp_over_dict}
\expandafter\def\csname conformance-test:python-succeeds/agrees/comp_over_str\endcsname{python-succeeds/agrees/comp_over_str}
\expandafter\def\csname conformance-test:python-succeeds/agrees/comp_over_str_literal\endcsname{python-succeeds/agrees/comp_over_str_literal}
\expandafter\def\csname conformance-test:python-succeeds/agrees/comp_over_tuple\endcsname{python-succeeds/agrees/comp_over_tuple}
\expandafter\def\csname conformance-test:python-succeeds/agrees/comp_over_tuple_literal\endcsname{python-succeeds/agrees/comp_over_tuple_literal}
\expandafter\def\csname conformance-test:python-succeeds/agrees/comprehension_capture_outer\endcsname{python-succeeds/agrees/comprehension_capture_outer}
\expandafter\def\csname conformance-test:python-succeeds/agrees/comprehension_capture_outer_guard\endcsname{python-succeeds/agrees/comprehension_capture_outer_guard}
\expandafter\def\csname conformance-test:python-succeeds/agrees/comprehension_capture_parameter\endcsname{python-succeeds/agrees/comprehension_capture_parameter}
\expandafter\def\csname conformance-test:python-succeeds/agrees/comprehension_var_local\endcsname{python-succeeds/agrees/comprehension_var_local}
\expandafter\def\csname conformance-test:python-succeeds/agrees/cond_check_both_empty\endcsname{python-succeeds/agrees/cond_check_both_empty}
\expandafter\def\csname conformance-test:python-succeeds/agrees/cond_join_sized\endcsname{python-succeeds/agrees/cond_join_sized}
\expandafter\def\csname conformance-test:python-succeeds/agrees/cond_synth_empty_branch\endcsname{python-succeeds/agrees/cond_synth_empty_branch}
\expandafter\def\csname conformance-test:python-succeeds/agrees/constr_keyword_order\endcsname{python-succeeds/agrees/constr_keyword_order}
\expandafter\def\csname conformance-test:python-succeeds/agrees/constr_keyword_split\endcsname{python-succeeds/agrees/constr_keyword_split}
\expandafter\def\csname conformance-test:python-succeeds/agrees/dataclass_construct\endcsname{python-succeeds/agrees/dataclass_construct}
\expandafter\def\csname conformance-test:python-succeeds/agrees/dataclass_construct_base\endcsname{python-succeeds/agrees/dataclass_construct_base}
\expandafter\def\csname conformance-test:python-succeeds/agrees/dataclass_construct_inherit\endcsname{python-succeeds/agrees/dataclass_construct_inherit}
\expandafter\def\csname conformance-test:python-succeeds/agrees/declare_then_assign_branches\endcsname{python-succeeds/agrees/declare_then_assign_branches}
\expandafter\def\csname conformance-test:python-succeeds/agrees/declare_then_assign_top\endcsname{python-succeeds/agrees/declare_then_assign_top}
\expandafter\def\csname conformance-test:python-succeeds/agrees/deep_qualified_class\endcsname{python-succeeds/agrees/deep_qualified_class}
\expandafter\def\csname conformance-test:python-succeeds/agrees/deep_sibling_submodules\endcsname{python-succeeds/agrees/deep_sibling_submodules}
\expandafter\def\csname conformance-test:python-succeeds/agrees/diamond\endcsname{python-succeeds/agrees/diamond}
\expandafter\def\csname conformance-test:python-succeeds/agrees/diamond_class\endcsname{python-succeeds/agrees/diamond_class}
\expandafter\def\csname conformance-test:python-succeeds/agrees/dict_check_wider\endcsname{python-succeeds/agrees/dict_check_wider}
\expandafter\def\csname conformance-test:python-succeeds/agrees/dict_commutative\endcsname{python-succeeds/agrees/dict_commutative}
\expandafter\def\csname conformance-test:python-succeeds/agrees/dict_comp_check_wider\endcsname{python-succeeds/agrees/dict_comp_check_wider}
\expandafter\def\csname conformance-test:python-succeeds/agrees/dict_comp_dup_key\endcsname{python-succeeds/agrees/dict_comp_dup_key}
\expandafter\def\csname conformance-test:python-succeeds/agrees/dict_comp_guard\endcsname{python-succeeds/agrees/dict_comp_guard}
\expandafter\def\csname conformance-test:python-succeeds/agrees/dict_duplicate_key\endcsname{python-succeeds/agrees/dict_duplicate_key}
\expandafter\def\csname conformance-test:python-succeeds/agrees/dict_insertion_order\endcsname{python-succeeds/agrees/dict_insertion_order}
\expandafter\def\csname conformance-test:python-succeeds/agrees/dict_synth\endcsname{python-succeeds/agrees/dict_synth}
\expandafter\def\csname conformance-test:python-succeeds/agrees/dict_synth_elem_checked\endcsname{python-succeeds/agrees/dict_synth_elem_checked}
\expandafter\def\csname conformance-test:python-succeeds/agrees/dict_value_join\endcsname{python-succeeds/agrees/dict_value_join}
\expandafter\def\csname conformance-test:python-succeeds/agrees/dotted_import\endcsname{python-succeeds/agrees/dotted_import}
\expandafter\def\csname conformance-test:python-succeeds/agrees/empty\endcsname{python-succeeds/agrees/empty}
\expandafter\def\csname conformance-test:python-succeeds/agrees/empty_module\endcsname{python-succeeds/agrees/empty_module}
\expandafter\def\csname conformance-test:python-succeeds/agrees/empty_tuple_type\endcsname{python-succeeds/agrees/empty_tuple_type}
\expandafter\def\csname conformance-test:python-succeeds/agrees/eq_dict_nan_decided_early\endcsname{python-succeeds/agrees/eq_dict_nan_decided_early}
\expandafter\def\csname conformance-test:python-succeeds/agrees/eq_int_float\endcsname{python-succeeds/agrees/eq_int_float}
\expandafter\def\csname conformance-test:python-succeeds/agrees/eq_int_float_inexact\endcsname{python-succeeds/agrees/eq_int_float_inexact}
\expandafter\def\csname conformance-test:python-succeeds/agrees/eq_mutually_recursive_generic_classes\endcsname{python-succeeds/agrees/eq_mutually_recursive_generic_classes}
\expandafter\def\csname conformance-test:python-succeeds/agrees/eq_nan_decided_early\endcsname{python-succeeds/agrees/eq_nan_decided_early}
\expandafter\def\csname conformance-test:python-succeeds/agrees/eq_nan_direct\endcsname{python-succeeds/agrees/eq_nan_direct}
\expandafter\def\csname conformance-test:python-succeeds/agrees/eq_object_operands\endcsname{python-succeeds/agrees/eq_object_operands}
\expandafter\def\csname conformance-test:python-succeeds/agrees/eq_recursive_class\endcsname{python-succeeds/agrees/eq_recursive_class}
\expandafter\def\csname conformance-test:python-succeeds/agrees/eq_recursive_generic_class\endcsname{python-succeeds/agrees/eq_recursive_generic_class}
\expandafter\def\csname conformance-test:python-succeeds/agrees/eq_subclass\endcsname{python-succeeds/agrees/eq_subclass}
\expandafter\def\csname conformance-test:python-succeeds/agrees/eq_union\endcsname{python-succeeds/agrees/eq_union}
\expandafter\def\csname conformance-test:python-succeeds/agrees/eq_union_literal\endcsname{python-succeeds/agrees/eq_union_literal}
\expandafter\def\csname conformance-test:python-succeeds/agrees/eq_zero_neg_zero\endcsname{python-succeeds/agrees/eq_zero_neg_zero}
\expandafter\def\csname conformance-test:python-succeeds/agrees/exempt_containing_of_importer\endcsname{python-succeeds/agrees/exempt_containing_of_importer}
\expandafter\def\csname conformance-test:python-succeeds/agrees/exit_status\endcsname{python-succeeds/agrees/exit_status}
\expandafter\def\csname conformance-test:python-succeeds/agrees/extend_imported_class\endcsname{python-succeeds/agrees/extend_imported_class}
\expandafter\def\csname conformance-test:python-succeeds/agrees/extend_qualified_class\endcsname{python-succeeds/agrees/extend_qualified_class}
\expandafter\def\csname conformance-test:python-succeeds/agrees/float_add_rounding\endcsname{python-succeeds/agrees/float_add_rounding}
\expandafter\def\csname conformance-test:python-succeeds/agrees/float_floor_div_mod\endcsname{python-succeeds/agrees/float_floor_div_mod}
\expandafter\def\csname conformance-test:python-succeeds/agrees/float_literal_overflow\endcsname{python-succeeds/agrees/float_literal_overflow}
\expandafter\def\csname conformance-test:python-succeeds/agrees/float_overflow_inf\endcsname{python-succeeds/agrees/float_overflow_inf}
\expandafter\def\csname conformance-test:python-succeeds/agrees/floor_div_mod\endcsname{python-succeeds/agrees/floor_div_mod}
\expandafter\def\csname conformance-test:python-succeeds/agrees/floor_div_mod_negative\endcsname{python-succeeds/agrees/floor_div_mod_negative}
\expandafter\def\csname conformance-test:python-succeeds/agrees/from_import\endcsname{python-succeeds/agrees/from_import}
\expandafter\def\csname conformance-test:python-succeeds/agrees/from_import_alias\endcsname{python-succeeds/agrees/from_import_alias}
\expandafter\def\csname conformance-test:python-succeeds/agrees/from_import_class\endcsname{python-succeeds/agrees/from_import_class}
\expandafter\def\csname conformance-test:python-succeeds/agrees/from_import_multi\endcsname{python-succeeds/agrees/from_import_multi}
\expandafter\def\csname conformance-test:python-succeeds/agrees/from_import_subclass\endcsname{python-succeeds/agrees/from_import_subclass}
\expandafter\def\csname conformance-test:python-succeeds/agrees/from_import_submodule\endcsname{python-succeeds/agrees/from_import_submodule}
\expandafter\def\csname conformance-test:python-succeeds/agrees/generic_annotation\endcsname{python-succeeds/agrees/generic_annotation}
\expandafter\def\csname conformance-test:python-succeeds/agrees/generic_annotation_equivalent_args\endcsname{python-succeeds/agrees/generic_annotation_equivalent_args}
\expandafter\def\csname conformance-test:python-succeeds/agrees/generic_attribute\endcsname{python-succeeds/agrees/generic_attribute}
\expandafter\def\csname conformance-test:python-succeeds/agrees/generic_base_chain\endcsname{python-succeeds/agrees/generic_base_chain}
\expandafter\def\csname conformance-test:python-succeeds/agrees/generic_base_instantiated\endcsname{python-succeeds/agrees/generic_base_instantiated}
\expandafter\def\csname conformance-test:python-succeeds/agrees/generic_base_nested_arg\endcsname{python-succeeds/agrees/generic_base_nested_arg}
\expandafter\def\csname conformance-test:python-succeeds/agrees/generic_base_two_params\endcsname{python-succeeds/agrees/generic_base_two_params}
\expandafter\def\csname conformance-test:python-succeeds/agrees/generic_call_inference\endcsname{python-succeeds/agrees/generic_call_inference}
\expandafter\def\csname conformance-test:python-succeeds/agrees/generic_chain_upcast\endcsname{python-succeeds/agrees/generic_chain_upcast}
\expandafter\def\csname conformance-test:python-succeeds/agrees/generic_class\endcsname{python-succeeds/agrees/generic_class}
\expandafter\def\csname conformance-test:python-succeeds/agrees/generic_constr\endcsname{python-succeeds/agrees/generic_constr}
\expandafter\def\csname conformance-test:python-succeeds/agrees/generic_constr_explicit\endcsname{python-succeeds/agrees/generic_constr_explicit}
\expandafter\def\csname conformance-test:python-succeeds/agrees/generic_constr_explicit_pair\endcsname{python-succeeds/agrees/generic_constr_explicit_pair}
\expandafter\def\csname conformance-test:python-succeeds/agrees/generic_constr_explicit_union\endcsname{python-succeeds/agrees/generic_constr_explicit_union}
\expandafter\def\csname conformance-test:python-succeeds/agrees/generic_constr_join\endcsname{python-succeeds/agrees/generic_constr_join}
\expandafter\def\csname conformance-test:python-succeeds/agrees/generic_constr_keyword\endcsname{python-succeeds/agrees/generic_constr_keyword}
\expandafter\def\csname conformance-test:python-succeeds/agrees/generic_constr_subclass\endcsname{python-succeeds/agrees/generic_constr_subclass}
\expandafter\def\csname conformance-test:python-succeeds/agrees/generic_def\endcsname{python-succeeds/agrees/generic_def}
\expandafter\def\csname conformance-test:python-succeeds/agrees/generic_def_in_branch\endcsname{python-succeeds/agrees/generic_def_in_branch}
\expandafter\def\csname conformance-test:python-succeeds/agrees/generic_function_argument\endcsname{python-succeeds/agrees/generic_function_argument}
\expandafter\def\csname conformance-test:python-succeeds/agrees/generic_higher_order\endcsname{python-succeeds/agrees/generic_higher_order}
\expandafter\def\csname conformance-test:python-succeeds/agrees/generic_import\endcsname{python-succeeds/agrees/generic_import}
\expandafter\def\csname conformance-test:python-succeeds/agrees/generic_invariant_arg\endcsname{python-succeeds/agrees/generic_invariant_arg}
\expandafter\def\csname conformance-test:python-succeeds/agrees/generic_join\endcsname{python-succeeds/agrees/generic_join}
\expandafter\def\csname conformance-test:python-succeeds/agrees/generic_lambda_arg_inferred\endcsname{python-succeeds/agrees/generic_lambda_arg_inferred}
\expandafter\def\csname conformance-test:python-succeeds/agrees/generic_match_subclass_then_base\endcsname{python-succeeds/agrees/generic_match_subclass_then_base}
\expandafter\def\csname conformance-test:python-succeeds/agrees/generic_none_statement\endcsname{python-succeeds/agrees/generic_none_statement}
\expandafter\def\csname conformance-test:python-succeeds/agrees/generic_pattern\endcsname{python-succeeds/agrees/generic_pattern}
\expandafter\def\csname conformance-test:python-succeeds/agrees/generic_pattern_subclass_scrutinee\endcsname{python-succeeds/agrees/generic_pattern_subclass_scrutinee}
\expandafter\def\csname conformance-test:python-succeeds/agrees/generic_recursion\endcsname{python-succeeds/agrees/generic_recursion}
\expandafter\def\csname conformance-test:python-succeeds/agrees/generic_recursion_union\endcsname{python-succeeds/agrees/generic_recursion_union}
\expandafter\def\csname conformance-test:python-succeeds/agrees/generic_tree_match\endcsname{python-succeeds/agrees/generic_tree_match}
\expandafter\def\csname conformance-test:python-succeeds/agrees/generic_type_arg_base_type\endcsname{python-succeeds/agrees/generic_type_arg_base_type}
\expandafter\def\csname conformance-test:python-succeeds/agrees/identifier_outside_latin1\endcsname{python-succeeds/agrees/identifier_outside_latin1}
\expandafter\def\csname conformance-test:python-succeeds/agrees/if_exp\endcsname{python-succeeds/agrees/if_exp}
\expandafter\def\csname conformance-test:python-succeeds/agrees/implicit_none\endcsname{python-succeeds/agrees/implicit_none}
\expandafter\def\csname conformance-test:python-succeeds/agrees/implicit_return\endcsname{python-succeeds/agrees/implicit_return}
\expandafter\def\csname conformance-test:python-succeeds/agrees/import_predefined\endcsname{python-succeeds/agrees/import_predefined}
\expandafter\def\csname conformance-test:python-succeeds/agrees/import_submodule_attr\endcsname{python-succeeds/agrees/import_submodule_attr}
\expandafter\def\csname conformance-test:python-succeeds/agrees/import_twice\endcsname{python-succeeds/agrees/import_twice}
\expandafter\def\csname conformance-test:python-succeeds/agrees/int_below_float\endcsname{python-succeeds/agrees/int_below_float}
\expandafter\def\csname conformance-test:python-succeeds/agrees/lambda_annotated\endcsname{python-succeeds/agrees/lambda_annotated}
\expandafter\def\csname conformance-test:python-succeeds/agrees/lambda_applied\endcsname{python-succeeds/agrees/lambda_applied}
\expandafter\def\csname conformance-test:python-succeeds/agrees/lambda_applied_checked\endcsname{python-succeeds/agrees/lambda_applied_checked}
\expandafter\def\csname conformance-test:python-succeeds/agrees/lambda_applied_synth\endcsname{python-succeeds/agrees/lambda_applied_synth}
\expandafter\def\csname conformance-test:python-succeeds/agrees/lambda_argument\endcsname{python-succeeds/agrees/lambda_argument}
\expandafter\def\csname conformance-test:python-succeeds/agrees/list_check_wider\endcsname{python-succeeds/agrees/list_check_wider}
\expandafter\def\csname conformance-test:python-succeeds/agrees/list_comp_float\endcsname{python-succeeds/agrees/list_comp_float}
\expandafter\def\csname conformance-test:python-succeeds/agrees/list_comp_generators\endcsname{python-succeeds/agrees/list_comp_generators}
\expandafter\def\csname conformance-test:python-succeeds/agrees/list_comp_synth_base_type\endcsname{python-succeeds/agrees/list_comp_synth_base_type}
\expandafter\def\csname conformance-test:python-succeeds/agrees/list_elem_checked\endcsname{python-succeeds/agrees/list_elem_checked}
\expandafter\def\csname conformance-test:python-succeeds/agrees/list_ops\endcsname{python-succeeds/agrees/list_ops}
\expandafter\def\csname conformance-test:python-succeeds/agrees/list_synth_base_type_eq\endcsname{python-succeeds/agrees/list_synth_base_type_eq}
\expandafter\def\csname conformance-test:python-succeeds/agrees/list_synth_elem_checked\endcsname{python-succeeds/agrees/list_synth_elem_checked}
\expandafter\def\csname conformance-test:python-succeeds/agrees/literal_disjunct_union\endcsname{python-succeeds/agrees/literal_disjunct_union}
\expandafter\def\csname conformance-test:python-succeeds/agrees/literal_negative_annotation\endcsname{python-succeeds/agrees/literal_negative_annotation}
\expandafter\def\csname conformance-test:python-succeeds/agrees/match_as_simple\endcsname{python-succeeds/agrees/match_as_simple}
\expandafter\def\csname conformance-test:python-succeeds/agrees/match_as_union\endcsname{python-succeeds/agrees/match_as_union}
\expandafter\def\csname conformance-test:python-succeeds/agrees/match_base_transitive\endcsname{python-succeeds/agrees/match_base_transitive}
\expandafter\def\csname conformance-test:python-succeeds/agrees/match_basic\endcsname{python-succeeds/agrees/match_basic}
\expandafter\def\csname conformance-test:python-succeeds/agrees/match_bool_exhaustive\endcsname{python-succeeds/agrees/match_bool_exhaustive}
\expandafter\def\csname conformance-test:python-succeeds/agrees/match_class\endcsname{python-succeeds/agrees/match_class}
\expandafter\def\csname conformance-test:python-succeeds/agrees/match_dict\endcsname{python-succeeds/agrees/match_dict}
\expandafter\def\csname conformance-test:python-succeeds/agrees/match_dict_empty\endcsname{python-succeeds/agrees/match_dict_empty}
\expandafter\def\csname conformance-test:python-succeeds/agrees/match_dict_missing\endcsname{python-succeeds/agrees/match_dict_missing}
\expandafter\def\csname conformance-test:python-succeeds/agrees/match_dict_partial\endcsname{python-succeeds/agrees/match_dict_partial}
\expandafter\def\csname conformance-test:python-succeeds/agrees/match_dict_same_key\endcsname{python-succeeds/agrees/match_dict_same_key}
\expandafter\def\csname conformance-test:python-succeeds/agrees/match_float_literal\endcsname{python-succeeds/agrees/match_float_literal}
\expandafter\def\csname conformance-test:python-succeeds/agrees/match_float_literal_residual\endcsname{python-succeeds/agrees/match_float_literal_residual}
\expandafter\def\csname conformance-test:python-succeeds/agrees/match_list\endcsname{python-succeeds/agrees/match_list}
\expandafter\def\csname conformance-test:python-succeeds/agrees/match_list_rows\endcsname{python-succeeds/agrees/match_list_rows}
\expandafter\def\csname conformance-test:python-succeeds/agrees/match_literal_exhaustive\endcsname{python-succeeds/agrees/match_literal_exhaustive}
\expandafter\def\csname conformance-test:python-succeeds/agrees/match_neg_lit\endcsname{python-succeeds/agrees/match_neg_lit}
\expandafter\def\csname conformance-test:python-succeeds/agrees/match_nested\endcsname{python-succeeds/agrees/match_nested}
\expandafter\def\csname conformance-test:python-succeeds/agrees/match_nested_class_irrefutable\endcsname{python-succeeds/agrees/match_nested_class_irrefutable}
\expandafter\def\csname conformance-test:python-succeeds/agrees/match_none_exhaustive\endcsname{python-succeeds/agrees/match_none_exhaustive}
\expandafter\def\csname conformance-test:python-succeeds/agrees/match_partial\endcsname{python-succeeds/agrees/match_partial}
\expandafter\def\csname conformance-test:python-succeeds/agrees/match_partial_for_mypy_fallthrough\endcsname{python-succeeds/agrees/match_partial_for_mypy_fallthrough}
\expandafter\def\csname conformance-test:python-succeeds/agrees/match_returning_branch\endcsname{python-succeeds/agrees/match_returning_branch}
\expandafter\def\csname conformance-test:python-succeeds/agrees/match_seq_union_catch_all\endcsname{python-succeeds/agrees/match_seq_union_catch_all}
\expandafter\def\csname conformance-test:python-succeeds/agrees/match_singleton\endcsname{python-succeeds/agrees/match_singleton}
\expandafter\def\csname conformance-test:python-succeeds/agrees/match_singleton_no_parentheses\endcsname{python-succeeds/agrees/match_singleton_no_parentheses}
\expandafter\def\csname conformance-test:python-succeeds/agrees/match_split_sharper\endcsname{python-succeeds/agrees/match_split_sharper}
\expandafter\def\csname conformance-test:python-succeeds/agrees/match_subclass_fallthrough\endcsname{python-succeeds/agrees/match_subclass_fallthrough}
\expandafter\def\csname conformance-test:python-succeeds/agrees/match_tuple_lengths\endcsname{python-succeeds/agrees/match_tuple_lengths}
\expandafter\def\csname conformance-test:python-succeeds/agrees/match_tuple_no_parentheses\endcsname{python-succeeds/agrees/match_tuple_no_parentheses}
\expandafter\def\csname conformance-test:python-succeeds/agrees/match_tuple_one_refutable\endcsname{python-succeeds/agrees/match_tuple_one_refutable}
\expandafter\def\csname conformance-test:python-succeeds/agrees/match_union_alt\endcsname{python-succeeds/agrees/match_union_alt}
\expandafter\def\csname conformance-test:python-succeeds/agrees/match_union_bind\endcsname{python-succeeds/agrees/match_union_bind}
\expandafter\def\csname conformance-test:python-succeeds/agrees/match_union_rest_var\endcsname{python-succeeds/agrees/match_union_rest_var}
\expandafter\def\csname conformance-test:python-succeeds/agrees/match_var_after\endcsname{python-succeeds/agrees/match_var_after}
\expandafter\def\csname conformance-test:python-succeeds/agrees/match_var_bound_in_each_case\endcsname{python-succeeds/agrees/match_var_bound_in_each_case}
\expandafter\def\csname conformance-test:python-succeeds/agrees/match_var_join\endcsname{python-succeeds/agrees/match_var_join}
\expandafter\def\csname conformance-test:python-succeeds/agrees/match_zero_field_constr\endcsname{python-succeeds/agrees/match_zero_field_constr}
\expandafter\def\csname conformance-test:python-succeeds/agrees/membership\endcsname{python-succeeds/agrees/membership}
\expandafter\def\csname conformance-test:python-succeeds/agrees/membership_dict\endcsname{python-succeeds/agrees/membership_dict}
\expandafter\def\csname conformance-test:python-succeeds/agrees/membership_string\endcsname{python-succeeds/agrees/membership_string}
\expandafter\def\csname conformance-test:python-succeeds/agrees/membership_tuple\endcsname{python-succeeds/agrees/membership_tuple}
\expandafter\def\csname conformance-test:python-succeeds/agrees/membership_tuple_join\endcsname{python-succeeds/agrees/membership_tuple_join}
\expandafter\def\csname conformance-test:python-succeeds/agrees/name_member\endcsname{python-succeeds/agrees/name_member}
\expandafter\def\csname conformance-test:python-succeeds/agrees/name_namespace\endcsname{python-succeeds/agrees/name_namespace}
\expandafter\def\csname conformance-test:python-succeeds/agrees/name_qualified\endcsname{python-succeeds/agrees/name_qualified}
\expandafter\def\csname conformance-test:python-succeeds/agrees/name_var\endcsname{python-succeeds/agrees/name_var}
\expandafter\def\csname conformance-test:python-succeeds/agrees/namespace_deep\endcsname{python-succeeds/agrees/namespace_deep}
\expandafter\def\csname conformance-test:python-succeeds/agrees/namespace_import\endcsname{python-succeeds/agrees/namespace_import}
\expandafter\def\csname conformance-test:python-succeeds/agrees/ne_ops\endcsname{python-succeeds/agrees/ne_ops}
\expandafter\def\csname conformance-test:python-succeeds/agrees/never_annotation\endcsname{python-succeeds/agrees/never_annotation}
\expandafter\def\csname conformance-test:python-succeeds/agrees/never_below\endcsname{python-succeeds/agrees/never_below}
\expandafter\def\csname conformance-test:python-succeeds/agrees/none_result_union_callee\endcsname{python-succeeds/agrees/none_result_union_callee}
\expandafter\def\csname conformance-test:python-succeeds/agrees/object_above\endcsname{python-succeeds/agrees/object_above}
\expandafter\def\csname conformance-test:python-succeeds/agrees/order_int_float\endcsname{python-succeeds/agrees/order_int_float}
\expandafter\def\csname conformance-test:python-succeeds/agrees/order_int_float_exact\endcsname{python-succeeds/agrees/order_int_float_exact}
\expandafter\def\csname conformance-test:python-succeeds/agrees/order_nan\endcsname{python-succeeds/agrees/order_nan}
\expandafter\def\csname conformance-test:python-succeeds/agrees/parent_after_child\endcsname{python-succeeds/agrees/parent_after_child}
\expandafter\def\csname conformance-test:python-succeeds/agrees/pat_as_narrowed\endcsname{python-succeeds/agrees/pat_as_narrowed}
\expandafter\def\csname conformance-test:python-succeeds/agrees/pat_bool_literal_number\endcsname{python-succeeds/agrees/pat_bool_literal_number}
\expandafter\def\csname conformance-test:python-succeeds/agrees/pat_constr_bool_fields\endcsname{python-succeeds/agrees/pat_constr_bool_fields}
\expandafter\def\csname conformance-test:python-succeeds/agrees/pat_constr_inherited_fields\endcsname{python-succeeds/agrees/pat_constr_inherited_fields}
\expandafter\def\csname conformance-test:python-succeeds/agrees/pat_constr_lower_class\endcsname{python-succeeds/agrees/pat_constr_lower_class}
\expandafter\def\csname conformance-test:python-succeeds/agrees/pat_constr_mixed\endcsname{python-succeeds/agrees/pat_constr_mixed}
\expandafter\def\csname conformance-test:python-succeeds/agrees/pat_constr_nested\endcsname{python-succeeds/agrees/pat_constr_nested}
\expandafter\def\csname conformance-test:python-succeeds/agrees/pat_constr_object\endcsname{python-succeeds/agrees/pat_constr_object}
\expandafter\def\csname conformance-test:python-succeeds/agrees/pat_constr_sub_after_super\endcsname{python-succeeds/agrees/pat_constr_sub_after_super}
\expandafter\def\csname conformance-test:python-succeeds/agrees/pat_constr_unrelated\endcsname{python-succeeds/agrees/pat_constr_unrelated}
\expandafter\def\csname conformance-test:python-succeeds/agrees/pat_dict_field\endcsname{python-succeeds/agrees/pat_dict_field}
\expandafter\def\csname conformance-test:python-succeeds/agrees/pat_dict_in_list\endcsname{python-succeeds/agrees/pat_dict_in_list}
\expandafter\def\csname conformance-test:python-succeeds/agrees/pat_dict_in_tuple\endcsname{python-succeeds/agrees/pat_dict_in_tuple}
\expandafter\def\csname conformance-test:python-succeeds/agrees/pat_tuple_component_narrowing\endcsname{python-succeeds/agrees/pat_tuple_component_narrowing}
\expandafter\def\csname conformance-test:python-succeeds/agrees/pat_tuple_optional_field\endcsname{python-succeeds/agrees/pat_tuple_optional_field}
\expandafter\def\csname conformance-test:python-succeeds/agrees/pattern_shadows_outer\endcsname{python-succeeds/agrees/pattern_shadows_outer}
\expandafter\def\csname conformance-test:python-succeeds/agrees/power\endcsname{python-succeeds/agrees/power}
\expandafter\def\csname conformance-test:python-succeeds/agrees/power_float_int_exponent\endcsname{python-succeeds/agrees/power_float_int_exponent}
\expandafter\def\csname conformance-test:python-succeeds/agrees/power_int_exponent\endcsname{python-succeeds/agrees/power_int_exponent}
\expandafter\def\csname conformance-test:python-succeeds/agrees/precedence\endcsname{python-succeeds/agrees/precedence}
\expandafter\def\csname conformance-test:python-succeeds/agrees/predefined_imports\endcsname{python-succeeds/agrees/predefined_imports}
\expandafter\def\csname conformance-test:python-succeeds/agrees/predefined_name\endcsname{python-succeeds/agrees/predefined_name}
\expandafter\def\csname conformance-test:python-succeeds/agrees/print_in_if\endcsname{python-succeeds/agrees/print_in_if}
\expandafter\def\csname conformance-test:python-succeeds/agrees/print_load_order\endcsname{python-succeeds/agrees/print_load_order}
\expandafter\def\csname conformance-test:python-succeeds/agrees/qualified_alias_annotation\endcsname{python-succeeds/agrees/qualified_alias_annotation}
\expandafter\def\csname conformance-test:python-succeeds/agrees/qualified_class_annotation\endcsname{python-succeeds/agrees/qualified_class_annotation}
\expandafter\def\csname conformance-test:python-succeeds/agrees/qualified_class_pattern\endcsname{python-succeeds/agrees/qualified_class_pattern}
\expandafter\def\csname conformance-test:python-succeeds/agrees/range_comprehension\endcsname{python-succeeds/agrees/range_comprehension}
\expandafter\def\csname conformance-test:python-succeeds/agrees/range_empty\endcsname{python-succeeds/agrees/range_empty}
\expandafter\def\csname conformance-test:python-succeeds/agrees/range_eq\endcsname{python-succeeds/agrees/range_eq}
\expandafter\def\csname conformance-test:python-succeeds/agrees/range_fields\endcsname{python-succeeds/agrees/range_fields}
\expandafter\def\csname conformance-test:python-succeeds/agrees/range_len\endcsname{python-succeeds/agrees/range_len}
\expandafter\def\csname conformance-test:python-succeeds/agrees/range_nested\endcsname{python-succeeds/agrees/range_nested}
\expandafter\def\csname conformance-test:python-succeeds/agrees/recursive_datatype\endcsname{python-succeeds/agrees/recursive_datatype}
\expandafter\def\csname conformance-test:python-succeeds/agrees/recursive_datatype_generic\endcsname{python-succeeds/agrees/recursive_datatype_generic}
\expandafter\def\csname conformance-test:python-succeeds/agrees/recursive_datatype_uninhabited\endcsname{python-succeeds/agrees/recursive_datatype_uninhabited}
\expandafter\def\csname conformance-test:python-succeeds/agrees/recursive_datatypes_mutual\endcsname{python-succeeds/agrees/recursive_datatypes_mutual}
\expandafter\def\csname conformance-test:python-succeeds/agrees/return_annotation\endcsname{python-succeeds/agrees/return_annotation}
\expandafter\def\csname conformance-test:python-succeeds/agrees/return_none_alias\endcsname{python-succeeds/agrees/return_none_alias}
\expandafter\def\csname conformance-test:python-succeeds/agrees/return_tuple_no_parentheses\endcsname{python-succeeds/agrees/return_tuple_no_parentheses}
\expandafter\def\csname conformance-test:python-succeeds/agrees/round_int\endcsname{python-succeeds/agrees/round_int}
\expandafter\def\csname conformance-test:python-succeeds/agrees/round_ties_to_even\endcsname{python-succeeds/agrees/round_ties_to_even}
\expandafter\def\csname conformance-test:python-succeeds/agrees/self_from_import\endcsname{python-succeeds/agrees/self_from_import}
\expandafter\def\csname conformance-test:python-succeeds/agrees/self_from_import_deep\endcsname{python-succeeds/agrees/self_from_import_deep}
\expandafter\def\csname conformance-test:python-succeeds/agrees/short_circuit\endcsname{python-succeeds/agrees/short_circuit}
\expandafter\def\csname conformance-test:python-succeeds/agrees/sibling_imports_sibling\endcsname{python-succeeds/agrees/sibling_imports_sibling}
\expandafter\def\csname conformance-test:python-succeeds/agrees/sibling_submodules\endcsname{python-succeeds/agrees/sibling_submodules}
\expandafter\def\csname conformance-test:python-succeeds/agrees/sibling_submodules_swapped\endcsname{python-succeeds/agrees/sibling_submodules_swapped}
\expandafter\def\csname conformance-test:python-succeeds/agrees/simple\endcsname{python-succeeds/agrees/simple}
\expandafter\def\csname conformance-test:python-succeeds/agrees/sized_annotation\endcsname{python-succeeds/agrees/sized_annotation}
\expandafter\def\csname conformance-test:python-succeeds/agrees/sized_kinds\endcsname{python-succeeds/agrees/sized_kinds}
\expandafter\def\csname conformance-test:python-succeeds/agrees/str_ops\endcsname{python-succeeds/agrees/str_ops}
\expandafter\def\csname conformance-test:python-succeeds/agrees/str_subscript\endcsname{python-succeeds/agrees/str_subscript}
\expandafter\def\csname conformance-test:python-succeeds/agrees/string_literal\endcsname{python-succeeds/agrees/string_literal}
\expandafter\def\csname conformance-test:python-succeeds/agrees/string_literal_outside_latin1\endcsname{python-succeeds/agrees/string_literal_outside_latin1}
\expandafter\def\csname conformance-test:python-succeeds/agrees/subclass_for_base\endcsname{python-succeeds/agrees/subclass_for_base}
\expandafter\def\csname conformance-test:python-succeeds/agrees/subscript_call\endcsname{python-succeeds/agrees/subscript_call}
\expandafter\def\csname conformance-test:python-succeeds/agrees/subscript_negative\endcsname{python-succeeds/agrees/subscript_negative}
\expandafter\def\csname conformance-test:python-succeeds/agrees/subscript_str_literal\endcsname{python-succeeds/agrees/subscript_str_literal}
\expandafter\def\csname conformance-test:python-succeeds/agrees/subscript_tuple_int\endcsname{python-succeeds/agrees/subscript_tuple_int}
\expandafter\def\csname conformance-test:python-succeeds/agrees/subscript_tuple_neg_literal\endcsname{python-succeeds/agrees/subscript_tuple_neg_literal}
\expandafter\def\csname conformance-test:python-succeeds/agrees/subscript_tuple_ok\endcsname{python-succeeds/agrees/subscript_tuple_ok}
\expandafter\def\csname conformance-test:python-succeeds/agrees/true_div\endcsname{python-succeeds/agrees/true_div}
\expandafter\def\csname conformance-test:python-succeeds/agrees/true_div_exact_quotient\endcsname{python-succeeds/agrees/true_div_exact_quotient}
\expandafter\def\csname conformance-test:python-succeeds/agrees/true_div_integral\endcsname{python-succeeds/agrees/true_div_integral}
\expandafter\def\csname conformance-test:python-succeeds/agrees/tuple_check_empty_list\endcsname{python-succeeds/agrees/tuple_check_empty_list}
\expandafter\def\csname conformance-test:python-succeeds/agrees/tuple_concat\endcsname{python-succeeds/agrees/tuple_concat}
\expandafter\def\csname conformance-test:python-succeeds/agrees/tuple_no_parentheses\endcsname{python-succeeds/agrees/tuple_no_parentheses}
\expandafter\def\csname conformance-test:python-succeeds/agrees/tuple_singleton_no_parentheses\endcsname{python-succeeds/agrees/tuple_singleton_no_parentheses}
\expandafter\def\csname conformance-test:python-succeeds/agrees/tuple_subtype\endcsname{python-succeeds/agrees/tuple_subtype}
\expandafter\def\csname conformance-test:python-succeeds/agrees/two_modules\endcsname{python-succeeds/agrees/two_modules}
\expandafter\def\csname conformance-test:python-succeeds/agrees/type_alias\endcsname{python-succeeds/agrees/type_alias}
\expandafter\def\csname conformance-test:python-succeeds/agrees/type_alias_field\endcsname{python-succeeds/agrees/type_alias_field}
\expandafter\def\csname conformance-test:python-succeeds/agrees/type_alias_generic\endcsname{python-succeeds/agrees/type_alias_generic}
\expandafter\def\csname conformance-test:python-succeeds/agrees/type_alias_generic_class\endcsname{python-succeeds/agrees/type_alias_generic_class}
\expandafter\def\csname conformance-test:python-succeeds/agrees/type_alias_names_later_alias\endcsname{python-succeeds/agrees/type_alias_names_later_alias}
\expandafter\def\csname conformance-test:python-succeeds/agrees/type_alias_names_later_class\endcsname{python-succeeds/agrees/type_alias_names_later_class}
\expandafter\def\csname conformance-test:python-succeeds/agrees/type_alias_nested_args\endcsname{python-succeeds/agrees/type_alias_nested_args}
\expandafter\def\csname conformance-test:python-succeeds/agrees/type_alias_of_alias\endcsname{python-succeeds/agrees/type_alias_of_alias}
\expandafter\def\csname conformance-test:python-succeeds/agrees/type_alias_optional\endcsname{python-succeeds/agrees/type_alias_optional}
\expandafter\def\csname conformance-test:python-succeeds/agrees/type_alias_two_params\endcsname{python-succeeds/agrees/type_alias_two_params}
\expandafter\def\csname conformance-test:python-succeeds/agrees/type_alias_union_match\endcsname{python-succeeds/agrees/type_alias_union_match}
\expandafter\def\csname conformance-test:python-succeeds/agrees/type_param_nested_fresh\endcsname{python-succeeds/agrees/type_param_nested_fresh}
\expandafter\def\csname conformance-test:python-succeeds/agrees/type_param_sibling\endcsname{python-succeeds/agrees/type_param_sibling}
\expandafter\def\csname conformance-test:python-succeeds/agrees/type_variable_below_object\endcsname{python-succeeds/agrees/type_variable_below_object}
\expandafter\def\csname conformance-test:python-succeeds/agrees/unary_ops\endcsname{python-succeeds/agrees/unary_ops}
\expandafter\def\csname conformance-test:python-succeeds/agrees/union_attr\endcsname{python-succeeds/agrees/union_attr}
\expandafter\def\csname conformance-test:python-succeeds/agrees/union_attr_join\endcsname{python-succeeds/agrees/union_attr_join}
\expandafter\def\csname conformance-test:python-succeeds/agrees/union_below_union\endcsname{python-succeeds/agrees/union_below_union}
\expandafter\def\csname conformance-test:python-succeeds/agrees/union_call\endcsname{python-succeeds/agrees/union_call}
\expandafter\def\csname conformance-test:python-succeeds/agrees/union_commutative\endcsname{python-succeeds/agrees/union_commutative}
\expandafter\def\csname conformance-test:python-succeeds/agrees/union_disjunct\endcsname{python-succeeds/agrees/union_disjunct}
\expandafter\def\csname conformance-test:python-succeeds/agrees/union_iter\endcsname{python-succeeds/agrees/union_iter}
\expandafter\def\csname conformance-test:python-succeeds/agrees/union_subscript\endcsname{python-succeeds/agrees/union_subscript}
\expandafter\def\csname conformance-test:python-succeeds/agrees/conditionals/branch_join\endcsname{python-succeeds/agrees/conditionals/branch_join}
\expandafter\def\csname conformance-test:python-succeeds/agrees/conditionals/branch_local\endcsname{python-succeeds/agrees/conditionals/branch_local}
\expandafter\def\csname conformance-test:python-succeeds/agrees/conditionals/early_return\endcsname{python-succeeds/agrees/conditionals/early_return}
\expandafter\def\csname conformance-test:python-succeeds/agrees/conditionals/elif_chain\endcsname{python-succeeds/agrees/conditionals/elif_chain}
\expandafter\def\csname conformance-test:python-succeeds/agrees/conditionals/elif_chain_assign\endcsname{python-succeeds/agrees/conditionals/elif_chain_assign}
\expandafter\def\csname conformance-test:python-succeeds/agrees/functions/assert_msg_stmt\endcsname{python-succeeds/agrees/functions/assert_msg_stmt}
\expandafter\def\csname conformance-test:python-succeeds/agrees/functions/assert_stmt\endcsname{python-succeeds/agrees/functions/assert_stmt}
\expandafter\def\csname conformance-test:python-succeeds/agrees/functions/expr_stmt\endcsname{python-succeeds/agrees/functions/expr_stmt}
\expandafter\def\csname conformance-test:python-succeeds/agrees/functions/mutual\endcsname{python-succeeds/agrees/functions/mutual}
\expandafter\def\csname conformance-test:python-succeeds/agrees/functions/nested_mutual_region\endcsname{python-succeeds/agrees/functions/nested_mutual_region}
\expandafter\def\csname conformance-test:python-succeeds/agrees/functions/self\endcsname{python-succeeds/agrees/functions/self}
\expandafter\def\csname conformance-test:python-succeeds/agrees/graalpy-bug/float_floor_div_mod_signs\endcsname{python-succeeds/agrees/graalpy-bug/float_floor_div_mod_signs}
\expandafter\def\csname conformance-test:python-succeeds/agrees/mypy-bug/match_bool_literal\endcsname{python-succeeds/agrees/mypy-bug/match_bool_literal}
\expandafter\def\csname conformance-test:python-succeeds/agrees/scopes/closure_capture\endcsname{python-succeeds/agrees/scopes/closure_capture}
\expandafter\def\csname conformance-test:python-succeeds/agrees/scopes/lambda_capture\endcsname{python-succeeds/agrees/scopes/lambda_capture}
\expandafter\def\csname conformance-test:python-succeeds/agrees/scopes/nested_def_local\endcsname{python-succeeds/agrees/scopes/nested_def_local}
\expandafter\def\csname conformance-test:python-succeeds/excluded-for-now/annotation_callable_ellipsis\endcsname{python-succeeds/excluded-for-now/annotation_callable_ellipsis}
\expandafter\def\csname conformance-test:python-succeeds/excluded-for-now/annotation_literal_two_values\endcsname{python-succeeds/excluded-for-now/annotation_literal_two_values}
\expandafter\def\csname conformance-test:python-succeeds/excluded-for-now/annotation_tuple_variadic\endcsname{python-succeeds/excluded-for-now/annotation_tuple_variadic}
\expandafter\def\csname conformance-test:python-succeeds/excluded-for-now/async_def\endcsname{python-succeeds/excluded-for-now/async_def}
\expandafter\def\csname conformance-test:python-succeeds/excluded-for-now/bitwise_and\endcsname{python-succeeds/excluded-for-now/bitwise_and}
\expandafter\def\csname conformance-test:python-succeeds/excluded-for-now/bitwise_not\endcsname{python-succeeds/excluded-for-now/bitwise_not}
\expandafter\def\csname conformance-test:python-succeeds/excluded-for-now/bitwise_xor\endcsname{python-succeeds/excluded-for-now/bitwise_xor}
\expandafter\def\csname conformance-test:python-succeeds/excluded-for-now/builtin_sum\endcsname{python-succeeds/excluded-for-now/builtin_sum}
\expandafter\def\csname conformance-test:python-succeeds/excluded-for-now/bytes_literal\endcsname{python-succeeds/excluded-for-now/bytes_literal}
\expandafter\def\csname conformance-test:python-succeeds/excluded-for-now/call_dict_unpacking\endcsname{python-succeeds/excluded-for-now/call_dict_unpacking}
\expandafter\def\csname conformance-test:python-succeeds/excluded-for-now/case_guard\endcsname{python-succeeds/excluded-for-now/case_guard}
\expandafter\def\csname conformance-test:python-succeeds/excluded-for-now/chained_compare\endcsname{python-succeeds/excluded-for-now/chained_compare}
\expandafter\def\csname conformance-test:python-succeeds/excluded-for-now/class_bad_decorator\endcsname{python-succeeds/excluded-for-now/class_bad_decorator}
\expandafter\def\csname conformance-test:python-succeeds/excluded-for-now/class_base_subscript\endcsname{python-succeeds/excluded-for-now/class_base_subscript}
\expandafter\def\csname conformance-test:python-succeeds/excluded-for-now/class_def\endcsname{python-succeeds/excluded-for-now/class_def}
\expandafter\def\csname conformance-test:python-succeeds/excluded-for-now/class_keyword_args\endcsname{python-succeeds/excluded-for-now/class_keyword_args}
\expandafter\def\csname conformance-test:python-succeeds/excluded-for-now/class_two_decorators\endcsname{python-succeeds/excluded-for-now/class_two_decorators}
\expandafter\def\csname conformance-test:python-succeeds/excluded-for-now/complex_literal\endcsname{python-succeeds/excluded-for-now/complex_literal}
\expandafter\def\csname conformance-test:python-succeeds/excluded-for-now/dataclass_call_decorator\endcsname{python-succeeds/excluded-for-now/dataclass_call_decorator}
\expandafter\def\csname conformance-test:python-succeeds/excluded-for-now/dataclass_field_default\endcsname{python-succeeds/excluded-for-now/dataclass_field_default}
\expandafter\def\csname conformance-test:python-succeeds/excluded-for-now/dataclass_method\endcsname{python-succeeds/excluded-for-now/dataclass_method}
\expandafter\def\csname conformance-test:python-succeeds/excluded-for-now/dataclass_two_bases\endcsname{python-succeeds/excluded-for-now/dataclass_two_bases}
\expandafter\def\csname conformance-test:python-succeeds/excluded-for-now/decorator\endcsname{python-succeeds/excluded-for-now/decorator}
\expandafter\def\csname conformance-test:python-succeeds/excluded-for-now/default_args\endcsname{python-succeeds/excluded-for-now/default_args}
\expandafter\def\csname conformance-test:python-succeeds/excluded-for-now/dict_unpacking\endcsname{python-succeeds/excluded-for-now/dict_unpacking}
\expandafter\def\csname conformance-test:python-succeeds/excluded-for-now/ellipsis_literal\endcsname{python-succeeds/excluded-for-now/ellipsis_literal}
\expandafter\def\csname conformance-test:python-succeeds/excluded-for-now/exit_no_args\endcsname{python-succeeds/excluded-for-now/exit_no_args}
\expandafter\def\csname conformance-test:python-succeeds/excluded-for-now/from_import_as\endcsname{python-succeeds/excluded-for-now/from_import_as}
\expandafter\def\csname conformance-test:python-succeeds/excluded-for-now/fstring\endcsname{python-succeeds/excluded-for-now/fstring}
\expandafter\def\csname conformance-test:python-succeeds/excluded-for-now/identity_none\endcsname{python-succeeds/excluded-for-now/identity_none}
\expandafter\def\csname conformance-test:python-succeeds/excluded-for-now/import_as\endcsname{python-succeeds/excluded-for-now/import_as}
\expandafter\def\csname conformance-test:python-succeeds/excluded-for-now/import_multi\endcsname{python-succeeds/excluded-for-now/import_multi}
\expandafter\def\csname conformance-test:python-succeeds/excluded-for-now/import_relative\endcsname{python-succeeds/excluded-for-now/import_relative}
\expandafter\def\csname conformance-test:python-succeeds/excluded-for-now/keyword_only_args\endcsname{python-succeeds/excluded-for-now/keyword_only_args}
\expandafter\def\csname conformance-test:python-succeeds/excluded-for-now/lambda_default_arg\endcsname{python-succeeds/excluded-for-now/lambda_default_arg}
\expandafter\def\csname conformance-test:python-succeeds/excluded-for-now/literal_bytes_annotation\endcsname{python-succeeds/excluded-for-now/literal_bytes_annotation}
\expandafter\def\csname conformance-test:python-succeeds/excluded-for-now/match_attr_value\endcsname{python-succeeds/excluded-for-now/match_attr_value}
\expandafter\def\csname conformance-test:python-succeeds/excluded-for-now/match_complex_value\endcsname{python-succeeds/excluded-for-now/match_complex_value}
\expandafter\def\csname conformance-test:python-succeeds/excluded-for-now/match_enum\endcsname{python-succeeds/excluded-for-now/match_enum}
\expandafter\def\csname conformance-test:python-succeeds/excluded-for-now/match_or\endcsname{python-succeeds/excluded-for-now/match_or}
\expandafter\def\csname conformance-test:python-succeeds/excluded-for-now/match_star\endcsname{python-succeeds/excluded-for-now/match_star}
\expandafter\def\csname conformance-test:python-succeeds/excluded-for-now/multiple_assign\endcsname{python-succeeds/excluded-for-now/multiple_assign}
\expandafter\def\csname conformance-test:python-succeeds/excluded-for-now/nested_class\endcsname{python-succeeds/excluded-for-now/nested_class}
\expandafter\def\csname conformance-test:python-succeeds/excluded-for-now/param_spec\endcsname{python-succeeds/excluded-for-now/param_spec}
\expandafter\def\csname conformance-test:python-succeeds/excluded-for-now/pat_dict_rest\endcsname{python-succeeds/excluded-for-now/pat_dict_rest}
\expandafter\def\csname conformance-test:python-succeeds/excluded-for-now/pat_head_int\endcsname{python-succeeds/excluded-for-now/pat_head_int}
\expandafter\def\csname conformance-test:python-succeeds/excluded-for-now/positional_only_args\endcsname{python-succeeds/excluded-for-now/positional_only_args}
\expandafter\def\csname conformance-test:python-succeeds/excluded-for-now/predefined_member_unknown\endcsname{python-succeeds/excluded-for-now/predefined_member_unknown}
\expandafter\def\csname conformance-test:python-succeeds/excluded-for-now/print_arity\endcsname{python-succeeds/excluded-for-now/print_arity}
\expandafter\def\csname conformance-test:python-succeeds/excluded-for-now/print_as_value\endcsname{python-succeeds/excluded-for-now/print_as_value}
\expandafter\def\csname conformance-test:python-succeeds/excluded-for-now/print_in_function\endcsname{python-succeeds/excluded-for-now/print_in_function}
\expandafter\def\csname conformance-test:python-succeeds/excluded-for-now/print_keyword_arg\endcsname{python-succeeds/excluded-for-now/print_keyword_arg}
\expandafter\def\csname conformance-test:python-succeeds/excluded-for-now/raise_stmt\endcsname{python-succeeds/excluded-for-now/raise_stmt}
\expandafter\def\csname conformance-test:python-succeeds/excluded-for-now/round_arity\endcsname{python-succeeds/excluded-for-now/round_arity}
\expandafter\def\csname conformance-test:python-succeeds/excluded-for-now/set_comp\endcsname{python-succeeds/excluded-for-now/set_comp}
\expandafter\def\csname conformance-test:python-succeeds/excluded-for-now/set_literal\endcsname{python-succeeds/excluded-for-now/set_literal}
\expandafter\def\csname conformance-test:python-succeeds/excluded-for-now/shift_left\endcsname{python-succeeds/excluded-for-now/shift_left}
\expandafter\def\csname conformance-test:python-succeeds/excluded-for-now/shift_right\endcsname{python-succeeds/excluded-for-now/shift_right}
\expandafter\def\csname conformance-test:python-succeeds/excluded-for-now/slicing\endcsname{python-succeeds/excluded-for-now/slicing}
\expandafter\def\csname conformance-test:python-succeeds/excluded-for-now/star_args\endcsname{python-succeeds/excluded-for-now/star_args}
\expandafter\def\csname conformance-test:python-succeeds/excluded-for-now/star_kwargs\endcsname{python-succeeds/excluded-for-now/star_kwargs}
\expandafter\def\csname conformance-test:python-succeeds/excluded-for-now/starred_list\endcsname{python-succeeds/excluded-for-now/starred_list}
\expandafter\def\csname conformance-test:python-succeeds/excluded-for-now/stdlib_module\endcsname{python-succeeds/excluded-for-now/stdlib_module}
\expandafter\def\csname conformance-test:python-succeeds/excluded-for-now/str_method\endcsname{python-succeeds/excluded-for-now/str_method}
\expandafter\def\csname conformance-test:python-succeeds/excluded-for-now/try_except\endcsname{python-succeeds/excluded-for-now/try_except}
\expandafter\def\csname conformance-test:python-succeeds/excluded-for-now/try_except_star\endcsname{python-succeeds/excluded-for-now/try_except_star}
\expandafter\def\csname conformance-test:python-succeeds/excluded-for-now/type_alias_local\endcsname{python-succeeds/excluded-for-now/type_alias_local}
\expandafter\def\csname conformance-test:python-succeeds/excluded-for-now/type_param_bound\endcsname{python-succeeds/excluded-for-now/type_param_bound}
\expandafter\def\csname conformance-test:python-succeeds/excluded-for-now/type_param_constraints\endcsname{python-succeeds/excluded-for-now/type_param_constraints}
\expandafter\def\csname conformance-test:python-succeeds/excluded-for-now/type_var_tuple\endcsname{python-succeeds/excluded-for-now/type_var_tuple}
\expandafter\def\csname conformance-test:python-succeeds/excluded-for-now/unpacking_assign\endcsname{python-succeeds/excluded-for-now/unpacking_assign}
\expandafter\def\csname conformance-test:python-succeeds/excluded-for-now/unpacking_comp\endcsname{python-succeeds/excluded-for-now/unpacking_comp}
\expandafter\def\csname conformance-test:python-succeeds/excluded-for-now/unsupported_annotation\endcsname{python-succeeds/excluded-for-now/unsupported_annotation}
\expandafter\def\csname conformance-test:python-succeeds/excluded-for-now/with_stmt\endcsname{python-succeeds/excluded-for-now/with_stmt}
\expandafter\def\csname conformance-test:python-succeeds/parser-rejects/annotated_attribute_assign\endcsname{python-succeeds/parser-rejects/annotated_attribute_assign}
\expandafter\def\csname conformance-test:python-succeeds/parser-rejects/annotation_dict_int_key\endcsname{python-succeeds/parser-rejects/annotation_dict_int_key}
\expandafter\def\csname conformance-test:python-succeeds/parser-rejects/annotation_list_two_args\endcsname{python-succeeds/parser-rejects/annotation_list_two_args}
\expandafter\def\csname conformance-test:python-succeeds/parser-rejects/attribute_assign\endcsname{python-succeeds/parser-rejects/attribute_assign}
\expandafter\def\csname conformance-test:python-succeeds/parser-rejects/augmented_assign\endcsname{python-succeeds/parser-rejects/augmented_assign}
\expandafter\def\csname conformance-test:python-succeeds/parser-rejects/delete\endcsname{python-succeeds/parser-rejects/delete}
\expandafter\def\csname conformance-test:python-succeeds/parser-rejects/field_target_not_name\endcsname{python-succeeds/parser-rejects/field_target_not_name}
\expandafter\def\csname conformance-test:python-succeeds/parser-rejects/for_loop\endcsname{python-succeeds/parser-rejects/for_loop}
\expandafter\def\csname conformance-test:python-succeeds/parser-rejects/generator_expr\endcsname{python-succeeds/parser-rejects/generator_expr}
\expandafter\def\csname conformance-test:python-succeeds/parser-rejects/global_stmt\endcsname{python-succeeds/parser-rejects/global_stmt}
\expandafter\def\csname conformance-test:python-succeeds/parser-rejects/identity\endcsname{python-succeeds/parser-rejects/identity}
\expandafter\def\csname conformance-test:python-succeeds/parser-rejects/import_in_def\endcsname{python-succeeds/parser-rejects/import_in_def}
\expandafter\def\csname conformance-test:python-succeeds/parser-rejects/import_star\endcsname{python-succeeds/parser-rejects/import_star}
\expandafter\def\csname conformance-test:python-succeeds/parser-rejects/item_assign\endcsname{python-succeeds/parser-rejects/item_assign}
\expandafter\def\csname conformance-test:python-succeeds/parser-rejects/literal_float_annotation\endcsname{python-succeeds/parser-rejects/literal_float_annotation}
\expandafter\def\csname conformance-test:python-succeeds/parser-rejects/missing_param_annotation\endcsname{python-succeeds/parser-rejects/missing_param_annotation}
\expandafter\def\csname conformance-test:python-succeeds/parser-rejects/missing_return_annotation\endcsname{python-succeeds/parser-rejects/missing_return_annotation}
\expandafter\def\csname conformance-test:python-succeeds/parser-rejects/nonlocal_stmt\endcsname{python-succeeds/parser-rejects/nonlocal_stmt}
\expandafter\def\csname conformance-test:python-succeeds/parser-rejects/pat_dict_int_key\endcsname{python-succeeds/parser-rejects/pat_dict_int_key}
\expandafter\def\csname conformance-test:python-succeeds/parser-rejects/soft_keyword_case\endcsname{python-succeeds/parser-rejects/soft_keyword_case}
\expandafter\def\csname conformance-test:python-succeeds/parser-rejects/soft_keyword_match\endcsname{python-succeeds/parser-rejects/soft_keyword_match}
\expandafter\def\csname conformance-test:python-succeeds/parser-rejects/soft_keyword_type\endcsname{python-succeeds/parser-rejects/soft_keyword_type}
\expandafter\def\csname conformance-test:python-succeeds/parser-rejects/stmt_before_import\endcsname{python-succeeds/parser-rejects/stmt_before_import}
\expandafter\def\csname conformance-test:python-succeeds/parser-rejects/underscore_generator\endcsname{python-succeeds/parser-rejects/underscore_generator}
\expandafter\def\csname conformance-test:python-succeeds/parser-rejects/underscore_variable\endcsname{python-succeeds/parser-rejects/underscore_variable}
\expandafter\def\csname conformance-test:python-succeeds/parser-rejects/walrus\endcsname{python-succeeds/parser-rejects/walrus}
\expandafter\def\csname conformance-test:python-succeeds/parser-rejects/while_in_unused_module\endcsname{python-succeeds/parser-rejects/while_in_unused_module}
\expandafter\def\csname conformance-test:python-succeeds/parser-rejects/while_loop\endcsname{python-succeeds/parser-rejects/while_loop}
\expandafter\def\csname conformance-test:python-succeeds/parser-rejects/yield_expr\endcsname{python-succeeds/parser-rejects/yield_expr}
\expandafter\def\csname conformance-test:python-succeeds/typing-rejects/alias_later_class_arity\endcsname{python-succeeds/typing-rejects/alias_later_class_arity}
\expandafter\def\csname conformance-test:python-succeeds/typing-rejects/and_non_bool\endcsname{python-succeeds/typing-rejects/and_non_bool}
\expandafter\def\csname conformance-test:python-succeeds/typing-rejects/and_right_non_bool\endcsname{python-succeeds/typing-rejects/and_right_non_bool}
\expandafter\def\csname conformance-test:python-succeeds/typing-rejects/annotation_bare_generic\endcsname{python-succeeds/typing-rejects/annotation_bare_generic}
\expandafter\def\csname conformance-test:python-succeeds/typing-rejects/any_not_defined\endcsname{python-succeeds/typing-rejects/any_not_defined}
\expandafter\def\csname conformance-test:python-succeeds/typing-rejects/assert_false_unreachable\endcsname{python-succeeds/typing-rejects/assert_false_unreachable}
\expandafter\def\csname conformance-test:python-succeeds/typing-rejects/assert_literal_false_type\endcsname{python-succeeds/typing-rejects/assert_literal_false_type}
\expandafter\def\csname conformance-test:python-succeeds/typing-rejects/assert_literal_false_type_mismatch\endcsname{python-succeeds/typing-rejects/assert_literal_false_type_mismatch}
\expandafter\def\csname conformance-test:python-succeeds/typing-rejects/assert_literal_false_type_other_path\endcsname{python-succeeds/typing-rejects/assert_literal_false_type_other_path}
\expandafter\def\csname conformance-test:python-succeeds/typing-rejects/assert_msg_type\endcsname{python-succeeds/typing-rejects/assert_msg_type}
\expandafter\def\csname conformance-test:python-succeeds/typing-rejects/assert_truthy\endcsname{python-succeeds/typing-rejects/assert_truthy}
\expandafter\def\csname conformance-test:python-succeeds/typing-rejects/assign_before_declaration\endcsname{python-succeeds/typing-rejects/assign_before_declaration}
\expandafter\def\csname conformance-test:python-succeeds/typing-rejects/assign_type_mismatch\endcsname{python-succeeds/typing-rejects/assign_type_mismatch}
\expandafter\def\csname conformance-test:python-succeeds/typing-rejects/assign_undeclared\endcsname{python-succeeds/typing-rejects/assign_undeclared}
\expandafter\def\csname conformance-test:python-succeeds/typing-rejects/attr_builtin_method\endcsname{python-succeeds/typing-rejects/attr_builtin_method}
\expandafter\def\csname conformance-test:python-succeeds/typing-rejects/attr_type_mismatch\endcsname{python-succeeds/typing-rejects/attr_type_mismatch}
\expandafter\def\csname conformance-test:python-succeeds/typing-rejects/bare_list_annotation\endcsname{python-succeeds/typing-rejects/bare_list_annotation}
\expandafter\def\csname conformance-test:python-succeeds/typing-rejects/bare_return_optional\endcsname{python-succeeds/typing-rejects/bare_return_optional}
\expandafter\def\csname conformance-test:python-succeeds/typing-rejects/bare_return_type\endcsname{python-succeeds/typing-rejects/bare_return_type}
\expandafter\def\csname conformance-test:python-succeeds/typing-rejects/binop_bool_int\endcsname{python-succeeds/typing-rejects/binop_bool_int}
\expandafter\def\csname conformance-test:python-succeeds/typing-rejects/binop_union_operand\endcsname{python-succeeds/typing-rejects/binop_union_operand}
\expandafter\def\csname conformance-test:python-succeeds/typing-rejects/bitwise_or\endcsname{python-succeeds/typing-rejects/bitwise_or}
\expandafter\def\csname conformance-test:python-succeeds/typing-rejects/bool_not_int\endcsname{python-succeeds/typing-rejects/bool_not_int}
\expandafter\def\csname conformance-test:python-succeeds/typing-rejects/branch_declared_use\endcsname{python-succeeds/typing-rejects/branch_declared_use}
\expandafter\def\csname conformance-test:python-succeeds/typing-rejects/builtin_getattr\endcsname{python-succeeds/typing-rejects/builtin_getattr}
\expandafter\def\csname conformance-test:python-succeeds/typing-rejects/builtin_id\endcsname{python-succeeds/typing-rejects/builtin_id}
\expandafter\def\csname conformance-test:python-succeeds/typing-rejects/builtin_iter\endcsname{python-succeeds/typing-rejects/builtin_iter}
\expandafter\def\csname conformance-test:python-succeeds/typing-rejects/builtin_use_before_declaration\endcsname{python-succeeds/typing-rejects/builtin_use_before_declaration}
\expandafter\def\csname conformance-test:python-succeeds/typing-rejects/call_arg_type\endcsname{python-succeeds/typing-rejects/call_arg_type}
\expandafter\def\csname conformance-test:python-succeeds/typing-rejects/call_keyword_only\endcsname{python-succeeds/typing-rejects/call_keyword_only}
\expandafter\def\csname conformance-test:python-succeeds/typing-rejects/call_stmt_arg_type\endcsname{python-succeeds/typing-rejects/call_stmt_arg_type}
\expandafter\def\csname conformance-test:python-succeeds/typing-rejects/callable_arity\endcsname{python-succeeds/typing-rejects/callable_arity}
\expandafter\def\csname conformance-test:python-succeeds/typing-rejects/callable_as_value\endcsname{python-succeeds/typing-rejects/callable_as_value}
\expandafter\def\csname conformance-test:python-succeeds/typing-rejects/callable_param_narrower\endcsname{python-succeeds/typing-rejects/callable_param_narrower}
\expandafter\def\csname conformance-test:python-succeeds/typing-rejects/callable_result_wider\endcsname{python-succeeds/typing-rejects/callable_result_wider}
\expandafter\def\csname conformance-test:python-succeeds/typing-rejects/class_as_value\endcsname{python-succeeds/typing-rejects/class_as_value}
\expandafter\def\csname conformance-test:python-succeeds/typing-rejects/class_base_not_class\endcsname{python-succeeds/typing-rejects/class_base_not_class}
\expandafter\def\csname conformance-test:python-succeeds/typing-rejects/class_extend_bare_generic\endcsname{python-succeeds/typing-rejects/class_extend_bare_generic}
\expandafter\def\csname conformance-test:python-succeeds/typing-rejects/class_name_assigned\endcsname{python-succeeds/typing-rejects/class_name_assigned}
\expandafter\def\csname conformance-test:python-succeeds/typing-rejects/class_name_rebound\endcsname{python-succeeds/typing-rejects/class_name_rebound}
\expandafter\def\csname conformance-test:python-succeeds/typing-rejects/class_rebound_pattern\endcsname{python-succeeds/typing-rejects/class_rebound_pattern}
\expandafter\def\csname conformance-test:python-succeeds/typing-rejects/class_shadows_variable\endcsname{python-succeeds/typing-rejects/class_shadows_variable}
\expandafter\def\csname conformance-test:python-succeeds/typing-rejects/closure_unassigned\endcsname{python-succeeds/typing-rejects/closure_unassigned}
\expandafter\def\csname conformance-test:python-succeeds/typing-rejects/comp_guard_bool\endcsname{python-succeeds/typing-rejects/comp_guard_bool}
\expandafter\def\csname conformance-test:python-succeeds/typing-rejects/comprehension_capture\endcsname{python-succeeds/typing-rejects/comprehension_capture}
\expandafter\def\csname conformance-test:python-succeeds/typing-rejects/comprehension_capture_guard\endcsname{python-succeeds/typing-rejects/comprehension_capture_guard}
\expandafter\def\csname conformance-test:python-succeeds/typing-rejects/comprehension_capture_nested\endcsname{python-succeeds/typing-rejects/comprehension_capture_nested}
\expandafter\def\csname conformance-test:python-succeeds/typing-rejects/comprehension_capture_qualifier\endcsname{python-succeeds/typing-rejects/comprehension_capture_qualifier}
\expandafter\def\csname conformance-test:python-succeeds/typing-rejects/cond_check_branch\endcsname{python-succeeds/typing-rejects/cond_check_branch}
\expandafter\def\csname conformance-test:python-succeeds/typing-rejects/cond_join_missing_field\endcsname{python-succeeds/typing-rejects/cond_join_missing_field}
\expandafter\def\csname conformance-test:python-succeeds/typing-rejects/cond_non_bool\endcsname{python-succeeds/typing-rejects/cond_non_bool}
\expandafter\def\csname conformance-test:python-succeeds/typing-rejects/cond_partial_def\endcsname{python-succeeds/typing-rejects/cond_partial_def}
\expandafter\def\csname conformance-test:python-succeeds/typing-rejects/constr_field_type\endcsname{python-succeeds/typing-rejects/constr_field_type}
\expandafter\def\csname conformance-test:python-succeeds/typing-rejects/constr_type_arg_not_type\endcsname{python-succeeds/typing-rejects/constr_type_arg_not_type}
\expandafter\def\csname conformance-test:python-succeeds/typing-rejects/contained_module_import\endcsname{python-succeeds/typing-rejects/contained_module_import}
\expandafter\def\csname conformance-test:python-succeeds/typing-rejects/dataclass_dup_class\endcsname{python-succeeds/typing-rejects/dataclass_dup_class}
\expandafter\def\csname conformance-test:python-succeeds/typing-rejects/dataclass_dup_field\endcsname{python-succeeds/typing-rejects/dataclass_dup_field}
\expandafter\def\csname conformance-test:python-succeeds/typing-rejects/dataclass_inherited_field_clash\endcsname{python-succeeds/typing-rejects/dataclass_inherited_field_clash}
\expandafter\def\csname conformance-test:python-succeeds/typing-rejects/declare_twice\endcsname{python-succeeds/typing-rejects/declare_twice}
\expandafter\def\csname conformance-test:python-succeeds/typing-rejects/declared_in_branch_use\endcsname{python-succeeds/typing-rejects/declared_in_branch_use}
\expandafter\def\csname conformance-test:python-succeeds/typing-rejects/def_then_var_same_name\endcsname{python-succeeds/typing-rejects/def_then_var_same_name}
\expandafter\def\csname conformance-test:python-succeeds/typing-rejects/dict_check_value\endcsname{python-succeeds/typing-rejects/dict_check_value}
\expandafter\def\csname conformance-test:python-succeeds/typing-rejects/dict_comp_capture\endcsname{python-succeeds/typing-rejects/dict_comp_capture}
\expandafter\def\csname conformance-test:python-succeeds/typing-rejects/dict_comp_check_int_keys\endcsname{python-succeeds/typing-rejects/dict_comp_check_int_keys}
\expandafter\def\csname conformance-test:python-succeeds/typing-rejects/dict_comp_int_keys\endcsname{python-succeeds/typing-rejects/dict_comp_int_keys}
\expandafter\def\csname conformance-test:python-succeeds/typing-rejects/dict_comp_synth_capture\endcsname{python-succeeds/typing-rejects/dict_comp_synth_capture}
\expandafter\def\csname conformance-test:python-succeeds/typing-rejects/dict_comp_value_type\endcsname{python-succeeds/typing-rejects/dict_comp_value_type}
\expandafter\def\csname conformance-test:python-succeeds/typing-rejects/dict_int_keys\endcsname{python-succeeds/typing-rejects/dict_int_keys}
\expandafter\def\csname conformance-test:python-succeeds/typing-rejects/dict_invariant\endcsname{python-succeeds/typing-rejects/dict_invariant}
\expandafter\def\csname conformance-test:python-succeeds/typing-rejects/dict_str_shadowed\endcsname{python-succeeds/typing-rejects/dict_str_shadowed}
\expandafter\def\csname conformance-test:python-succeeds/typing-rejects/dict_synth_elem_check_fails\endcsname{python-succeeds/typing-rejects/dict_synth_elem_check_fails}
\expandafter\def\csname conformance-test:python-succeeds/typing-rejects/dict_synth_int_key\endcsname{python-succeeds/typing-rejects/dict_synth_int_key}
\expandafter\def\csname conformance-test:python-succeeds/typing-rejects/duplicate_def_in_region\endcsname{python-succeeds/typing-rejects/duplicate_def_in_region}
\expandafter\def\csname conformance-test:python-succeeds/typing-rejects/duplicate_member\endcsname{python-succeeds/typing-rejects/duplicate_member}
\expandafter\def\csname conformance-test:python-succeeds/typing-rejects/duplicate_member_import\endcsname{python-succeeds/typing-rejects/duplicate_member_import}
\expandafter\def\csname conformance-test:python-succeeds/typing-rejects/duplicate_member_plain_import\endcsname{python-succeeds/typing-rejects/duplicate_member_plain_import}
\expandafter\def\csname conformance-test:python-succeeds/typing-rejects/elif_cond_non_bool\endcsname{python-succeeds/typing-rejects/elif_cond_non_bool}
\expandafter\def\csname conformance-test:python-succeeds/typing-rejects/elif_no_else\endcsname{python-succeeds/typing-rejects/elif_no_else}
\expandafter\def\csname conformance-test:python-succeeds/typing-rejects/empty_dict_synth\endcsname{python-succeeds/typing-rejects/empty_dict_synth}
\expandafter\def\csname conformance-test:python-succeeds/typing-rejects/empty_list_synth\endcsname{python-succeeds/typing-rejects/empty_list_synth}
\expandafter\def\csname conformance-test:python-succeeds/typing-rejects/eq_bool_int\endcsname{python-succeeds/typing-rejects/eq_bool_int}
\expandafter\def\csname conformance-test:python-succeeds/typing-rejects/eq_class_callable_field\endcsname{python-succeeds/typing-rejects/eq_class_callable_field}
\expandafter\def\csname conformance-test:python-succeeds/typing-rejects/eq_function\endcsname{python-succeeds/typing-rejects/eq_function}
\expandafter\def\csname conformance-test:python-succeeds/typing-rejects/eq_generic_class_callable_argument\endcsname{python-succeeds/typing-rejects/eq_generic_class_callable_argument}
\expandafter\def\csname conformance-test:python-succeeds/typing-rejects/eq_generic_field_callable_argument\endcsname{python-succeeds/typing-rejects/eq_generic_field_callable_argument}
\expandafter\def\csname conformance-test:python-succeeds/typing-rejects/eq_list_tuple\endcsname{python-succeeds/typing-rejects/eq_list_tuple}
\expandafter\def\csname conformance-test:python-succeeds/typing-rejects/eq_short_circuit\endcsname{python-succeeds/typing-rejects/eq_short_circuit}
\expandafter\def\csname conformance-test:python-succeeds/typing-rejects/eq_type_variable\endcsname{python-succeeds/typing-rejects/eq_type_variable}
\expandafter\def\csname conformance-test:python-succeeds/typing-rejects/eq_unrelated_classes\endcsname{python-succeeds/typing-rejects/eq_unrelated_classes}
\expandafter\def\csname conformance-test:python-succeeds/typing-rejects/eq_unrelated_types\endcsname{python-succeeds/typing-rejects/eq_unrelated_types}
\expandafter\def\csname conformance-test:python-succeeds/typing-rejects/exit_bool\endcsname{python-succeeds/typing-rejects/exit_bool}
\expandafter\def\csname conformance-test:python-succeeds/typing-rejects/exit_none\endcsname{python-succeeds/typing-rejects/exit_none}
\expandafter\def\csname conformance-test:python-succeeds/typing-rejects/exit_str\endcsname{python-succeeds/typing-rejects/exit_str}
\expandafter\def\csname conformance-test:python-succeeds/typing-rejects/float_not_int\endcsname{python-succeeds/typing-rejects/float_not_int}
\expandafter\def\csname conformance-test:python-succeeds/typing-rejects/forward_alias_in_def\endcsname{python-succeeds/typing-rejects/forward_alias_in_def}
\expandafter\def\csname conformance-test:python-succeeds/typing-rejects/forward_class_in_def\endcsname{python-succeeds/typing-rejects/forward_class_in_def}
\expandafter\def\csname conformance-test:python-succeeds/typing-rejects/forward_var_in_def\endcsname{python-succeeds/typing-rejects/forward_var_in_def}
\expandafter\def\csname conformance-test:python-succeeds/typing-rejects/from_import_own_submodule\endcsname{python-succeeds/typing-rejects/from_import_own_submodule}
\expandafter\def\csname conformance-test:python-succeeds/typing-rejects/from_import_repeated\endcsname{python-succeeds/typing-rejects/from_import_repeated}
\expandafter\def\csname conformance-test:python-succeeds/typing-rejects/from_import_same_name_twice\endcsname{python-succeeds/typing-rejects/from_import_same_name_twice}
\expandafter\def\csname conformance-test:python-succeeds/typing-rejects/from_import_then_import_same_name\endcsname{python-succeeds/typing-rejects/from_import_then_import_same_name}
\expandafter\def\csname conformance-test:python-succeeds/typing-rejects/generic_annotation_not_subtype\endcsname{python-succeeds/typing-rejects/generic_annotation_not_subtype}
\expandafter\def\csname conformance-test:python-succeeds/typing-rejects/generic_args_invariant\endcsname{python-succeeds/typing-rejects/generic_args_invariant}
\expandafter\def\csname conformance-test:python-succeeds/typing-rejects/generic_as_value\endcsname{python-succeeds/typing-rejects/generic_as_value}
\expandafter\def\csname conformance-test:python-succeeds/typing-rejects/generic_attribute_of_subclass\endcsname{python-succeeds/typing-rejects/generic_attribute_of_subclass}
\expandafter\def\csname conformance-test:python-succeeds/typing-rejects/generic_call_argument_unknown_field\endcsname{python-succeeds/typing-rejects/generic_call_argument_unknown_field}
\expandafter\def\csname conformance-test:python-succeeds/typing-rejects/generic_chain_upcast_mismatch\endcsname{python-succeeds/typing-rejects/generic_chain_upcast_mismatch}
\expandafter\def\csname conformance-test:python-succeeds/typing-rejects/generic_constr_no_type_argument\endcsname{python-succeeds/typing-rejects/generic_constr_no_type_argument}
\expandafter\def\csname conformance-test:python-succeeds/typing-rejects/generic_constr_type_mismatch\endcsname{python-succeeds/typing-rejects/generic_constr_type_mismatch}
\expandafter\def\csname conformance-test:python-succeeds/typing-rejects/generic_def_after_branch\endcsname{python-succeeds/typing-rejects/generic_def_after_branch}
\expandafter\def\csname conformance-test:python-succeeds/typing-rejects/generic_invariant_arg_mismatch\endcsname{python-succeeds/typing-rejects/generic_invariant_arg_mismatch}
\expandafter\def\csname conformance-test:python-succeeds/typing-rejects/generic_join_field_of_subclass\endcsname{python-succeeds/typing-rejects/generic_join_field_of_subclass}
\expandafter\def\csname conformance-test:python-succeeds/typing-rejects/generic_name_synthesised\endcsname{python-succeeds/typing-rejects/generic_name_synthesised}
\expandafter\def\csname conformance-test:python-succeeds/typing-rejects/generic_no_type_argument\endcsname{python-succeeds/typing-rejects/generic_no_type_argument}
\expandafter\def\csname conformance-test:python-succeeds/typing-rejects/generic_none_result\endcsname{python-succeeds/typing-rejects/generic_none_result}
\expandafter\def\csname conformance-test:python-succeeds/typing-rejects/generic_param_superclass_arg\endcsname{python-succeeds/typing-rejects/generic_param_superclass_arg}
\expandafter\def\csname conformance-test:python-succeeds/typing-rejects/generic_result_mismatch\endcsname{python-succeeds/typing-rejects/generic_result_mismatch}
\expandafter\def\csname conformance-test:python-succeeds/typing-rejects/generic_var_scheme_mismatch\endcsname{python-succeeds/typing-rejects/generic_var_scheme_mismatch}
\expandafter\def\csname conformance-test:python-succeeds/typing-rejects/grandparent_field_clash\endcsname{python-succeeds/typing-rejects/grandparent_field_clash}
\expandafter\def\csname conformance-test:python-succeeds/typing-rejects/if_else_nonbool\endcsname{python-succeeds/typing-rejects/if_else_nonbool}
\expandafter\def\csname conformance-test:python-succeeds/typing-rejects/if_exp_synth_branch_checked\endcsname{python-succeeds/typing-rejects/if_exp_synth_branch_checked}
\expandafter\def\csname conformance-test:python-succeeds/typing-rejects/if_exp_synth_no_branch\endcsname{python-succeeds/typing-rejects/if_exp_synth_no_branch}
\expandafter\def\csname conformance-test:python-succeeds/typing-rejects/if_exp_synth_test_bool\endcsname{python-succeeds/typing-rejects/if_exp_synth_test_bool}
\expandafter\def\csname conformance-test:python-succeeds/typing-rejects/if_nonbool\endcsname{python-succeeds/typing-rejects/if_nonbool}
\expandafter\def\csname conformance-test:python-succeeds/typing-rejects/import_absolute_shadow\endcsname{python-succeeds/typing-rejects/import_absolute_shadow}
\expandafter\def\csname conformance-test:python-succeeds/typing-rejects/import_bound_by_pattern\endcsname{python-succeeds/typing-rejects/import_bound_by_pattern}
\expandafter\def\csname conformance-test:python-succeeds/typing-rejects/import_redeclared\endcsname{python-succeeds/typing-rejects/import_redeclared}
\expandafter\def\csname conformance-test:python-succeeds/typing-rejects/import_then_from_import_same_name\endcsname{python-succeeds/typing-rejects/import_then_from_import_same_name}
\expandafter\def\csname conformance-test:python-succeeds/typing-rejects/import_unassigned\endcsname{python-succeeds/typing-rejects/import_unassigned}
\expandafter\def\csname conformance-test:python-succeeds/typing-rejects/imported_module_rejected\endcsname{python-succeeds/typing-rejects/imported_module_rejected}
\expandafter\def\csname conformance-test:python-succeeds/typing-rejects/int_plus_float_not_int\endcsname{python-succeeds/typing-rejects/int_plus_float_not_int}
\expandafter\def\csname conformance-test:python-succeeds/typing-rejects/lambda_applied_arg_lambda\endcsname{python-succeeds/typing-rejects/lambda_applied_arg_lambda}
\expandafter\def\csname conformance-test:python-succeeds/typing-rejects/lambda_applied_keyword\endcsname{python-succeeds/typing-rejects/lambda_applied_keyword}
\expandafter\def\csname conformance-test:python-succeeds/typing-rejects/lambda_applied_result\endcsname{python-succeeds/typing-rejects/lambda_applied_result}
\expandafter\def\csname conformance-test:python-succeeds/typing-rejects/lambda_arity\endcsname{python-succeeds/typing-rejects/lambda_arity}
\expandafter\def\csname conformance-test:python-succeeds/typing-rejects/lambda_not_callable\endcsname{python-succeeds/typing-rejects/lambda_not_callable}
\expandafter\def\csname conformance-test:python-succeeds/typing-rejects/lambda_result_type\endcsname{python-succeeds/typing-rejects/lambda_result_type}
\expandafter\def\csname conformance-test:python-succeeds/typing-rejects/lambda_stmt\endcsname{python-succeeds/typing-rejects/lambda_stmt}
\expandafter\def\csname conformance-test:python-succeeds/typing-rejects/list_check_elem\endcsname{python-succeeds/typing-rejects/list_check_elem}
\expandafter\def\csname conformance-test:python-succeeds/typing-rejects/list_comp_elem_type\endcsname{python-succeeds/typing-rejects/list_comp_elem_type}
\expandafter\def\csname conformance-test:python-succeeds/typing-rejects/list_comp_synth_capture\endcsname{python-succeeds/typing-rejects/list_comp_synth_capture}
\expandafter\def\csname conformance-test:python-succeeds/typing-rejects/list_comp_synth_no_body_type\endcsname{python-succeeds/typing-rejects/list_comp_synth_no_body_type}
\expandafter\def\csname conformance-test:python-succeeds/typing-rejects/list_invariant\endcsname{python-succeeds/typing-rejects/list_invariant}
\expandafter\def\csname conformance-test:python-succeeds/typing-rejects/list_no_synthesised_element\endcsname{python-succeeds/typing-rejects/list_no_synthesised_element}
\expandafter\def\csname conformance-test:python-succeeds/typing-rejects/list_synth_elem_check_fails\endcsname{python-succeeds/typing-rejects/list_synth_elem_check_fails}
\expandafter\def\csname conformance-test:python-succeeds/typing-rejects/literal_mismatch\endcsname{python-succeeds/typing-rejects/literal_mismatch}
\expandafter\def\csname conformance-test:python-succeeds/typing-rejects/match_as_literal_bind\endcsname{python-succeeds/typing-rejects/match_as_literal_bind}
\expandafter\def\csname conformance-test:python-succeeds/typing-rejects/match_bool_catch_all\endcsname{python-succeeds/typing-rejects/match_bool_catch_all}
\expandafter\def\csname conformance-test:python-succeeds/typing-rejects/match_dead_catch_all\endcsname{python-succeeds/typing-rejects/match_dead_catch_all}
\expandafter\def\csname conformance-test:python-succeeds/typing-rejects/match_dict_empty_catch_all\endcsname{python-succeeds/typing-rejects/match_dict_empty_catch_all}
\expandafter\def\csname conformance-test:python-succeeds/typing-rejects/match_dict_pat_on_union\endcsname{python-succeeds/typing-rejects/match_dict_pat_on_union}
\expandafter\def\csname conformance-test:python-succeeds/typing-rejects/match_dup_list\endcsname{python-succeeds/typing-rejects/match_dup_list}
\expandafter\def\csname conformance-test:python-succeeds/typing-rejects/match_dup_literal\endcsname{python-succeeds/typing-rejects/match_dup_literal}
\expandafter\def\csname conformance-test:python-succeeds/typing-rejects/match_empty_residual_def\endcsname{python-succeeds/typing-rejects/match_empty_residual_def}
\expandafter\def\csname conformance-test:python-succeeds/typing-rejects/match_float_literal_at_int\endcsname{python-succeeds/typing-rejects/match_float_literal_at_int}
\expandafter\def\csname conformance-test:python-succeeds/typing-rejects/match_float_literal_repeated\endcsname{python-succeeds/typing-rejects/match_float_literal_repeated}
\expandafter\def\csname conformance-test:python-succeeds/typing-rejects/match_float_literal_scrutinee\endcsname{python-succeeds/typing-rejects/match_float_literal_scrutinee}
\expandafter\def\csname conformance-test:python-succeeds/typing-rejects/match_int_literal_open\endcsname{python-succeeds/typing-rejects/match_int_literal_open}
\expandafter\def\csname conformance-test:python-succeeds/typing-rejects/match_list_lengths\endcsname{python-succeeds/typing-rejects/match_list_lengths}
\expandafter\def\csname conformance-test:python-succeeds/typing-rejects/match_list_pat_on_int\endcsname{python-succeeds/typing-rejects/match_list_pat_on_int}
\expandafter\def\csname conformance-test:python-succeeds/typing-rejects/match_literal_catch_all\endcsname{python-succeeds/typing-rejects/match_literal_catch_all}
\expandafter\def\csname conformance-test:python-succeeds/typing-rejects/match_never_scrutinee\endcsname{python-succeeds/typing-rejects/match_never_scrutinee}
\expandafter\def\csname conformance-test:python-succeeds/typing-rejects/match_partial_def\endcsname{python-succeeds/typing-rejects/match_partial_def}
\expandafter\def\csname conformance-test:python-succeeds/typing-rejects/match_partial_in_if_branch\endcsname{python-succeeds/typing-rejects/match_partial_in_if_branch}
\expandafter\def\csname conformance-test:python-succeeds/typing-rejects/match_partial_other_path\endcsname{python-succeeds/typing-rejects/match_partial_other_path}
\expandafter\def\csname conformance-test:python-succeeds/typing-rejects/match_seq_kinds\endcsname{python-succeeds/typing-rejects/match_seq_kinds}
\expandafter\def\csname conformance-test:python-succeeds/typing-rejects/match_str_partial\endcsname{python-succeeds/typing-rejects/match_str_partial}
\expandafter\def\csname conformance-test:python-succeeds/typing-rejects/match_str_pat_on_int\endcsname{python-succeeds/typing-rejects/match_str_pat_on_int}
\expandafter\def\csname conformance-test:python-succeeds/typing-rejects/match_true_pat_on_int\endcsname{python-succeeds/typing-rejects/match_true_pat_on_int}
\expandafter\def\csname conformance-test:python-succeeds/typing-rejects/match_tuple_pat_on_int\endcsname{python-succeeds/typing-rejects/match_tuple_pat_on_int}
\expandafter\def\csname conformance-test:python-succeeds/typing-rejects/match_tuple_two_refutable\endcsname{python-succeeds/typing-rejects/match_tuple_two_refutable}
\expandafter\def\csname conformance-test:python-succeeds/typing-rejects/match_tuple_union_bind\endcsname{python-succeeds/typing-rejects/match_tuple_union_bind}
\expandafter\def\csname conformance-test:python-succeeds/typing-rejects/match_union_bind_narrow\endcsname{python-succeeds/typing-rejects/match_union_bind_narrow}
\expandafter\def\csname conformance-test:python-succeeds/typing-rejects/match_unreachable\endcsname{python-succeeds/typing-rejects/match_unreachable}
\expandafter\def\csname conformance-test:python-succeeds/typing-rejects/match_var_leak\endcsname{python-succeeds/typing-rejects/match_var_leak}
\expandafter\def\csname conformance-test:python-succeeds/typing-rejects/maybe_assigned\endcsname{python-succeeds/typing-rejects/maybe_assigned}
\expandafter\def\csname conformance-test:python-succeeds/typing-rejects/membership_dict_int_key\endcsname{python-succeeds/typing-rejects/membership_dict_int_key}
\expandafter\def\csname conformance-test:python-succeeds/typing-rejects/membership_incomparable\endcsname{python-succeeds/typing-rejects/membership_incomparable}
\expandafter\def\csname conformance-test:python-succeeds/typing-rejects/membership_range\endcsname{python-succeeds/typing-rejects/membership_range}
\expandafter\def\csname conformance-test:python-succeeds/typing-rejects/membership_tuple_incomparable\endcsname{python-succeeds/typing-rejects/membership_tuple_incomparable}
\expandafter\def\csname conformance-test:python-succeeds/typing-rejects/missing_return\endcsname{python-succeeds/typing-rejects/missing_return}
\expandafter\def\csname conformance-test:python-succeeds/typing-rejects/missing_return_optional\endcsname{python-succeeds/typing-rejects/missing_return_optional}
\expandafter\def\csname conformance-test:python-succeeds/typing-rejects/module_as_value\endcsname{python-succeeds/typing-rejects/module_as_value}
\expandafter\def\csname conformance-test:python-succeeds/typing-rejects/mutual_after_rebind\endcsname{python-succeeds/typing-rejects/mutual_after_rebind}
\expandafter\def\csname conformance-test:python-succeeds/typing-rejects/mutual_def_block_local\endcsname{python-succeeds/typing-rejects/mutual_def_block_local}
\expandafter\def\csname conformance-test:python-succeeds/typing-rejects/mutual_lambdas\endcsname{python-succeeds/typing-rejects/mutual_lambdas}
\expandafter\def\csname conformance-test:python-succeeds/typing-rejects/mutual_split_by_assign\endcsname{python-succeeds/typing-rejects/mutual_split_by_assign}
\expandafter\def\csname conformance-test:python-succeeds/typing-rejects/name_declared\endcsname{python-succeeds/typing-rejects/name_declared}
\expandafter\def\csname conformance-test:python-succeeds/typing-rejects/name_import\endcsname{python-succeeds/typing-rejects/name_import}
\expandafter\def\csname conformance-test:python-succeeds/typing-rejects/name_pattern\endcsname{python-succeeds/typing-rejects/name_pattern}
\expandafter\def\csname conformance-test:python-succeeds/typing-rejects/name_reassigned\endcsname{python-succeeds/typing-rejects/name_reassigned}
\expandafter\def\csname conformance-test:python-succeeds/typing-rejects/never_above\endcsname{python-succeeds/typing-rejects/never_above}
\expandafter\def\csname conformance-test:python-succeeds/typing-rejects/no_else\endcsname{python-succeeds/typing-rejects/no_else}
\expandafter\def\csname conformance-test:python-succeeds/typing-rejects/none_result_assigned\endcsname{python-succeeds/typing-rejects/none_result_assigned}
\expandafter\def\csname conformance-test:python-succeeds/typing-rejects/not_non_bool\endcsname{python-succeeds/typing-rejects/not_non_bool}
\expandafter\def\csname conformance-test:python-succeeds/typing-rejects/object_not_below\endcsname{python-succeeds/typing-rejects/object_not_below}
\expandafter\def\csname conformance-test:python-succeeds/typing-rejects/or_non_bool\endcsname{python-succeeds/typing-rejects/or_non_bool}
\expandafter\def\csname conformance-test:python-succeeds/typing-rejects/or_right_non_bool\endcsname{python-succeeds/typing-rejects/or_right_non_bool}
\expandafter\def\csname conformance-test:python-succeeds/typing-rejects/ordering_bool\endcsname{python-succeeds/typing-rejects/ordering_bool}
\expandafter\def\csname conformance-test:python-succeeds/typing-rejects/ordering_list\endcsname{python-succeeds/typing-rejects/ordering_list}
\expandafter\def\csname conformance-test:python-succeeds/typing-rejects/param_bound_by_pattern\endcsname{python-succeeds/typing-rejects/param_bound_by_pattern}
\expandafter\def\csname conformance-test:python-succeeds/typing-rejects/param_def_clash\endcsname{python-succeeds/typing-rejects/param_def_clash}
\expandafter\def\csname conformance-test:python-succeeds/typing-rejects/param_reassign\endcsname{python-succeeds/typing-rejects/param_reassign}
\expandafter\def\csname conformance-test:python-succeeds/typing-rejects/param_redeclared\endcsname{python-succeeds/typing-rejects/param_redeclared}
\expandafter\def\csname conformance-test:python-succeeds/typing-rejects/parents_cycle\endcsname{python-succeeds/typing-rejects/parents_cycle}
\expandafter\def\csname conformance-test:python-succeeds/typing-rejects/pat_as_tuple_on_list\endcsname{python-succeeds/typing-rejects/pat_as_tuple_on_list}
\expandafter\def\csname conformance-test:python-succeeds/typing-rejects/pat_constr_arity\endcsname{python-succeeds/typing-rejects/pat_constr_arity}
\expandafter\def\csname conformance-test:python-succeeds/typing-rejects/pat_constr_at_never\endcsname{python-succeeds/typing-rejects/pat_constr_at_never}
\expandafter\def\csname conformance-test:python-succeeds/typing-rejects/pat_constr_bad_keyword\endcsname{python-succeeds/typing-rejects/pat_constr_bad_keyword}
\expandafter\def\csname conformance-test:python-succeeds/typing-rejects/pat_constr_bool_fields_unreachable\endcsname{python-succeeds/typing-rejects/pat_constr_bool_fields_unreachable}
\expandafter\def\csname conformance-test:python-succeeds/typing-rejects/pat_constr_excluded_head\endcsname{python-succeeds/typing-rejects/pat_constr_excluded_head}
\expandafter\def\csname conformance-test:python-succeeds/typing-rejects/pat_constr_field_narrowing\endcsname{python-succeeds/typing-rejects/pat_constr_field_narrowing}
\expandafter\def\csname conformance-test:python-succeeds/typing-rejects/pat_constr_free_param\endcsname{python-succeeds/typing-rejects/pat_constr_free_param}
\expandafter\def\csname conformance-test:python-succeeds/typing-rejects/pat_constr_free_param_never\endcsname{python-succeeds/typing-rejects/pat_constr_free_param_never}
\expandafter\def\csname conformance-test:python-succeeds/typing-rejects/pat_constr_no_instance\endcsname{python-succeeds/typing-rejects/pat_constr_no_instance}
\expandafter\def\csname conformance-test:python-succeeds/typing-rejects/pat_constr_pair_undetermined\endcsname{python-succeeds/typing-rejects/pat_constr_pair_undetermined}
\expandafter\def\csname conformance-test:python-succeeds/typing-rejects/pat_constr_split_subsumed\endcsname{python-succeeds/typing-rejects/pat_constr_split_subsumed}
\expandafter\def\csname conformance-test:python-succeeds/typing-rejects/pat_constr_sub_inherited_excluded\endcsname{python-succeeds/typing-rejects/pat_constr_sub_inherited_excluded}
\expandafter\def\csname conformance-test:python-succeeds/typing-rejects/pat_constr_subclasses_partial\endcsname{python-succeeds/typing-rejects/pat_constr_subclasses_partial}
\expandafter\def\csname conformance-test:python-succeeds/typing-rejects/pat_constr_subsumed\endcsname{python-succeeds/typing-rejects/pat_constr_subsumed}
\expandafter\def\csname conformance-test:python-succeeds/typing-rejects/pat_constr_taken_by_super\endcsname{python-succeeds/typing-rejects/pat_constr_taken_by_super}
\expandafter\def\csname conformance-test:python-succeeds/typing-rejects/pat_constr_undetermined\endcsname{python-succeeds/typing-rejects/pat_constr_undetermined}
\expandafter\def\csname conformance-test:python-succeeds/typing-rejects/pat_dict_on_object\endcsname{python-succeeds/typing-rejects/pat_dict_on_object}
\expandafter\def\csname conformance-test:python-succeeds/typing-rejects/pat_dict_unreachable\endcsname{python-succeeds/typing-rejects/pat_dict_unreachable}
\expandafter\def\csname conformance-test:python-succeeds/typing-rejects/pat_int_literal_on_float\endcsname{python-succeeds/typing-rejects/pat_int_literal_on_float}
\expandafter\def\csname conformance-test:python-succeeds/typing-rejects/pat_list_on_range_union\endcsname{python-succeeds/typing-rejects/pat_list_on_range_union}
\expandafter\def\csname conformance-test:python-succeeds/typing-rejects/pat_list_on_sized_union\endcsname{python-succeeds/typing-rejects/pat_list_on_sized_union}
\expandafter\def\csname conformance-test:python-succeeds/typing-rejects/pat_list_on_type_var\endcsname{python-succeeds/typing-rejects/pat_list_on_type_var}
\expandafter\def\csname conformance-test:python-succeeds/typing-rejects/pat_seq_in_dict_value\endcsname{python-succeeds/typing-rejects/pat_seq_in_dict_value}
\expandafter\def\csname conformance-test:python-succeeds/typing-rejects/pat_tuple_in_list_elem\endcsname{python-succeeds/typing-rejects/pat_tuple_in_list_elem}
\expandafter\def\csname conformance-test:python-succeeds/typing-rejects/pat_tuple_on_object\endcsname{python-succeeds/typing-rejects/pat_tuple_on_object}
\expandafter\def\csname conformance-test:python-succeeds/typing-rejects/pat_tuple_on_range_union\endcsname{python-succeeds/typing-rejects/pat_tuple_on_range_union}
\expandafter\def\csname conformance-test:python-succeeds/typing-rejects/pat_tuple_on_seq_union\endcsname{python-succeeds/typing-rejects/pat_tuple_on_seq_union}
\expandafter\def\csname conformance-test:python-succeeds/typing-rejects/pat_tuple_on_sized_union\endcsname{python-succeeds/typing-rejects/pat_tuple_on_sized_union}
\expandafter\def\csname conformance-test:python-succeeds/typing-rejects/pat_tuple_on_type_var\endcsname{python-succeeds/typing-rejects/pat_tuple_on_type_var}
\expandafter\def\csname conformance-test:python-succeeds/typing-rejects/pat_tuple_on_union_field\endcsname{python-succeeds/typing-rejects/pat_tuple_on_union_field}
\expandafter\def\csname conformance-test:python-succeeds/typing-rejects/pat_tuple_wrong_length\endcsname{python-succeeds/typing-rejects/pat_tuple_wrong_length}
\expandafter\def\csname conformance-test:python-succeeds/typing-rejects/pat_var_declared\endcsname{python-succeeds/typing-rejects/pat_var_declared}
\expandafter\def\csname conformance-test:python-succeeds/typing-rejects/pattern_as_rebound_nested\endcsname{python-succeeds/typing-rejects/pattern_as_rebound_nested}
\expandafter\def\csname conformance-test:python-succeeds/typing-rejects/pattern_in_if_clash\endcsname{python-succeeds/typing-rejects/pattern_in_if_clash}
\expandafter\def\csname conformance-test:python-succeeds/typing-rejects/pattern_subclass_unreachable\endcsname{python-succeeds/typing-rejects/pattern_subclass_unreachable}
\expandafter\def\csname conformance-test:python-succeeds/typing-rejects/pattern_then_declared\endcsname{python-succeeds/typing-rejects/pattern_then_declared}
\expandafter\def\csname conformance-test:python-succeeds/typing-rejects/pattern_union_base_absorbed\endcsname{python-succeeds/typing-rejects/pattern_union_base_absorbed}
\expandafter\def\csname conformance-test:python-succeeds/typing-rejects/pattern_union_base_two_params\endcsname{python-succeeds/typing-rejects/pattern_union_base_two_params}
\expandafter\def\csname conformance-test:python-succeeds/typing-rejects/pattern_union_base_undetermined\endcsname{python-succeeds/typing-rejects/pattern_union_base_undetermined}
\expandafter\def\csname conformance-test:python-succeeds/typing-rejects/pattern_union_base_unique\endcsname{python-succeeds/typing-rejects/pattern_union_base_unique}
\expandafter\def\csname conformance-test:python-succeeds/typing-rejects/pattern_union_base_unique_disjunct\endcsname{python-succeeds/typing-rejects/pattern_union_base_unique_disjunct}
\expandafter\def\csname conformance-test:python-succeeds/typing-rejects/pattern_var_is_def_name\endcsname{python-succeeds/typing-rejects/pattern_var_is_def_name}
\expandafter\def\csname conformance-test:python-succeeds/typing-rejects/pattern_var_rebound_nested\endcsname{python-succeeds/typing-rejects/pattern_var_rebound_nested}
\expandafter\def\csname conformance-test:python-succeeds/typing-rejects/pattern_variable_some_cases\endcsname{python-succeeds/typing-rejects/pattern_variable_some_cases}
\expandafter\def\csname conformance-test:python-succeeds/typing-rejects/power_bool_exponent\endcsname{python-succeeds/typing-rejects/power_bool_exponent}
\expandafter\def\csname conformance-test:python-succeeds/typing-rejects/power_float_exponent\endcsname{python-succeeds/typing-rejects/power_float_exponent}
\expandafter\def\csname conformance-test:python-succeeds/typing-rejects/power_int_exponent_not_int\endcsname{python-succeeds/typing-rejects/power_int_exponent_not_int}
\expandafter\def\csname conformance-test:python-succeeds/typing-rejects/predefined_attr_as_value\endcsname{python-succeeds/typing-rejects/predefined_attr_as_value}
\expandafter\def\csname conformance-test:python-succeeds/typing-rejects/pu_captured_by_def\endcsname{python-succeeds/typing-rejects/pu_captured_by_def}
\expandafter\def\csname conformance-test:python-succeeds/typing-rejects/qualified_alias_as_value\endcsname{python-succeeds/typing-rejects/qualified_alias_as_value}
\expandafter\def\csname conformance-test:python-succeeds/typing-rejects/qualified_class_as_value\endcsname{python-succeeds/typing-rejects/qualified_class_as_value}
\expandafter\def\csname conformance-test:python-succeeds/typing-rejects/range_one_arg\endcsname{python-succeeds/typing-rejects/range_one_arg}
\expandafter\def\csname conformance-test:python-succeeds/typing-rejects/range_pattern_keywords\endcsname{python-succeeds/typing-rejects/range_pattern_keywords}
\expandafter\def\csname conformance-test:python-succeeds/typing-rejects/redeclaration\endcsname{python-succeeds/typing-rejects/redeclaration}
\expandafter\def\csname conformance-test:python-succeeds/typing-rejects/redeclaration_branch\endcsname{python-succeeds/typing-rejects/redeclaration_branch}
\expandafter\def\csname conformance-test:python-succeeds/typing-rejects/reexport_from_import\endcsname{python-succeeds/typing-rejects/reexport_from_import}
\expandafter\def\csname conformance-test:python-succeeds/typing-rejects/reexport_import_alias\endcsname{python-succeeds/typing-rejects/reexport_import_alias}
\expandafter\def\csname conformance-test:python-succeeds/typing-rejects/return_type_mismatch\endcsname{python-succeeds/typing-rejects/return_type_mismatch}
\expandafter\def\csname conformance-test:python-succeeds/typing-rejects/round_bool\endcsname{python-succeeds/typing-rejects/round_bool}
\expandafter\def\csname conformance-test:python-succeeds/typing-rejects/same_name_distinct_classes\endcsname{python-succeeds/typing-rejects/same_name_distinct_classes}
\expandafter\def\csname conformance-test:python-succeeds/typing-rejects/self_capture_lambda\endcsname{python-succeeds/typing-rejects/self_capture_lambda}
\expandafter\def\csname conformance-test:python-succeeds/typing-rejects/shadowed_int\endcsname{python-succeeds/typing-rejects/shadowed_int}
\expandafter\def\csname conformance-test:python-succeeds/typing-rejects/sized_int\endcsname{python-succeeds/typing-rejects/sized_int}
\expandafter\def\csname conformance-test:python-succeeds/typing-rejects/submodule_as_value\endcsname{python-succeeds/typing-rejects/submodule_as_value}
\expandafter\def\csname conformance-test:python-succeeds/typing-rejects/submodule_self_import\endcsname{python-succeeds/typing-rejects/submodule_self_import}
\expandafter\def\csname conformance-test:python-succeeds/typing-rejects/submodule_transitive_import\endcsname{python-succeeds/typing-rejects/submodule_transitive_import}
\expandafter\def\csname conformance-test:python-succeeds/typing-rejects/subscript_call_keyword\endcsname{python-succeeds/typing-rejects/subscript_call_keyword}
\expandafter\def\csname conformance-test:python-succeeds/typing-rejects/subscript_list_bool_index\endcsname{python-succeeds/typing-rejects/subscript_list_bool_index}
\expandafter\def\csname conformance-test:python-succeeds/typing-rejects/subscript_range\endcsname{python-succeeds/typing-rejects/subscript_range}
\expandafter\def\csname conformance-test:python-succeeds/typing-rejects/subscript_str_bool_index\endcsname{python-succeeds/typing-rejects/subscript_str_bool_index}
\expandafter\def\csname conformance-test:python-succeeds/typing-rejects/subscript_tuple_bool_index\endcsname{python-succeeds/typing-rejects/subscript_tuple_bool_index}
\expandafter\def\csname conformance-test:python-succeeds/typing-rejects/subscript_tuple_int_join\endcsname{python-succeeds/typing-rejects/subscript_tuple_int_join}
\expandafter\def\csname conformance-test:python-succeeds/typing-rejects/subscript_tuple_key\endcsname{python-succeeds/typing-rejects/subscript_tuple_key}
\expandafter\def\csname conformance-test:python-succeeds/typing-rejects/subscript_tuple_neg_literal_mismatch\endcsname{python-succeeds/typing-rejects/subscript_tuple_neg_literal_mismatch}
\expandafter\def\csname conformance-test:python-succeeds/typing-rejects/transitive_containing_cycle\endcsname{python-succeeds/typing-rejects/transitive_containing_cycle}
\expandafter\def\csname conformance-test:python-succeeds/typing-rejects/tuple_check_component\endcsname{python-succeeds/typing-rejects/tuple_check_component}
\expandafter\def\csname conformance-test:python-succeeds/typing-rejects/tuple_check_length\endcsname{python-succeeds/typing-rejects/tuple_check_length}
\expandafter\def\csname conformance-test:python-succeeds/typing-rejects/tuple_subtype_component\endcsname{python-succeeds/typing-rejects/tuple_subtype_component}
\expandafter\def\csname conformance-test:python-succeeds/typing-rejects/tuple_subtype_length\endcsname{python-succeeds/typing-rejects/tuple_subtype_length}
\expandafter\def\csname conformance-test:python-succeeds/typing-rejects/tuple_synth_elem_no_type\endcsname{python-succeeds/typing-rejects/tuple_synth_elem_no_type}
\expandafter\def\csname conformance-test:python-succeeds/typing-rejects/type_alias_as_value\endcsname{python-succeeds/typing-rejects/type_alias_as_value}
\expandafter\def\csname conformance-test:python-succeeds/typing-rejects/type_alias_cycle\endcsname{python-succeeds/typing-rejects/type_alias_cycle}
\expandafter\def\csname conformance-test:python-succeeds/typing-rejects/type_alias_missing_args\endcsname{python-succeeds/typing-rejects/type_alias_missing_args}
\expandafter\def\csname conformance-test:python-succeeds/typing-rejects/type_alias_names_class_after_statement\endcsname{python-succeeds/typing-rejects/type_alias_names_class_after_statement}
\expandafter\def\csname conformance-test:python-succeeds/typing-rejects/type_alias_redeclared\endcsname{python-succeeds/typing-rejects/type_alias_redeclared}
\expandafter\def\csname conformance-test:python-succeeds/typing-rejects/type_alias_self\endcsname{python-succeeds/typing-rejects/type_alias_self}
\expandafter\def\csname conformance-test:python-succeeds/typing-rejects/type_alias_too_many_args\endcsname{python-succeeds/typing-rejects/type_alias_too_many_args}
\expandafter\def\csname conformance-test:python-succeeds/typing-rejects/type_alias_two_params_swapped\endcsname{python-succeeds/typing-rejects/type_alias_two_params_swapped}
\expandafter\def\csname conformance-test:python-succeeds/typing-rejects/type_param_as_value\endcsname{python-succeeds/typing-rejects/type_param_as_value}
\expandafter\def\csname conformance-test:python-succeeds/typing-rejects/type_param_redeclared\endcsname{python-succeeds/typing-rejects/type_param_redeclared}
\expandafter\def\csname conformance-test:python-succeeds/typing-rejects/type_variable_not_below\endcsname{python-succeeds/typing-rejects/type_variable_not_below}
\expandafter\def\csname conformance-test:python-succeeds/typing-rejects/union_attr_missing_field\endcsname{python-succeeds/typing-rejects/union_attr_missing_field}
\expandafter\def\csname conformance-test:python-succeeds/typing-rejects/union_call_arg_type\endcsname{python-succeeds/typing-rejects/union_call_arg_type}
\expandafter\def\csname conformance-test:python-succeeds/typing-rejects/union_call_arity\endcsname{python-succeeds/typing-rejects/union_call_arity}
\expandafter\def\csname conformance-test:python-succeeds/typing-rejects/union_call_not_callable\endcsname{python-succeeds/typing-rejects/union_call_not_callable}
\expandafter\def\csname conformance-test:python-succeeds/typing-rejects/union_field_exhaustive\endcsname{python-succeeds/typing-rejects/union_field_exhaustive}
\expandafter\def\csname conformance-test:python-succeeds/typing-rejects/union_iter_not_iterable\endcsname{python-succeeds/typing-rejects/union_iter_not_iterable}
\expandafter\def\csname conformance-test:python-succeeds/typing-rejects/union_not_below_disjunct\endcsname{python-succeeds/typing-rejects/union_not_below_disjunct}
\expandafter\def\csname conformance-test:python-succeeds/typing-rejects/union_subscript_index_type\endcsname{python-succeeds/typing-rejects/union_subscript_index_type}
\expandafter\def\csname conformance-test:python-succeeds/typing-rejects/union_subscript_not_subscriptable\endcsname{python-succeeds/typing-rejects/union_subscript_not_subscriptable}
\expandafter\def\csname conformance-test:python-succeeds/typing-rejects/unop_bool_operand\endcsname{python-succeeds/typing-rejects/unop_bool_operand}
\expandafter\def\csname conformance-test:python-succeeds/typing-rejects/unreachable\endcsname{python-succeeds/typing-rejects/unreachable}
\expandafter\def\csname conformance-test:python-succeeds/typing-rejects/unreachable_after_if_else\endcsname{python-succeeds/typing-rejects/unreachable_after_if_else}
\expandafter\def\csname conformance-test:python-succeeds/typing-rejects/reassign/def_assign\endcsname{python-succeeds/typing-rejects/reassign/def_assign}
\expandafter\def\csname conformance-test:python-succeeds/typing-rejects/reassign/match\endcsname{python-succeeds/typing-rejects/reassign/match}
\expandafter\def\csname conformance-test:python-succeeds/undefined/eq_bool_number\endcsname{python-succeeds/undefined/eq_bool_number}
\expandafter\def\csname conformance-test:python-succeeds/undefined/eq_dict_nan_left_order\endcsname{python-succeeds/undefined/eq_dict_nan_left_order}
\expandafter\def\csname conformance-test:python-succeeds/undefined/eq_function_object\endcsname{python-succeeds/undefined/eq_function_object}
\expandafter\def\csname conformance-test:python-succeeds/undefined/eq_nan_container\endcsname{python-succeeds/undefined/eq_nan_container}
\expandafter\def\csname conformance-test:python-succeeds/undefined/eq_primitive_object\endcsname{python-succeeds/undefined/eq_primitive_object}
\expandafter\def\csname conformance-test:python-succeeds/undefined/membership_nan\endcsname{python-succeeds/undefined/membership_nan}
\expandafter\def\csname conformance-test:python-succeeds/undefined/pat_literal_bool_number\endcsname{python-succeeds/undefined/pat_literal_bool_number}
\catcode`\_=8

% Generated by example-urls.py
\newcommand*{\exampleurl}[1]{\ifcsname example-url:#1\endcsname\csname example-url:#1\endcsname\else\errmessage{No example #1}\fi}
\catcode`\_=12
\expandafter\def\csname example-url:builtin_shadowing.py\endcsname{\siteurl/playground\#share=ADWMwQrCMBAFf2VZLwoi6jHglzSlbE20C-GlpFullP676cHbMAOz8ktTnNhRs_IoNlTiftZkim4aJOSv4n0ZFz4TBzHZ-4FiKbk4ShGEbLREoz7PCB5wpDB67O3Y3NqTR6W_vHvw1taVPE0_sc6u2w8=}
\expandafter\def\csname example-url:generic_call.py\endcsname{\siteurl/playground\#share=ADWOwQ6CMBBEf2XSEyTFoN6a6MVf8FaIKbBoYy0NVFNC-HdXE_ayM7v7MruI3jqahIJeRDDxwUrcydNo21trnNuFWUiIzkTzW3XU40kU9LXOgsKFL0zjSLOXaIbBcUuTgrNT5FmO4rxpVXlwjRTfo4dO6IcRCdYzANsjZCmvKz9vtPWxxumfljnzajqDpBg4o5TQe4niIHGs88qLlVOFaaP9ED9Zrl8=}
\expandafter\def\csname example-url:lambda_capture.py\endcsname{\siteurl/playground\#share=AC3M2wqDMBCE4VcZtncSpIe7vEoaZKuRLlgNaxRFfPdG9G7gH76NWunCSBZuo8jpmxd1_Ps0XNUc06ShjCsZUMOJj-jOisViKQpBOygE0sM9DJ4GL-9xQ1Ad1OL6XtIIefe0-6xxnWQO2bvvfw==}
\expandafter\def\csname example-url:late_binding.py\endcsname{\siteurl/playground\#share=ADWMwQqDQAxEfyXk1IIt9rrQ_khTJLrZNiBRbBRF_HfXQuc0w2Peiklb-WKA54o9-yc3bNmlqtWi2vvaL1gARnY-UJQEqetOZ7g8QM0DGeQM4uNgMJORzeEAcIdbSbb8x-9Ehtsr27hxnST7ym0H}
\expandafter\def\csname example-url:local_shadowing.py\endcsname{\siteurl/playground\#share=AD1NSwrCMBS8yvDcKKi4UwJ6EVMkNokNlJeSvmpD6d1NKTqr-TEzkQ-t60nhPlFnpCmM2lib9tE3xsZP4Nexy7QHWSNmSbNCYMEVZ83WefjtDofb4inNKBh_hQxs4FKKSRXOUZCd4BkHtmvzP3VZdXIyJMaomeaqXJpawtuV09P8BQ==}
\expandafter\def\csname example-url:match_scope.py\endcsname{\siteurl/playground\#share=AC1OSwqDMBS8ypBulIbSdhnoFXoBIyWNrzVgk2CiKNa791mcxTDMB2YRL9dREgrVIqLJLSvxMdm2j2RDpFOchYRoTDZbMirkIXZUOZ8lmGp8cQ-ecENxkbiW2v_XGJX2YFiTCMUkMZe7syH2vC0mHNnW_gDq-9ArTIghJffsZgzesHp7arTf29wUa81vjM1uJP5zXn8=}
\expandafter\def\csname example-url:mutual_def_regions.py\endcsname{\siteurl/playground\#share=AJVPyw6CMBD8lUm9QCIGr03w6Bd4E0OqXbQJbklpiYTw75bHxaNz2t2Z3dkZRW0a6oTEdRSt8q9YiXfwQTWVprpy9DSWu0M7iD2EVl7NgsiAeuKEJQz7FNkJd2sbWTIiTA1GUSDf-hmOfHCMiwu0Dncg56yTsFqDrcdAPh4JrFd-W4hswshwTEv-yMUFxWqex9H8ySL595Gzajr6cVoDbVZiusW86uFNTzFxPn0B}
\expandafter\def\csname example-url:mutual_recursion.py\endcsname{\siteurl/playground\#share=AI2OQQrCMBRErzL8lQUrdRuoS0_gzorE5hcD8aekSUFK725qxZULZzXMwONN1FnHAymcJ-p1vOdGjxSTdtfAbQqD9bLrn7QFGR31chvuwCPLRhSsxALlATfvnWoEObaDoK5RKQSOKQhOIfH6sRv4O3tjNoIS-6KRRhbqe_kTetSZ9YO6mn2wNF-yuG6jHTmrV_ML}
\expandafter\def\csname example-url:nan_equality.py\endcsname{\siteurl/playground\#share=AG2OwQ6CMBBEf2VSL5ogKcYTCVd_AonZ0K00qRVhMRDCv1vUgwdPO8nOvJlZWee5VznKWbUkTVQqULjwYyDvZErbSSVQhoTW15jD-jsJCmR81Br778UGMXYObeeCbMss1QnGCkWB8vDRu9VzIt9zAsO1M2wQQdIwrOt6AXu-cZC_jOyHMQTDNl_rQFdyIUbf1Wqp4lKqxT05btXLCw==}
\expandafter\def\csname example-url:partial_assignment.py\endcsname{\siteurl/playground\#share=AEWO2wrCMBBEf2WIL4oXKr4F9EesSGI3GohJSVdpKf13txdwX3bO7CxMr5wP1CiNa69qwy9RsjN7E-6mafwzvinyoe7UDqoybMZARQ4upbXVsCmFDfYX-Mi6jJBp9Qiz9g52sacTzjj9sZuS4rXY4rh8CxbACpRzylq4TtLDhg5zH6rmYCb-5Ii2jGq4STnzYP8lqVcMPw==}
\expandafter\def\csname example-url:submodule_import/main.py\endcsname{\siteurl/playground\#share=AHVPywrCMBD8lSFeFErVa8EvsbKsNtrFNglpKpTSfzdB8VHxNsxrZ0d1lkZ3qsB-VI5DHZFqWUzuBpVBVRw4UQu0tuobDaKkEpVGWmd9gLteXphL47yYsIxk3vXHfFgBC2jvrS_wJCEdjA14ZHSFWntdGjVleE_gf_f583CqmycjvSYSI4FoVvJrTBu_PUOB-AB22KbiQ1T4FOSmo7aZ7g==}
\expandafter\def\csname example-url:submodule_import/a.py\endcsname{\siteurl/playground\#share=AHVPywrCMBD8lSFeFEql14JfYmVZbbSLbRLSVCil_26C4qPibZjXzk7qLK3uVYn9pByHJiLVsZjcjSqDqjlwolbobD20GkRJJaqMdM76AHe9vDBXxnkxYR3JvB-O-bgBVtDeW1_iSUJ6GBvwyOgajfa6MmrO8J7A_-7z5-FUt0xGekskRgLRouTXmDZ-e8YS8QHsUKTiQ1T4FOSmo1bMdw==}
\expandafter\def\csname example-url:submodule_import/pkg/__init__.py\endcsname{\siteurl/playground\#share=AHVPywrCMBD8lSFeFEpFjwW_xMqy2mgX2ySkqVBK_90ExUfF2zCvnR3VWRrdqQL7UTkOdUSqZTG5G1QGVXHgRC3Q2qpvNIiSSlQaaZ31Ae56eWEujfNiwjKSedcf82EFLKC9t77Ak4R0MDbgkdEVau11adSU4T2B_93nz8Opbp6M9JpIjASiWcmvMW389gwF4gPYYZOKD1HhU5Cbjtp2ugM=}
\expandafter\def\csname example-url:submodule_import/pkg/sub.py\endcsname{\siteurl/playground\#share=AHVPywrCMBD8lSFeFEpFvBX8EivLaqNdbJOQpkIp_XcTFB8Vb8O8dnZUZ2l0pwrsR-U41BGplsXkblAZVMWBE7VAa6u-0SBKKlFppHXWB7jr5YW5NM6LCctI5l1_zIcVsID23voCTxLSwdiAR0ZXqLXXpVFThvcE_nefPw-nunky0msiMRKIZiW_xrTx2zMUiA9gh00qPkSFT0FuOmrb6Q4=}
\expandafter\def\csname example-url:unreachable_case.py\endcsname{\siteurl/playground\#share=AG1NSwrCQAy9SogbBZFaXAU8iRWJY2QGahzSKJTSu5vixoVv9XjfCe-llwEJThNW9hwMX2rCKfO1l0viQXZ1xC3gjZ0XWwmKOhzh0Hb6YE8ZlDqFwJIOmaBaRNb7zVdegZg9jeBn-W-hjQLO5zjj5OUtcdfMHw==}
\expandafter\def\csname example-url:unreachable_statement.py\endcsname{\siteurl/playground\#share=AF2NzQrCQBCDXyWMF8Uf9LoHX8SKjO0sXaizZTqVSum7u72JuSSE8GWmmDoZKOA2U8_elkSjmnDd8rOTx-Ds8hL1U_-hA6hh53XTSETMeTsFJPUdjtfVQ6UoMvHRFBP2uPw12EDMsgX8vFRKy73Aufb0loI_L18=}
\catcode`\_=8

\newcommand*{\mechanisationVersion}{0.27.13}

\author{Tobias Antensteiner}
\affiliation{%
  \department{Institute of Theoretical Informatics}
  \institution{Karlsruhe Institute of Technology}
  \country{Germany}}

\author{Cristina David}
\affiliation{%
  \department{School of Computer Science}
  \institution{University of Bristol}
  \country{UK}}

\author{Weilin He}
\affiliation{%
  \department{School of Computer Science}
  \institution{University of Bristol}
  \country{UK}}

\author{Nikolaus Huber}
\affiliation{%
  \department{Department of Computer Science and Technology}
  \institution{University of Cambridge}
  \country{UK}}

\author{Dominic Orchard}
\affiliation{%
  \department{School of Computing}
  \institution{University of Kent}
  \country{UK}}
\affiliation{%
  \department{Department of Computer Science and Technology}
  \institution{University of Cambridge}
  \country{UK}}

\author{Jacob Pake}
\affiliation{%
  \department{School of Computing}
  \institution{University of Kent}
  \country{UK}}

\author{Roly Perera}
\affiliation{%
  \department{Department of Computer Science and Technology}
  \institution{University of Cambridge}
  \country{UK}}
\affiliation{%
  \department{School of Computer Science}
  \institution{University of Bristol}
  \country{UK}}

\renewcommand{\shortauthors}{Antensteiner et al.}

\begin{abstract}
The Python programming language has grown in popularity over the years and is now the common language of
choice in data science and scientific computing applications. With machine-generated code, e.g.~via LLMs,
becoming increasingly common, the need for verification techniques applicable to Python is becoming more
pressing and is widely sought after. Python however lacks an official formal semantics. Moreover, mutable state,
dynamic binding, and order-dependent module loading make Python programs hard to reason about. Against this
backdrop, we observe that Python is becoming a kind of shared, common notation reused by many new programming
language efforts that seek to provide increased correctness guarantees and/or improved performance. Its
widespread use, and hence prevalence in the training data of LLMs, means that adopting Python-like syntax may
lower barriers to entry both for human programmers and LLMs. Such Python-inspired languages must make
particular individual choices about what to include or exclude from Python. To bring some consensus and
provide a strong foundation for further work, we introduce \PurePy\ifdefined\anonmode
(anonymised name)\fi%
: a statically typed, lexically scoped,
immutable subset of Python. We formally define both the static and dynamic semantics of \PurePy, alongside a
versioned language specification, and a verified reference interpreter and type checker.  The type system
accepts only programs that are well typed under mypy~\mypyVersion{}. The dynamic semantics is intended to
produce the same result as Python~\pythonVersion{}  for every terminating run with defined behaviour. We test
this agreement by comparing our reference type checker and interpreter against mypy and multiple Python
implementations (CPython, GraalPy, Pyodide) via a suite of \conformanceCount{tests} \PurePy programs. In some
cases our approach identified bugs or points of disagreement amongst implementations. Overall, our goal is for
\PurePy to act as a platform for further programming language research, since any new languages and program
analyses built on \PurePy inherit its formal semantics and, with it, compatibility with Python. We also assess
the claim that such a subset, as a basis for new language designs, can still be viably targeted by LLMs; we
compare code generation into \PurePy, Typed Python and Python on standard benchmarks. Lastly, we discuss adjacent
language projects based on similar assumptions, including two of our own which build on \PurePy and which are
designed to better support computational science goals.

\end{abstract}

\maketitle

\section{Introduction}
\label{sec:introduction}

Python remains the dominant language on GitHub for AI and data science, with scientific computing among the
fields driving its continued use~\citep{github2025,github2024}. Moreover, scientific results increasingly rest
on programs written with AI coding tools~\citep{o2025survey}. AI coding tools favour Python when the choice of
language is left open, choosing it in most cases even where another language would serve
better~\citep{twist2026}. Most of the code-generation benchmarks surveyed by \citet{siddiq2024} are in Python.
Models generate Python more accurately than languages with less training data, such as OCaml and
Racket~\citep{cassano2023}, a gap which fine-tuning closes only in part~\citep{cassano2024}.

Code generated by a machine is seldom fully understood, or even read, by the people who depend on it, so the
question of whether a program does what it should has become pressing. Recent benchmarks measure how often
generated scientific code is correct~\citep{tian2024,chen2025,siegel2024,duston2025ainsteinbench}, but answering this question for a particular program requires detailed inspection of the code. More formal approaches to verification need a specification, which scientific programs seldom have.

Partly in response to these concerns about AI-generated code, the past few years have seen a growing number
of new Python-like languages with a verification focus, leveraging Python's familiar syntax and widely
available tooling: mandatory static typing~\citep{lu2023}, translation to program verifiers~\citep{cheema2021},
and dependent types with machine-checked proofs to increase trust in generated code~\citep{bend2026}. Python has also proved a popular foundation for other language efforts,
including for teaching~\citep{padhye2019,sunderraman2025},
ahead-of-time compilation for
performance~\citep{ancona2007,shajii2023},
scientific computing~\citep{deepforest2026},
and immutability~\citep{johnson2025}. These efforts adapt or build
on Python in different ways, as approximate subsets, dialects, or new languages borrowing ideas and syntax.

One thing these efforts lack is a common core: a well-defined fragment of Python which each could adopt, and
whose specification, conformance suite and guarantees each could inherit instead of establishing afresh. Such a
core remains elusive. Python itself has no official formal semantics, and the language is
sufficiently large and complex that the formalisations constructed by
researchers~\citep{guth2013,kohl2021,politz2013,melancon2023} are usually limited to certain aspects or
idealisations. A formal semantics of full Python would perhaps not be the best starting point for new languages,
which might prefer a smaller and cleaner set of assumptions. Mutable state, dynamic
binding, and sensitivity to module load order, among other features, make Python programs hard to reason about,
for programmers and equally for researchers who want to explore new ideas in programming languages.

In this paper, we propose a language defined as a true subset of Python, omitting
hard-to-reason about behaviours but otherwise behaving identically to Python. Our aim is for this to serve as a
foundation for new developments which support emerging use cases such as AI-generated code and type systems
for scientific computing. Throughout the paper, by ``Python'' we mean Python~\pythonVersion{}, as defined by
the \emph{Python Language Reference}~\citep{psf2023} and as broadly realised by the leading implementations
CPython, GraalPy, and Pyodide. \PurePy is a statically typed, lexically scoped, and immutable subset, with a
formal static and dynamic semantics. Every well-formed \PurePy program is valid Python, and
the dynamic semantics is intended to produce the same result as Python for every terminating run with defined
behaviour (\secref{python-compatibility}). A conformance suite tests this property on the three
implementations (\secref{conformance-suite}). The type system accepts only programs accepted by mypy~\mypyVersion{}, so that
\PurePy programs are checked using a workflow familiar to Python programmers. \PurePy excludes Python
idioms which rely on mutation, dynamic name resolution, or Python's lax typing (\secref{purity}). Several of the
excluded idioms, such as wildcard imports, are also discouraged by
PEP 8,\footnote{\url{https://peps.python.org/pep-0008/}} so the exclusions partly follow established Python
practice and the subset is thus lightly opinionated as well as more disciplined.

We take the position that machine-generated code changes the economics of language design. Features
such as mutation in-place, implicit coercion, and late binding may seem convenient to a programmer, but the cost in reasoning falls on whoever must read the code or trust the
result. When the author is a machine, the conveniences become less relevant, and strictness and formal guarantees
become more important. A stricter language with a different syntax, however, forfeits the knowledge of Python already present in
current models. The experimental evaluation of \secref{evaluation} measures the cost of the restrictions of \PurePy to a code
generator: how often it is still able to produce a correct solution, at what extra cost, and how much of that cost
is due to the design of \PurePy rather than to language features not yet included in the specification.

\subsection{Contributions}

Following an overview of the design principles (\secref{overview}), we present our contributions as follows:
\begin{itemize}
\item \textbf{Specification}: We define \PurePy as a versioned language specification,\footnote{This paper
describes version \versionstring{}.} available \href{\specpdfurl}{online}\anononly{ in anonymised form}.
References to figures and sections therein are marked with \specdoclink{\specmark}.
\item \textbf{Syntax} (\secref{syntax}): We define the grammar of \PurePy as a subset of the Python~\pythonVersion{} grammar.
\item \textbf{Well-formedness} (\secref{well-formedness}): We give a type system which accepts only programs
well-typed under mypy, with annotations mandatory and names resolved statically.
\item \textbf{Operational semantics} (\secref{operational-semantics}): We give a semantics designed so that
every terminating run with defined behaviour produces the same result under Python, and prove type soundness.
\item \textbf{Mechanisation}: We mechanise the type system and semantics in Isabelle/HOL and generate the
reference type checker and interpreter from the mechanisation (\secref{mechanisation}). Each definition and
result in the paper names its Isabelle counterpart, listed by theory in \filename{mechanisation/names.txt} of
\artifact.
\item \textbf{Playground}: We provide an \anononly{anonymised }online playground at \url{\siteurl}, which runs
every example in this paper, linked by the icon {\scriptsize\faCode} at the right of its first line.
\item \textbf{Conformance suite}: We provide a suite of \conformanceCount{tests} programs
(\secref{conformance-suite}), run under CPython, GraalPy, Pyodide, mypy and the reference implementation.
The tests are listed at \url{\conformanceSuiteUrl}, each opening
in the playground.
\item \textbf{Evaluation} (\secref{evaluation}): We compare AI code generation into \PurePy, Typed Python, and
Python on standard benchmarks.
\end{itemize}
The specification, mechanisation, reference implementation, conformance suite and playground all accompany
the paper as \artifact and via the \anononly{anonymised }project website at \url{\siteurl}.
\secref{related-work} presents two research languages of our own built on \PurePy and discusses other related work, and
\secref{conclusion} concludes with next steps.

\section{Overview}
\label{sec:overview}

This section relates \PurePy to Python, defines compliance for implementations of \PurePy and describes the conformance suite (\secref{python-compatibility}), and sets out the design principles of \PurePy, each framed as an aspect of Python's semantics which is ruled out by our design (\secref{purity}). We then describe the Python features, such as exceptions and general-purpose classes, which are compatible with our design principles but deferred to a later version of the specification (\secref{this-version}).

\subsection{Python compatibility and \PurePy compliance}
\label{sec:python-compatibility}

\PurePy is a subset of Python, defined by static rules: a Python program is \emph{\aPurePy program} if it has the
syntax of \secref{syntax}, and \aPurePy program is \emph{well-formed} if it satisfies the well-formedness rules of
\secref{well-formedness}. Every well-formed program is also well-typed under mypy, except for programs rejected because of a reported mypy bug (\specfigref{reported-bugs}). Not every behaviour excluded by \PurePy can be rejected statically (\secref{strict-typing}); runs which reach one of these \emph{dynamically excluded} operations, such as comparison
of two functions, have undefined behaviour, and abort with $\errUndef$. Otherwise \PurePy agrees with
Python: every well-formed program is valid Python, in that it does not raise \pyinline{SyntaxError}
under Python, and every terminating run produces the same result.

A language implementation conforms to the \PurePy specification if, on every run of a well-formed program with defined behaviour, it produces the Python result; on any other run it may either abort and report $\errUndef$, following the semantics, or
produce the Python result.

\subsubsection{Conformance suite}
\label{sec:conformance-suite}

\begin{figure}
\centering
\newcommand*{\cellcount}[3]{\node[anchor=south east, inner sep=3pt, font=\footnotesize\bfseries] at (m-#1-#2.south east)
  {\conformanceCount{#3}};}
\begin{tikzpicture}[font=\footnotesize, every node/.style={anchor=north west, align=left},
    agree/.style={fill=green!14}, excluded/.style={fill=cyan!60, fill opacity=0.13},
    raises/.style={fill=red!10}, impossible/.style={pattern=north east lines, pattern color=black!30},
    mypy/.style={densely dotted, green!40!black, line width=0.9pt}, version/.style={fill=yellow!30},
    label/.style={anchor=north west, inner sep=3pt},
    heading/.style={label, anchor=north east, text height=1.6ex, text depth=0.4ex}, group/.style={font=\footnotesize\bfseries, inner sep=2pt}]
  % Rows: group headers, column headers, then SyntaxError, other exception, no exception, total.
  % Columns: row headers, then parser, type checker, omitted from this version, undefined, agrees, total. Cells
  % are named m-row-column, with python-outcome/purepy-outcome keys below.
  \matrix (m) [matrix of nodes, nodes in empty cells, column sep=0pt, row sep=0pt, nodes={anchor=center, inner sep=0pt,
      minimum width=2.15cm, minimum height=0.5cm}, column 1/.style={nodes={minimum width=2.1cm}},
      column 7/.style={nodes={minimum width=0.85cm}},
      row 1/.style={nodes={minimum height=0.45cm}}, row 2/.style={nodes={minimum height=0.8cm}},
      row 6/.style={nodes={minimum height=0.45cm}}] {
    & & & & & & \\
    & & & & & & \\
    & & & & & & \\
    & & & & & & \\
    & & & & & & \\
    & & & & & & \\
  };
  \fill[raises] (m-3-2.north west) rectangle (m-3-4.south east) (m-4-3.north west) rectangle (m-4-3.south east);
  \fill[impossible] (m-3-5.north west) rectangle (m-3-6.south east);
  \fill[excluded] (m-4-2.north west) rectangle (m-5-2.south east) (m-5-3.north west) rectangle (m-5-3.south east)
    (m-4-5.north west) rectangle (m-5-5.south east);
  \fill[version] (m-3-4.north west) rectangle (m-5-4.south east);
  \fill[agree] (m-4-6.north west) rectangle (m-5-6.south east);
  \draw[black!33] (m-1-1.north west) rectangle (m-6-7.south east)
    (m-2-2.north west) -- (m-2-7.north east) (m-3-1.north west) -- (m-3-7.north east)
    (m-4-1.north west) -- (m-4-7.north east)
    (m-5-1.north west) -- (m-5-7.north east)
    ($(m-2-2.north west)+(0,-0.38cm)$) -- ($(m-2-4.north east)+(0,-0.38cm)$)
    ($(m-2-5.north west)+(0,-0.38cm)$) -- ($(m-2-5.north east)+(0,-0.38cm)$)
    (m-1-2.north west) -- (m-6-2.south west) ($(m-2-3.north west)+(0,-0.38cm)$) -- (m-6-3.south west)
    ($(m-2-4.north west)+(0,-0.38cm)$) -- (m-6-4.south west) (m-2-5.north west) -- (m-6-5.south west)
    (m-1-6.north west) -- (m-6-6.south west)
;
  \node[group, anchor=center] at ($(m-1-2.center)!0.5!(m-1-5.center)$) {\PurePy rejects};
  \node[group, anchor=center] at (m-1-6.center) {\PurePy accepts};
  \node[anchor=north, inner sep=3pt] at ($(m-2-2.north)!0.5!(m-2-4.north)$) {Static};
  \node[label, anchor=south west] at (m-2-1.south west) {\textbf{Python}};
  \node[heading] at ($(m-2-2.north east)+(0,-0.38cm)$) {\textit{parser}};
  \node[heading] at ($(m-2-3.north east)+(0,-0.38cm)$) {\textit{type checker}};
  \node[heading] at ($(m-2-4.north east)+(0,-0.38cm)$) {\textit{not yet}};
  \node[anchor=north, inner sep=3pt] at (m-2-5.north) {Dynamic};
  \node[heading] at ($(m-2-5.north east)+(0,-0.38cm)$) {$\aborts{\errUndef}$};
  \node[heading] at ($(m-2-6.north east)+(0,-0.38cm)$) {\textit{defined}};
  \draw[black!60, densely dotted, line width=0.3pt] (m-6-1.north west) -- (m-6-7.north east) (m-1-7.north west) -- (m-6-7.south west);
  \node[heading, black!55] at ($(m-2-7.north east)+(0,-0.38cm)$) {\textit{Total}};
  \node[label] at (m-3-1.north west) {\pyinline{SyntaxError}};
  \node[label] at (m-4-1.north west) {Other exception};
  \node[label] at (m-5-1.north west) {No exception};
  \node[label, black!55] at (m-6-1.north west) {Total};
  \draw[mypy] ($(m-4-5.north west)+(0.06,-0.06)$) rectangle ($(m-5-6.south east)+(-0.06,0.06)$);
  \foreach \row/\python in {3/python-rejects, 4/python-raises, 5/python-succeeds} {
    \foreach \col/\purepy in {2/parser-rejects, 3/typing-rejects, 4/excluded-for-now, 5/undefined, 6/agrees} {
      \ifnum\row=3 \ifnum\col<5 \cellcount{\row}{\col}{\python/\purepy}\fi
      \else \cellcount{\row}{\col}{\python/\purepy}\fi
    }
    \node[anchor=south east, inner sep=3pt, font=\footnotesize, black!55] at (m-\row-7.south east) {\conformanceCount{\python}};
  }
  \foreach \col/\purepy in {2/parser-rejects, 3/typing-rejects, 4/excluded-for-now, 5/undefined, 6/agrees} {
    \node[anchor=south east, inner sep=3pt, font=\footnotesize, black!55] at (m-6-\col.south east) {\conformanceCount{\purepy}};
  }
  \node[anchor=south east, inner sep=3pt, font=\footnotesize, black!55] at (m-6-7.south east) {\conformanceCount{tests}};
  % Key, in two rows
  \foreach \style/\x/\y/\keylabel in {agree/8.4/-0.5/Same result as Python, excluded/4.2/-0.5/Excluded by design,
      raises/0/-0.5/Python error prevented, impossible/0/-0.95/Cannot occur,
      version/4.2/-0.95/Omitted from this version} {
    \fill[\style] ($(m.south)+(\x-6.1,\y)$) rectangle ++(0.35,0.3);
    \draw[black!33] ($(m.south)+(\x-6.1,\y)$) rectangle ++(0.35,0.3);
    \node[anchor=west] at ($(m.south)+(\x-5.65,\y+0.15)$) {\keylabel};
  }
  \draw[mypy] ($(m.south)+(2.3,-0.95)$) rectangle ++(0.35,0.3);
  \node[anchor=west] at ($(m.south)+(2.75,-0.8)$) {Well typed under mypy};
\end{tikzpicture}
\caption{Conformance tests, by outcome under Python and \PurePy}
\label{fig:taxonomy}
\end{figure}

The conformance suite consists of \conformanceCount{tests} tests, run under CPython, GraalPy and Pyodide, under
mypy~\mypyVersion{}, and under the reference type checker and interpreter generated from the mechanised semantics
(\secref{mechanisation}). \figref{taxonomy} counts the tests by outcome under Python (row) and under \PurePy
(column); the hatched cells are empty because every well-formed program is valid Python. CPython, GraalPy, and
Pyodide give the recorded Python outcome of every test, and mypy accepts every well-formed test. The reference
type checker must accept the well-formed tests and reject each other test for the reason named by its column.
The reference interpreter must give the recorded Python result for each test in the \emph{defined} column, and
abort with $\errUndef$ for each test in the \emph{aborts} column, so the \emph{defined} column tests the
agreement of \secref{python-compatibility} on three implementations of Python. Disagreements caused by bugs in mypy or a Python implementation were reported
to the maintainers and recorded in the suite as expected failures.

The first line of the main module of each test of an ill-formed program is a comment citing the judgement at
which the program fails and, if possible, a rule. The reference type checker names the judgement or rule in
its reason for rejection, and the runner of the suite checks that the reason given by the type checker matches the citation in each
test. The runner also checks that each of the \conformanceCount{rules} rules and
\conformanceCount{judgements} judgements under which the mechanisation can reject a program is named in the
specification and cited by at least one test. These checks keep the specification, mechanisation and suite in correspondence. The specification defines citations precisely
(\specref{sec:ill-formedness-attribution}).

\subsection{Design principles}
\label{sec:purity}

\PurePy guarantees the following properties: every name has a unique lexical scope; variables, once assigned, denote fixed values; the members of a module are fixed once the module has loaded; and every name is bound before any reference to it is evaluated. Python programs, even well-typed ones, do not in general satisfy these properties, yet \PurePy characterises a substantial subset of typed Python within which all four hold.

\PurePy permits three kinds of effect: non-termination, aborting with a run-time error such as division by zero, and printing to the console. The first two are unavoidable in a general-purpose language. Errors of different kinds are reported differently, so a program with two possible failures reveals which failure is reached first. The order of evaluation, including the order in which modules load, is therefore part of the semantics, and failing programs fail in the same way under every implementation (\secref{metatheory}). Printing, in the form of Python's \pyinline{print}, we consider to be a benign effect, since it reports on a computation without influencing its result.

\subsubsection{Static typing}
\label{sec:static-typing}
\label{sec:annotations}
\label{sec:runtime-errors}

Unlike Python, \PurePy is statically typed: a program is well-formed only if it is well-typed, under a type system compatible with mypy (\secref{python-compatibility}). Function parameters, return types and dataclass fields must all carry type annotations (\secref{well-formedness}).
References to attributes of objects must name fields of the class, and constructor calls and constructor patterns must match the arity of the class exactly. \pyinline{AttributeError} and \pyinline{TypeError} exceptions raised by Python for unknown attributes and arity mismatches are therefore statically ruled out in \PurePy.

\subsubsection{Immutability}
\label{sec:no-mutable-state}
\label{sec:local-assignment}
\label{sec:pattern-binding}
\label{sec:no-loops}

\PurePy variables must be declared before or together with their first assignment, must be assigned before use, and may not be reassigned. This is a key point of difference with Python, where variables are reassigned freely and uses of unbound variables are detected only at run time. Declarations are variables with a type annotation such as $\pyinline{x}\exAnnot{\tyInt}$ (PEP 526\footnote{\url{https://peps.python.org/pep-0526/}}), optionally with an initial value. Similarly to Java's `blank finals'~\citep[\S16]{gosling2025}, single assignment and assignment before use are checked along every control-flow path (\emph{definite assignment}, \secref{well-formedness-statements}). Variables assigned in only one branch of a conditional are therefore possibly unassigned afterwards, so may be neither used nor assigned, as on the left below.

\begin{listingrow}
\begin{listingcol}{0.48\textwidth}
\pythonfile{partial_assignment.py}
\end{listingcol}
\begin{listingcol}{0.45\textwidth}
\pythonfile{match_scope.py}
\end{listingcol}
\end{listingrow}

\noindent Python assigns \pyinline{x} twice when \pyinline{b} is true. Python scopes pattern variables as it does assignments, so they remain bound after the \pyinline{match} statement. \PurePy treats each \pyinline{case} as a branch and its pattern as an assignment of the pattern variables, so after the match a variable is definitely assigned only if every case binds it or returns, and has the join of its types in those cases. A match leaving some part of the scrutinee type unmatched may fall through, as on the right above; Python prints \pyinline{1}, the binding of \pyinline{x} having escaped the match.

Since variables denote fixed values once assigned, features which update variables or values in place are excluded: \pyinline{global} and \pyinline{nonlocal}, \pyinline{del}, augmented assignment (\pyinline{+=} and so on), the walrus operator (\pyinline{:=}), \pyinline{for} and \pyinline{while} loops, and with them \pyinline{break} and \pyinline{continue}, as well as the generator constructs \pyinline{yield} and \pyinline{yield from}. Assignment targets are variables, so item assignment such as $\exAssign{\exSubscript{\pyinline{xs}}{\pyinline{0}}}{\pyinline{v}}$ and attribute assignment such as $\exAssign{\exAttr{\pyinline{p}}{\pyinline{x}}}{\pyinline{v}}$ are excluded, and methods updating values in place, such as \pyinline{list.append}, are absent.

Iteration is instead expressed by recursion and comprehensions, the one context in which \pyinline{for} remains. In Python comprehensions update the generator variables on each iteration, and closures capture bindings rather than values; in \PurePy a lambda in the body or a later qualifier of a comprehension is therefore not permitted to capture a generator variable:
\pythonfile{lambda_capture.py}
In Python, each lambda observes the updates to \pyinline{i} when called, so all three compute \pyinline{x**3}.

\subsubsection{Statically-resolved names}
\label{sec:scope}
\label{sec:mutual-recursion}

Python resolves names to scopes statically but checks only at run time that variables are bound. Within a function, which acts as a single scope, uses may precede variable declarations, and fail only when evaluated. \PurePy scopes are module, function, lambda and comprehension bodies, as in Python, and the builtins form an outermost scope around every module. We mandate the following constraints of mypy: scopes declare each name at most once, including as a parameter, imported name or pattern variable, and declarations shadow the same names in enclosing scopes throughout the declaring scope. Definite assignment (\secref{no-mutable-state}) then forbids uses of variables before their declarations, as on the left below; Python raises \pyinline{UnboundLocalError} when \pyinline{f} is called. Module-level uses of builtin names before declarations of the same names are rejected for the same reason, as on the right, whereas mypy accepts such uses as uses of the builtins.
\begin{listingrow}
\begin{listingcol}{0.48\textwidth}
\pythonfile{local_shadowing.py}
\end{listingcol}
\begin{listingcol}{0.45\textwidth}
\pythonfile{builtin_shadowing.py}
\end{listingcol}
\end{listingrow}
Function definitions require a different treatment, in order to support mutual recursion. Python resolves references to functions when they are evaluated; two functions may refer to each other in either order, provided both are bound when the references are evaluated. \PurePy instead treats each maximal contiguous block of \pyinline{def} statements, or \emph{mutual def region} (\secref{syntax-statements}), as a single binding of a set of simultaneously defined names, checking each body under the assumption that every name of the block is definitely assigned (\secref{well-formedness-statements}). Intervening statements separate definitions into distinct regions, so the following is rejected statically:

\begin{listingrow*}
\begin{listingcol}{0.5\textwidth}
\pythonfile*[numbers=left, xleftmargin=1.5em, lastline=5]{mutual_def_regions.py}
\end{listingcol}
\begin{listingcol}{0.44\textwidth}
\pythonfile[numbers=left, firstnumber=6, xleftmargin=1.5em, firstline=6]{mutual_def_regions.py}
\end{listingcol}
\end{listingrow*}

\noindent The definition of \pyinline{even} (lines 1 to 5) forms a region by itself, in which \pyinline{odd} is not yet bound. Python accepts this program, since the call \pyinline{even(0)} never evaluates \pyinline{odd}.

\subsubsection{Static reachability}
\label{sec:unreachable}

Python accepts statements and match cases which are statically unreachable; \PurePy rejects both. A statement
sequence returns only if its last statement returns and every earlier statement assigns, so a statement following a \pyinline{return} is rejected (\secref{well-formedness-statements}), as on the left below. Cases are unreachable if their patterns are covered by the patterns of earlier cases (\secref{well-formedness-patterns}), as on the right. Under mypy, unreachable code is only an optional warning, and the case on the right is not detected even then, since matching \pyinline{42} does not narrow \pyinline{int}.

\begin{listingrow}
\begin{listingcol}{0.45\textwidth}
\pythonfile{unreachable_statement.py}
\end{listingcol}
\begin{listingcol}{0.48\textwidth}
\pythonfile{unreachable_case.py}
\end{listingcol}
\end{listingrow}

\subsubsection{Strict typing of tests, equality and patterns}
\label{sec:strict-typing}

Several Python constructs accept operands of types where a stricter type discipline would report a type error. Any value serves as the test of an \pyinline{if} or \pyinline{assert} or as an assertion message;
$\exBinOp{\pyinline{1}}{\pyinline{==}}{\pyinline{"1"}}$ is \pyinline{False}
rather than an error, and $\exBinOp{\pyinline{True}}{\pyinline{==}}{\pyinline{1}}$ holds because Booleans are
numbers; list and tuple patterns match list and tuple values interchangeably; and constructor patterns may omit
fields.

\PurePy rejects each of these statically. Tests must be \pyinline{bool} and assertion messages \pyinline{str}. The operands of \pyinline{==} and \pyinline{!=} must have comparable types (see \secref{well-formedness}), and
\pyinline{bool} and \pyinline{int} are not comparable. List and tuple patterns match only values of the respective type,
and constructor patterns must match every field of the class. Python defines
equality on functions by comparing `identity' (effectively, pointer equality), so two textually identical lambdas are unequal. Identity is inexpressible
in \PurePy, so comparisons at function type are not permitted.
Three cases are not decided by the types of the operands, so cannot be rejected statically and instead
abort with $\errUndef$ at run time: at type \pyinline{object}, equality between a Boolean and a number or between two
functions; and equality of containers whose compared elements are both $\nan$, which is decided by identity in Python.

\subsubsection{No load-dependent meaning}
\label{sec:no-load-dependent}

In Python the meaning of a name depends on the sequence in which modules are loaded, which is a property of
the whole program rather than of any one module. Imports may appear anywhere; submodules become attributes of their packages only when loaded, possibly by an
import elsewhere in the program; and an attribute of a module may be set both by assignment and by loading a
submodule of the same name, the later of the two overwriting the earlier.
Failures surface at run time as \pyinline{ModuleNotFoundError}, \pyinline{ImportError} or \pyinline{AttributeError}.

\PurePy fixes the meaning of every name statically. We mandate the following constraints of mypy: imports may only name modules of the
program, and from-imports only members of the source module. We additionally require that imports appear at the start of a module
and do not form cycles, that qualified references resolve through the imports of the referring module to
definitely assigned members, and that modules do not bind the names of their submodules. The following two-module program is accepted by Python and rejected by \PurePy:

\begin{minipage}[t]{0.25\textwidth}
\pythonfile*{submodule_import/a.py}
\end{minipage}
\hfill
\begin{minipage}[t]{0.72\textwidth}
\pythonfile{submodule_import/main.py}
\end{minipage}

\noindent Python accepts this because importing \pyinline{a} loads \pyinline{pkg.sub}; without that import, Python
raises \pyinline{AttributeError}. \PurePy rejects the reference unless the main module itself imports
\pyinline{pkg.sub} (\secref{well-formedness-modules}). \specref{sec:no-load-dependent} lists the excluded import forms,
including wildcard imports.

\subsection{Features not yet included}
\label{sec:this-version}

Python features absent from \PurePy are either \emph{excluded by design}, because they conflict with a principle of
\secref{purity}, or \emph{omitted from this version}, meaning that they are compatible with the design and are likely
to appear in a future version. The reference implementation reports which of the two kinds of exclusion
applies to a rejected program. General-purpose classes are omitted; \PurePy classes must be dataclasses consisting only of fields, with no methods. Subscripting, iteration, and equality have the fixed
meanings of \secref{operational-semantics} since the special methods extending these operations in Python are absent too.
Exceptions and \pyinline{with} statements are omitted. First-class modules and classes are also omitted; \PurePy module names may be used only to access members, and class
names only in constructor calls or patterns. \specfigref{excluded-from-version} lists the features omitted from this version.

\section{Syntax}
\label{sec:syntax}

\begin{figure}
\grammarsize
\centering
\begin{tabular}[t]{rcll}
\grammarGroup{Primitive types} \\
$\nu$ & $\coloncolonequals$ & $\tyObject$ & \speconly{(Object)} \\
    & $\mid$ & $\tyNever$ & \speconly{(Never)} \\
    & $\mid$ & $\tyNone$ & \speconly{(None)} \\
    & $\mid$ & $\tyBool$ & \speconly{(Bool)} \\
    & $\mid$ & $\tyInt$ & \speconly{(Int)} \\
    & $\mid$ & $\tyFloat$ & \speconly{(Float)} \\
    & $\mid$ & $\tyStr$ & \speconly{(Str)} \\
    & $\mid$ & $\tySized$ & \speconly{(Sized)}
\end{tabular}

\qquad
\begin{tabular}[t]{rcll}
\speconly{\grammarGroup{Type expressions} \\
$\psi$ & $\coloncolonequals$ & $\nu$ & \speconly{(Primitive)} \\
    & $\mid$ & $\tyList{\psi}$ & \speconly{(List)} \\
    & $\mid$ & $\tyTuple{\psi_1, \ldots, \psi_n}$ & \speconly{(Tuple)} \\
    & $\mid$ & $\tyDict{\psi}$ & \speconly{(Dict)} \\
    & $\mid$ & $\tyCallable{\psi_1, \ldots, \psi_n}{\psi}$ & \speconly{(Callable)} \\
    & $\mid$ & $\tyLiteral{\ell}$ & \speconly{(Literal, $\ell$ not a float literal)} \\
    & $\mid$ & $q[\psi_1, \ldots, \psi_n]$ & \speconly{(TypeName)} \\
    & $\mid$ & $\tyUnion{\psi}{\psi'}$ & \speconly{(Union)}
   \\[3mm]}
\grammarGroup{Types} \\
$\tau$ & $\coloncolonequals$ & $\nu$ & \speconly{(Primitive)} \\
    & $\mid$ & $\tyList{\tau}$ & \speconly{(List)} \\
    & $\mid$ & $\tyTuple{\tau_1, \ldots, \tau_n}$ & \speconly{(Tuple)} \\
    & $\mid$ & $\tyDict{\tau}$ & \speconly{(Dict)} \\
    & $\mid$ & $\tyCallable{\tau_1, \ldots, \tau_n}{\tau}$ & \speconly{(Callable)} \\
    & $\mid$ & $\tyLiteral{\ell}$ & \speconly{(Literal, $\ell$ not a float literal)} \\
    & $\mid$ & $\alpha$ & \speconly{(TypeVar)} \\
    & $\mid$ & $C[\tau_1, \ldots, \tau_n]$ & \speconly{(Class)} \\
    & $\mid$ & $\tyUnion{\sigma}{\tau}$ & \speconly{(Union)}
\speconly{\\[3mm]
\grammarGroup{Schemes} \\
$\pi$ & $\coloncolonequals$ & $\scheme{\seq{\alpha}}{\tau}$ & \speconly{(Type scheme)} \\
    & $\mid$ & $\scheme{\seq{\alpha}}{\bind{\seq{x}}{\seq{\tau}}}$ & \speconly{(Field scheme)}
}
\end{tabular}

\qquad
\begin{tabular}[t]{rcll}
\grammarGroup{Schemes} \\
\input{spec/grammar/schemes}
\end{tabular}
\caption{Types and schemes}
\label{fig:syntax-types}
\end{figure}

\paragraph{Notation}
Sequences $\seq{x}$ denote $x_1, \ldots, x_n$ for some $n$. Inside the brackets of tuples, lists, type
applications, and argument lists, $\seq{e}$ stands for comma-separated elements. %, i.e., $\exTuple{e_1, \ldots, e_n}$.
The sequence $x \cons \seq{x}$ has head $x$ and tail $\seq{x}$. Comma-separated
elements inside set braces are pairwise distinct. Two sequences of equal length paired by a colon,
$\bind{\seq{x}}{\seq{\psi}}$, denote the sequence of pairs $\bind{x_1}{\psi_1}, \ldots, \bind{x_n}{\psi_n}$, and
judgements applied to sequences of equal length hold pointwise.
Metavariables $x$, $y$, $z$, $f$, $c$ and $\alpha$ range over \emph{variables}. Idiomatically, $f$ denotes a function, $c$ a class, and $\alpha$ a type parameter. \emph{Names} $q$ are non-empty sequences of variables separated by dots (\figref{syntax-stmt}).
A variable on its own is a \emph{simple name} and a name with at least one dot is \emph{qualified}. Names are \emph{fully-qualified} when read from the root of the module hierarchy; modules (\secref{modules-programs}) and classes are identified by fully-qualified names.

\label{sec:lexical}
\figrefTwo{syntax-types}{syntax-stmt} define the syntax of \PurePy.
The grammar is an abstract syntax, so the metavariables $n$ and $w$, for example, range over numbers and
strings rather than over numerals and string literals; the translation from Python's concrete grammar lies outside
the specification, which assumes that each concrete form is translated to the form of the same shape in
\figref{syntax-stmt}. Calls of functions and of classes share the form $\exCall{q}{a}$, and are distinguished by
type checking (\secref{well-formedness}). The grammar admits some programs which Python rejects as syntax errors,
mostly duplicated names such as two parameters of the same name; \specfigref{syntax-validity} lists these.

\subsection{Types and type schemes}
\label{sec:types-schemes}

\figref{syntax-types} gives the syntax of types $\tau$, familiar from the Python typing
specification~\citep{typingcouncil2025}, and of schemes $\pi$. \emph{Type expressions} $\psi$, omitted from the figure, are expressions which denote types; they
have the form of types, except that where types have \emph{instantiated classes} $C[\seq{\tau}]$ and type variables $\alpha$,
type expressions have qualified names applied to type arguments $q[\seq{\psi}]$ naming a class, type alias, or type
parameter, which are resolved to types during type checking (\secref{types}). Parameters, return
types, and dataclass fields are annotated with type expressions, as are variable declarations
$x\exAnnot{\psi}$, with or without an initial assignment. Later assignments to a declared variable are not
annotated. A \emph{scheme} $\pi$ binds type parameters $\seq{\alpha}$, and is either a \emph{type scheme},
binding type parameters in a type, for a function, or a \emph{field scheme}, binding type parameters in a sequence
of typed fields, for a class. A scheme without
any type parameters is identified with its body.

\subsection{Statements and expressions}
\label{sec:expressions-statements}
\label{sec:syntax-statements}

\figref{syntax-stmt} gives the syntax of statements $s$, which are sequenced by juxtaposition, $\exSeq{s}{s'}$. Function bodies, branches of conditionals, and bodies of
cases are statements. \emph{Type definitions} $\chi$ are either class definitions or \pyinline{type}
statements; the latter declare \emph{type aliases}. \emph{Top-level statements} $t$ are either statements or mutual
type regions, also sequenced by juxtaposition; module bodies consist of imports followed by top-level
statements, so type definitions occur only at the top level of a module. Function definitions, class definitions and
\pyinline{type} statements bind distinct \emph{type parameters} $\seq{\alpha}$, written in brackets after the
name as in Python 3.12. \emph{Mutual def regions} $d_1 \ldots d_{n+1}$ are maximal contiguous blocks of
\pyinline{def} statements, and \emph{mutual type regions} $\chi_1 \ldots \chi_{n+1}$ maximal contiguous blocks
of type definitions; the well-formedness rules treat each as one mutually recursive binding, which replaces
Python's late binding (\secref{mutual-recursion}).

\begin{figure}
\grammarsize
\begin{minipage}[t]{0.56\textwidth}
\begin{tabular}[t]{rcll}
\grammarGroup{Statements} \\
$s$ & $\coloncolonequals$ & $\exSeq{s}{s'}$ & \speconly{(Seq)} \\
\speconly{    & $\mid$ & $\exPass$ & (Pass) \\}
    & $\mid$ & $x\exAnnot{\psi}$ & \speconly{(Declare)} \\
    & $\mid$ & $\exAssign{x}{e}$ & \speconly{(Assign)} \\
    & $\mid$ & $\exAssign{x\exAnnot{\psi}}{e}$ & \speconly{(DeclareAssign)} \\
    & $\mid$ & $e$ & \speconly{(ExprStmt)} \\
    & $\mid$ & $\exPrint{e}$ & \speconly{(Print)} \\
\speconly{    & $\mid$ & $\exAssert{e}$ & (Assert) \\}
    & $\mid$ & $\exAssertMsg{e}{e'}$ & \speconly{(AssertMsg)} \\
\speconly{    & $\mid$ & $\exReturnNone$ & (ReturnNone) \\}
    & $\mid$ & $\exReturn{e}$ & \speconly{(Return)} \\
\speconly{    & $\mid$ & $\exIf{e}{s}{\exElif{e_1}{s_1}\;\ldots\;\exElif{e_n}{s_n}}$ & (If) \\}
    & $\mid$ & $\exIfElse{e}{s}{\exElif{e_1}{s_1}\;\ldots\;\exElif{e_n}{s_n}}{s'}$ & \speconly{(IfElse)} \\
    & $\mid$ & $\exMatch{e}{b_1 \;\ldots\; b_{n+1}}$ & \speconly{(Match)} \\
    & $\mid$ & $d_1 \;\ldots\; d_{n+1}$ & \speconly{(MutualDefRegion)}
   \\[3mm]
\grammarGroup{Top-level statements} \\
$t$ & $\coloncolonequals$ & $s$ & \speconly{(Stmt)} \\
    & $\mid$ & $t\;t'$ & \speconly{(TopSeq)} \\
    & $\mid$ & $\chi_1 \;\ldots\; \chi_{n+1}$ & \speconly{(MutualTypeRegion)}
   \\[3mm]
\grammarGroup{Type definitions} \\
$\chi$ & $\coloncolonequals$ & $\exDataclassExtend{c[\seq{\alpha}]}{q[\seq{\psi}]}{\phi}$ & \speconly{(DataclassExtend)} \\
\speconly{    & $\mid$ & $\exDataclass{c[\seq{\alpha}]}{\phi}$ & (Dataclass) \\}
    & $\mid$ & $\exTypeAlias{x[\seq{\alpha}]}{\psi}$ & \speconly{(TypeAlias)}
   \\[3mm]
\grammarGroup{Imports} \\
$\iota$ & $\coloncolonequals$ & $\exImport{q}$ & \speconly{(PlainImport)} \\
    & $\mid$ & $\exFromImport{q}{x_1, \ldots, x_{n+1}}$ & \speconly{(FromImport)}
   \\[3mm]
\grammarGroup{Cases} \\
$b$ & $\coloncolonequals$ & $\exCase{p}{s}$ & \speconly{(Case)}
   \\[3mm]
\grammarGroup{Field lists} \\
$\phi$ & $\coloncolonequals$ & $\exField{x_1}{\psi_1} \;\ldots\; \exField{x_{n+1}}{\psi_{n+1}}$ & \speconly{(FieldList) \\
    & $\mid$ & $\pyinline{pass}$ & (EmptyFieldList)}
   \\[3mm]
\grammarGroup{Names} \\
$q$ & $\coloncolonequals$ & $x_1.\cdots.x_{n+1}$ & \speconly{(Name)}
   \\[3mm]
\grammarGroup{Function definitions} \\
$d$ & $\coloncolonequals$ & $\exDef{f[\seq{\alpha}]}{\bind{\seq{x}}{\seq{\psi}}}{\exRetAnnot{\psi}}{s}$ & \speconly{(Def)}
\end{tabular}

\end{minipage}%
\hfill
\begin{minipage}[t]{0.42\textwidth}
\begin{tabular}[t]{rcll}
\grammarGroup{Expressions} \\
$e$ & $\coloncolonequals$ & $x$ & \speconly{(Var)} \\
    & $\mid$ & $\ell$ & \speconly{(Literal)} \\
    & $\mid$ & $\exCall{e}{a}$ & \speconly{(Call)} \\
    & $\mid$ & $\exDict{\bind{e_1}{e_1'}, \ldots, \bind{e_n}{e_n'}}$ & \speconly{(Dict)} \\
    & $\mid$ & $\exAttr{e}{x}$ & \speconly{(Attribute)} \\
    & $\mid$ & $\exSubscript{e}{e'}$ & \speconly{(Subscript)} \\
    & $\mid$ & $\exBinOp{e}{\odot}{e'}$ & \speconly{(BinOp)} \\
    & $\mid$ & $\exUnOp{\ominus}{e}$ & \speconly{(UnOp)} \\
\ifdefined\specmode
    & $\mid$ & $\exAnd{e}{e'}$ & (And) \\
    & $\mid$ & $\exOr{e}{e'}$ & (Or) \\
\else
    & $\mid$ & $\exAnd{e}{e'} \mid \exOr{e}{e'}$ & \\
\fi
    & $\mid$ & $\exCondExpr{e_1}{e}{e_2}$ & \speconly{(CondExpr)} \\
    & $\mid$ & $\exList{e_1, \ldots, e_n}$ & \speconly{(List)} \\
    & $\mid$ & $e_1, \ldots, e_n$ & \speconly{(Tuple)} \\
    & $\mid$ & $\exListComp{e}{g_1\;\ldots\;g_n}$ & \speconly{(ListComp)} \\
    & $\mid$ & $\exDictComp{e}{e'}{g_1\;\ldots\;g_n}$ & \speconly{(DictComp)} \\
    & $\mid$ & $\exLambda{\seq{x}}{e}$ & \speconly{(Lambda)}
   \\[3mm]
\grammarGroup{Comprehension qualifiers} \\
$g$ & $\coloncolonequals$ & $\qualGuard{e}$ & \speconly{(Guard)} \\
    & $\mid$ & $\qualGenerator{x}{e}$ & \speconly{(Generator)}
   \\[3mm]
\grammarGroup{Literals} \\
$\ell$ & $\coloncolonequals$ & $n$ & \speconly{(Number)} \\
    & $\mid$ & $w$ & \speconly{(String)} \\
\ifdefined\specmode
    & $\mid$ & $\pyinline{True}$ & (True) \\
    & $\mid$ & $\pyinline{False}$ & (False) \\
\else
    & $\mid$ & $\pyinline{True} \mid \pyinline{False}$ & \\
\fi
    & $\mid$ & $\pyinline{None}$ & \speconly{(None)}
   \\[3mm]
\grammarGroup{Argument lists} \\
$a$ & $\coloncolonequals$ & $\seq{u}, \seq{x} \mathord{=} \seq{u}'$ & \speconly{(Args)}
   \\[3mm]
\grammarGroup{Patterns} \\
$p$ & $\coloncolonequals$ & $\ell$ & \speconly{(PatLiteral)} \\
    & $\mid$ & $x$ & \speconly{(PatVar)} \\
    & $\mid$ & $\patWild$ & \speconly{(PatWildcard)} \\
    & $\mid$ & $\patList{p_1, \ldots, p_n}$ & \speconly{(PatList)} \\
    & $\mid$ & $p_1, \ldots, p_n$ & \speconly{(PatTuple)} \\
    & $\mid$ & $\patConstr{q}{a}$ & \speconly{(PatConstr)} \\
    & $\mid$ & $\patDict{\bind{\seq{w}}{\seq{p}}}$ & \speconly{(PatDict)} \\
    & $\mid$ & $p\;\pyinline{as}\;x$ & \speconly{(PatAs)}
\end{tabular}

\end{minipage}

\caption{Statements and expressions}
\label{fig:syntax-stmt}
\label{fig:syntax-expr}
\end{figure}

\figref{syntax-expr} also gives the syntax of expressions $e$. Metavariables $\odot$ and $\ominus$ range
over binary and unary operators, whose precedence and associativity are given in \specfigref{precedence};
\pyinline{and} and \pyinline{or} have dedicated forms, since they do not always evaluate both operands.
\emph{Argument lists} $a$ occur in calls and in constructor patterns, and consist of positional arguments $\seq{u}$
followed by keyword arguments $\seq{x} \mathord{=} \seq{u}'$, where each argument $u$ is an expression in a call
and a pattern in a constructor pattern.

\subsection{Modules and programs}
\label{sec:modules-programs}

\begin{specdefinition}{Program}
\APurePy \emph{program} is a finite map $\mathcal{M}$ from \emph{fully-qualified module names}
(\figref{syntax-stmt}) to \emph{module bodies}, with a distinguished \emph{main module} named
$\pymath{\_\_main\_\_}$. \speconly{We identify a module with its fully-qualified name, writing ``module $q$'' for the module named $q$. }A module body is a sequence of imports
$\seq{\iota}$, \speconly{its \emph{import prefix}, }each a \emph{plain import} $\exImport{q}$ or a \emph{from-import} $\exFromImport{q}{\seq{x}}$, followed by a top-level statement $t$; since imports are not statements, they can appear neither
within a statement nor after one. After its imports, the body begins with the
declaration $\exAssign{\pymath{\_\_name\_\_}\exAnnot{\tyStr}}{\nameOf(q)}$, where $\nameOf(q)$ is the string
literal naming $q$, binding the name of the module when the module loads (\secref{well-formedness-modules}).
\end{specdefinition}

A second map $\mathcal{P}$ gives the signatures of the predefined modules \pyinline{builtins},
\pyinline{dataclasses}, \pyinline{sys} and \pyinline{typing}, which have no body and provide selected members of
the Python modules of the same names. The two domains are disjoint, and their union is prefix-closed: the parent
of any module is itself a module. A typical encoding of $\mathcal{M}$ would be a source tree where the \filename{.py} files and
directories are the modules, the body of a directory module being its
\filename{\_\_init\_\_.py} file. The maps $\mathcal{M}$ and $\mathcal{P}$ are fixed and ambient in all
definitions that follow.

\section{Well-formedness}
\label{sec:well-formedness}

Well-formedness is the static part of \PurePy, defined via judgements on programs. Such judgements give each expression a
type, each statement a static outcome (which records the variables the statement assigns or that it definitely
returns) and each module a signature. The judgements are mechanised in Isabelle/HOL~\citep{nipkow2002} as functions which either
compute a type, static outcome, or signature, or fail with a reason. Figures and results with counterparts in the
mechanisation name the Isabelle definition/theorem in the caption or heading, typeset in code font. For
example, the reference type checker is generated from \mechref{check_program} by the Isabelle code
generator~\citep{haftmann2010} through a backend for Python developed for this work.

\subsection{Contexts and types}
\label{sec:contexts}
\label{sec:types}

Well-formedness is checked relative to a \emph{context} $\Gamma$, a finite map from variables to
\emph{context entries} recording what each name in scope denotes, and a \emph{class table} $\Sigma$, following
Featherweight Java~\citep{igarashi2001}, which maps each class name to its definition, together with the context
in which the definition appears. Context entries bind names to types or type schemes, classes, type parameters,
type aliases, modules, or predefined names such as \pyinline{int}. Variable entries also record \emph{definite
assignment} state~\citep[\S16]{gosling2025}. Variables are \emph{definitely assigned} when every path to the
current point has assigned them, and may then be used; \emph{definitely unassigned} when declared but assigned on
no path, and may then be assigned but not used; and \emph{possibly unassigned} when assigned on some paths but
not all, and may then be neither used nor assigned. Variables declared later in the scope have entry
$\Unbound$, and their uses are rejected statically, where Python fails at runtime with
\pyinline{UnboundLocalError}. Contexts compose sequentially by \emph{override} $\Gamma \override \Delta$, in which
the entries of $\Delta$ replace those of $\Gamma$. Across branches of a conditional, contexts compose by \emph{merge} $\Gamma \merge_{\Sigma} \Delta$ indexed by class table $\Sigma$, where variables assigned in only one branch become possibly unassigned, and pattern
variables bound at different types in two \pyinline{case}s are bound at the join of those types. \specfigref{context-entries} and
Definitions~\specnum{def:override} and \specnum{def:merge} define contexts and their combining operations.

Programs mention types only through the type expressions in annotations (\secref{types-schemes}), so the
typing rules must resolve these
to types by looking up the names in $\Gamma$. Class names applied to type
arguments resolve to instantiated classes, alias names to the bodies of the aliases at their type arguments, and
type parameters to type variables (\specfigref{resolve-type}).

\paragraph{Subtyping.}

Subtyping (\specfigref{subtyping}) is structural and follows (a subset of) mypy (\secref{python-compatibility}). Instantiated classes are below their base classes, with type arguments invariant, as
are lists and dictionaries. Tuples are covariant, and callables are contravariant in parameter types and covariant
in result type. A literal type is below its base type, and \pyinline{int} is below \pyinline{float}, as PEP~484
requires, whereas \pyinline{bool} is not below \pyinline{int}, although in Python \pyinline{bool} is a subclass of \pyinline{int}. A union $\tyUnion{\sigma}{\tau}$ is a least upper bound of its \emph{disjuncts} $\sigma$ and $\tau$; \pyinline{Never} is the least type and
\pyinline{object} the greatest. Subtyping is a preorder (Lemma~\specnum{lem:subtyping-transitive}), with distinct
types such as $\tyUnion{\sigma}{\tau}$ and $\tyUnion{\tau}{\sigma}$ \emph{equivalent}, $\sigma \tyEquiv \tau$, when each
is a subtype of the other. The notations $\subty$ and $\tyEquiv$ follow \citet{pierce2002}.

\begin{specdefinition}{Comparability, join and meet}
Two types are \emph{comparable}
when either is a subtype of the other. Two comparable types
\emph{join} to the larger type and two incomparable types to their union. Two comparable types \emph{meet} to the smaller type; a
meet of incomparable types distributes over a union, takes tuples componentwise and callables with
parameters joined and results combined using meet, and is \pyinline{Never} otherwise, since no value belongs to both types.
So joining a type with itself gives that type, joining a class with its base class gives the base class, and
joining \pyinline{int} with \pyinline{str} gives $\tyUnion{\tyInt}{\tyStr}$. A sequence of types is joined by
folding binary join over the sequence, with \pyinline{Never} as the unit\speconly{ (\S\ref{aux:join})}.
\end{specdefinition}
 Types ordered by subtyping in $\Sigma$, up to equivalence, form a bounded
distributive lattice, with join as least upper bound, meet as greatest lower bound, \pyinline{object} as the greatest
type and \pyinline{Never} as the least (\mechref{join_upper}).

\subsection{Expressions}
\label{sec:expression-typing}

Expression typing is bidirectional, with two judgements. \emph{Synthesis} $\Sigma; \Gamma \vdash e \synth \tau$ calculates a type for an expression (\specfigrefThree{typing-synth}{typing-synth-elim}{typing-synth-ctd}; \mechref{synth_expr}),
and \emph{checking} $\Sigma; \Gamma \vdash e \checks \tau$ tests an expression against a type supplied by its
surroundings (\specfigref{typing-check}; \mechref{check_expr}). As usual in bidirectional systems~\citep{davies2000,dunfield2021},
introduction forms check and elimination forms synthesise. Python has no annotation form $e \mathbin{:} \tau$ to
let a checking form occur where synthesis is required, so \PurePy gives each introduction form a synthesis rule
wherever its parts determine the type, an approach also taken by Swift, Kotlin and
Scala~\citep{swift2025,kotlin2025,odersky2025}. Lambdas and empty lists have only checking rules, since lambda
parameters cannot be annotated and empty lists do not determine the element type; a lambda takes its parameter
types from the expected \pyinline{Callable} type and checks its body against the return type (\ruleName{lambda}). Literals other than floats synthesise to \emph{singleton types}, e.g., $\vdash \pyinline{3} \synth \tyLiteral{\pyinline{3}}$,
which are subtypes of their corresponding base type, e.g., $\tyLiteral{\pyinline{3}} \subty \tyInt$. Lists synthesise the join of the base types of their elements, since
\pyinline{list} is invariant and a literal element type would rule out every other element. Expressions that
synthesise a type $\sigma$ check against any supertype of $\sigma$ by subsumption, which applies only when no other rule
concludes $\Sigma; \Gamma \vdash e \checks \tau$, so both judgements are syntax-directed.

Operators are overloaded, as specified in \specfigref{operator-overloads}, and the \ruleName{binop} and
\ruleName{unop} rules synthesise the return type of the most specific overload at the operand types. Union types need dedicated rules at elimination forms, operators included: with \pyinline{x} of type
$\tyUnion{\tyInt}{\tyStr}$, no overloading of $\pyinline{*}$ applies at $\exBinOp{\pyinline{x}}{\pyinline{*}}{\pyinline{2}}$, which is
instead typed at $\tyInt$ and at $\tyStr$ and synthesises $\tyUnion{\tyInt}{\tyStr}$. Calls in which the callee
synthesises a union are typed at each disjunct, with the callee replaced by a fresh variable bound at that disjunct,
 synthesising the join of the two results (\mechref{synth_call}):
\begin{mathpar}
\small
\inferrule*[lab={\ruleName{call-union}}]
{
  \Sigma; \Gamma \vdash e \synth \tyUnion{\sigma}{\sigma'} \\
  \Sigma; \Gamma \override \set{\bind{y}{\sigma}} \vdash \exCall{y}{\seq{e}} \synth \tau \\
  \Sigma; \Gamma \override \set{\bind{y}{\sigma'}} \vdash \exCall{y}{\seq{e}} \synth \tau' \\
  y \notin \fv(\seq{e})
}
{
  \Sigma; \Gamma \vdash \exCall{e}{\seq{e}} \synth \joinTy{\Sigma}{\tau}{\tau'}
}

\end{mathpar}
Subscripts and attribute references have analogous rules. A single rule eliminating a union at any subterm
in evaluation position~\citep{dunfield2004} accepts more programs, such as a function of intersection type applied
to an argument of union type, but the syntax of a term does not determine the subterm at which the rule applies,
meaning that type checking requires search~\citep{dunfield2011}.
\PurePy lacks intersection types, and the rules above cover overloaded operators, their closest analogue, so
union elimination stated for each elimination form keeps both judgements syntax-directed without rejecting any
program which the single rule would accept.

Generic functions, bound in the context at type schemes rather than types, are typed only at calls or
against expected types. A call instantiates the type parameters by matching each parameter type against the type
synthesised by the corresponding argument, with a type parameter found at several positions taking the join of
those types, and then checks every argument against its instantiated parameter type:
\pythonfile{generic_call.py}

\noindent Here the list argument fixes \pyinline{T} at \tyInt{}, and the lambda is then checked against
$\tyCallable{\tyInt}{\tyBool}$. All type arguments are determined before any argument is checked, so a
call is rejected when every argument that could determine a type parameter is a lambda, or another expression
that does not synthesise a type. Such calls are accepted by mypy, which types each lambda once the other type arguments
are known; the Python typing specification leaves the inference of type arguments unspecified, so neither
behaviour is prescribed. Generic functions check against a
type $\tau$ by instantiating their type parameters from $\tau$ in the same way, provided the instantiated type is
a subtype of $\tau$; thus generic functions can be passed where \pyinline{Callable} types are expected.

\subsection{Statements}
\label{sec:well-formedness-statements}

A well-typed statement has a \emph{static outcome} $R$, either $\Returns$, when the statement definitely
returns or definitely reaches $\exAssert{\pyinline{False}}$, or $\Assigns{\Delta}$, where $\Delta$ is a context with
an entry for each variable declared or assigned by the statement, recording its assignment state afterwards.
Override and merge lift to static outcomes (Definition~\specnum{def:outcome-override-merge}), with $\Returns$
as zero for $\override$ and unit for $\merge_{\Sigma}$. The statement judgement
$\Sigma; \Gamma; \zeta \vdash s : R$ says that under $\Gamma$ and optional return type $\zeta$, statement $s$
has static outcome $R$ (\specfigref{typing-stmt}; \mechref{check_stmt}); every rule passes $\zeta$ down unchanged. A sequence
$\exSeq{s}{s'}$ types $s$, then types $s'$ under $\Gamma$ overridden by the context assigned by $s$. Conditionals
combine their branches with $\merge_{\Sigma}$, merging in $\Assigns{\varnothing}$ when there is no
\pyinline{else} branch.

The \ruleName{defs} rule (\specfigrefTwo{typing-stmt-ctd}{typing-def}) checks each definition of a mutual def region against
the type scheme synthesised from its annotations, in a context in which each function name is definitely assigned
(\secref{mutual-recursion}). The body is checked with the declared return type, and must have static outcome $\Returns$
unless that type is equivalent to \pyinline{None}, so a function that declares a result definitely returns one. A return
type such as $\tyUnion{\tyInt}{\tyNone}$ does not exempt the body from returning, nor permit a bare \pyinline{return}, for
compatibility with mypy (\secref{python-compatibility}).

A \pyinline{match} scrutinee synthesises a type $\sigma$. \emph{Case checking} (\secref{well-formedness-patterns}) types the cases $\seq{b}$ against
$\sigma$, merges their outcomes into $S$ and gives a final \emph{remaining type}, an over-approximation of the
values of $\sigma$ left unmatched by the cases. The \ruleName{match} rule applies when the final remaining type is $\tyNever$, meaning the match is
exhaustive; the \ruleName{match-partial} rule applies otherwise and also merges in $\Assigns{\varnothing}$, the
outcome of the path on which the scrutinee is not matched by any of the cases:
\begin{align*}
\small\begin{array}{c}
\inferrule*[lab={\ruleName{match}}]
{
  \Sigma; \Gamma \vdash e \synth \sigma \\
  \Sigma; \Gamma; \zeta \vdash \sigma, \shapes{\Sigma}(\sigma, \varnothing), \seq{b} : S, \tyNever, \varnothing
}
{
  \Sigma; \Gamma; \zeta \vdash \exMatch{e}{\seq{b}} : S
}

\\[-0.5em]
\inferrule*[lab={\ruleName{match-partial}}]
{
  \Sigma; \Gamma \vdash e \synth \sigma \\
  \Sigma; \Gamma; \zeta \vdash \sigma, \shapes{\Sigma}(\sigma, \varnothing), \seq{b} : S, \tau, L \\
  \tau \neq \tyNever
}
{
  \Sigma; \Gamma; \zeta \vdash \exMatch{e}{\seq{b}} : S \merge_{\Sigma} \Assigns{\varnothing}
}

\end{array}
\end{align*}

\subsection{Pattern matching}
\label{sec:exhaustiveness}
\label{sec:well-formedness-patterns}

For a \pyinline{match} with scrutinee type $\sigma$, case checking
$\Sigma; \Gamma; \zeta \vdash \tau, L, \seq{b} : S, \tau', L'$ (\specfigref{typing-cases}; \mechref{match_cases}) threads through the
cases a remaining type $\tau$, starting from $\sigma$, and a \emph{residual} $L$, an ordered set of \emph{shapes}
(\specfigref{shapes-syntax}) each denoting a set of values of a single type, starting from the shapes of $\sigma$;
both over-approximate the values of $\sigma$ left unmatched by earlier cases. The pattern of each case is checked
against the remaining type, binding any pattern variables, and matched against the residual. A case is
\emph{reachable} if its pattern matches at least one shape of the residual, and a match with an unreachable case
is ill-formed. For a reachable case, the body is checked under the pattern bindings and its outcome merged into
$S$, and the shapes left after matching and the type remaining if the pattern fails become the residual and
remaining type for the case that follows (\ruleName{match-case}, \ruleName{match-cases}). The residual corresponds to
the term descriptions of \citet{sestoft1996}, and reachability to the usefulness of \citet{maranget2007}; seeding the
residual from the scrutinee type has a precedent in the uncovered sets of \citet{karachalias2015} for GADT
matches.

The remaining type determines the types of pattern variables and, via the \ruleName{match} rule, whether a
match is \emph{exhaustive}, meaning that its cases match every value of $\sigma$. The Python typing
specification leaves narrowing largely unspecified.\footnote{\url{https://typing.python.org/en/latest/spec/narrowing.html}} Thus
the remaining type emulates the narrowing of match scrutinees observed in mypy
(\secref{python-compatibility}), which subtracts a class from the scrutinee type only when a
constructor pattern matches every value of the class, and narrows a tuple type only when exactly one sub-pattern of a tuple pattern can fail to match a value of the corresponding component type.

The residual and the remaining type can differ. In the following program, the two cases between them match
every value of \pyinline{C}:

\begin{listingrow*}
\begin{listingcol}{0.45\textwidth}
\begin{python}[numbers=left, xleftmargin=1.5em]
@dataclass
class C:
    p: tuple[int, int] | None
\end{python}
\end{listingcol}
\begin{listingcol}{0.49\textwidth}
\begin{python}[numbers=left, firstnumber=4, xleftmargin=1.5em]
# error: f does not always return
def f(c: C) -> int:
    match c:
        case C(None):
            return 0
        case C((a, b)):
            return a + b
\end{python}
\end{listingcol}
\end{listingrow*}

\noindent The residual starts as $\set{\shapeAny{\pyinline{C}}{\varnothing}}$, where the \emph{rest shape}
$\shapeAny{\tau}{\varnothing}$ denotes every value of $\tau$. The first case splits this shape into a constructor
shape for the values of \pyinline{C} with a tuple field and one for the values with a \pyinline{None} field, and
matches the shape with the \pyinline{None} field; the second case matches the shape with the tuple field, leaving
the empty residual, so a third case would be unreachable. Neither case matches every value of \pyinline{C},
however, so the remaining type is still \pyinline{C}, \ruleName{match-partial} applies, and the function is
rejected as not always returning, as under mypy. If the second case were \pyinline{C(q)} instead, the remaining
type after it would be $\tyNever$, but \pyinline{q} would be bound at
$\tyUnion{\tyTuple{\tyInt, \tyInt}}{\tyNone}$ rather than $\tyTuple{\tyInt, \tyInt}$, because pattern checking
uses the remaining type.

The cases needed to exhaust a match therefore depend on the type of the scrutinee: a union is exhausted
by covering each disjunct, a class type by a pattern for the class itself, \pyinline{bool} by \pyinline{True}
and \pyinline{False}, a literal type $\tyLiteral{\ell}$ by the literal pattern $\ell$ and a dictionary type by the empty dictionary pattern, while
\pyinline{int}, \pyinline{float}, \pyinline{str} and lists need a variable or wildcard, since literal patterns
match single values and list patterns only match lists of a specific length.

\subsection{Modules and programs}
\label{sec:well-formedness-modules}

\emph{Module checking}, the judgement $\Sigma \vdash_{\mathsf{mod}} q : \Gamma \binding \Sigma'$
(\specfigref{typing-module}; \mechref{check_module}), types the body of module $q$ as a top-level statement and computes its signature
$\Gamma$, extending $\Sigma$ to $\Sigma'$ with the classes of the imported modules and of $q$. A program is
well-formed (\mechref{check_program}) when its main module is well typed. Checking a module first checks the modules
it imports, so every module reachable via an import is checked and a module which is never imported is not
checked; a program with an import cycle is ill-formed. The body is typed
under the context of $\mathcal{P}(\pyinline{builtins})$, overridden by the imported context and then, as in
\ruleName{def-body}, by an unbound entry for each name declared in the body or bound by a pattern in it, so that any
names bound by the body shadow any builtins of the same name throughout the module (\secref{scope}). The names declared in the
module, including imported names, must be distinct from one another, from the implicit \pyinline{__name__}
(\secref{modules-programs}) and from any pattern variables occurring in its body. The signature $\Gamma$ comprises the
classes, type aliases and variables defined by the module, together with \pyinline{__name__} and a stub for each
submodule.

\section{Operational semantics}
\label{sec:operational-semantics}
\label{sec:departures}

Evaluation is defined via a big-step relation on programs, producing a trace of printed outputs and a \emph{termination kind}
$\kappa$ (\figref{eval-results}) which records how the run ends. Termination kinds are named mainly after the exceptions raised by the same program under Python in the same situations, with $\errExit{0}$ recording a run which
completes normally. The two termination kinds $\errUndef$ and $\errExcluded$ are where evaluation departs from Python. A run aborts with $\errExcluded$ in a situation ruled out by the type system, such as a conditional test on a
non-Boolean or a list pattern matched against a tuple; by type soundness (\secref{metatheory}) these
situations arise only in ill-formed programs.

A run aborts with $\errUndef$ in a situation which the type system cannot rule out (\secref{strict-typing}) but which cannot be defined in \PurePy, e.g., a comparison between NaNs inside containers or an overflowing
\pyinline{**} on floats. Python returns a result in these situations.
%, which arise in well-formed programs.
\iflongversion
A comparison of two sequences stops at the first element which decides the result. Thus, an undefined comparison later in
the sequence does not necessarily make the whole comparison undefined. For example, two lists holding $\nan$ are compared
element by element:

\pythonfile{nan_equality.py}

\noindent Python gives \pyinline{True} for the second comparison (despite
$\text{NaN} \neq \text{NaN}$ in IEEE-754), because it compares container elements by
identity before equality, a distinction not available to \PurePy.
\fi

\subsection{Expressions and statements}
\label{sec:eval-expressions}

% Copy for the paper of the results half of the values figure in the specification (spec/fig/eval-values), in two columns
\begin{figure}
\footnotesize
\begin{minipage}[t]{0.40\textwidth}
\begin{tabular}[t]{rcll}
\grammarGroup{Outcomes} \\
$o$ & $\coloncolonequals$ & $\outcome{\seq{v}}{\omega}$ & \\
$\omega$ & $\coloncolonequals$ & $\assigns{\rho}$ & \\
  & $\mid$ & $\returns{v}$ & \\
  & $\mid$ & $\aborts{\kappa}$ &
   \\[3mm]
\grammarGroup{Results} \\
$r$ & $\coloncolonequals$ & $\val{v}$ & \\
  & $\mid$ & $\aborts{\kappa}$ &
\end{tabular}
\end{minipage}%
\hfill
\begin{minipage}[t]{0.58\textwidth}
\begin{tabular}[t]{rcll}
\grammarGroup{Match results} \\
$m$ & $\coloncolonequals$ & $\matchOk{\rho}$ & \\
  & $\mid$ & $\noMatch$ & \\
  & $\mid$ & $\kappa$ &
   \\[3mm]
\grammarGroup{Termination kinds} \\
$\kappa$ & $\coloncolonequals$ & $\errType \mid \errIndex \mid \errKey$ & \\
    & $\mid$ & $\errOverflow \mid \errValue \mid \errZeroDiv$ & \\
    & $\mid$ & $\errAssertNoMsg \mid \errAssert{w} \mid \errAttr$ & \\
    & $\mid$ & $\errName \mid {} \errExit{n} \mid \errUndef {} \mid \errExcluded$ &
\end{tabular}
\end{minipage}
\caption{Outcomes, results, match results and termination kinds (\mechref{outcome}, \mechref{result})}
\label{fig:eval-results}
\end{figure}

Values $v$ have the usual forms, plus special forms for predefined members and unbound variables, and for
modules, classes and type aliases, which are bound to names by imports and type definitions although programs
are not permitted to use them as values (\secref{this-version}). Environments $\rho$ are finite maps from variables to values (\mechref{val},
\mechref{env}). On entry to a scope, every variable declared in the scope is bound to $\Unbound$, hiding any occurrences
in enclosing scopes.

\subsubsection{Results and outcomes}

An expression evaluates to a \emph{result} $r$ (\figref{eval-results}), either a value $\val{v}$ or an abort $\aborts{\kappa}$ with termination kind $\kappa$. For a statement $s$, outcome $\outcome{\seq{v}}{\omega}$ represents $s$ printing the values $\seq{v}$, in order, and completing
as $\omega$. Completion
$\assigns{\rho}$ represents completing normally, with accumulated environment $\rho$; completion
$\returns{v}$ represents returning the value $v$; and completion $\aborts{\kappa}$ represents the whole run
aborting, with termination kind $\kappa$. Composing statements sequentially composes their outcomes according to the following monoid, analogous
to sequential composition of static outcomes:
\begin{defalign}
\outcome{\seq{v}}{\returns{v}} \override o & = \outcome{\seq{v}}{\returns{v}} \\
\outcome{\seq{v}}{\aborts{\kappa}} \override o & = \outcome{\seq{v}}{\aborts{\kappa}} \\
\outcome{\seq{v}}{\assigns{\rho}} \override \outcome{\seq{v}'}{\assigns{\rho'}} & = \outcome{\seq{v} \concat \seq{v}'}{\assigns{\rho \override \rho'}} \\
\outcome{\seq{v}}{\assigns{\rho}} \override \outcome{\seq{v}'}{\omega} & = \outcome{\seq{v} \concat \seq{v}'}{\omega} \quad (\text{otherwise})
\end{defalign}

\subsubsection{Evaluation judgements}

Throughout, $\Sigma$ is the class table produced by module checking of the program
(\secref{well-formedness-modules}) and, like $\mathcal{M}$ and $\mathcal{P}$, is ambient. The statement evaluation judgement $\rho, s \Rightarrow o$ says that $s$ evaluates to outcome $o$ in $\rho$
(\specfigrefTwo{eval-block-outcome}{eval-block-fails}; \mechref{eval_stmt}), and the expression evaluation judgement $\rho, e \Rightarrow r$
says that $e$ evaluates to result $r$ in $\rho$ (\specfigrefTwo{eval-result}{eval-fails}; \mechref{eval_expr}). Top-level statements $t$ have
a separate judgement, $q, \rho, t \Rightarrow o$ (\specfigref{eval-top-level}; \mechref{eval_top}), where $q$ is the module under evaluation,
used to produce qualified names for any type definitions.

\subsubsection{Accumulated bindings}

Assignment produces the same results as under Python (\secref{python-compatibility}), but by a different
mechanism: it extends the environment with a binding rather than updating the variable, and function bodies
delimit these effects, so that as black boxes functions are pure. Print statements in function bodies are omitted
from this version, so the outcome of a body has empty output $\varepsilon$, and the auxiliary function $\result$
reads the outcome as the result of the call (\mechref{result_of}):
\begin{defalign}
\result(\outcome{\varepsilon}{\returns{v}}) &= \val{v} \\*
\result(\outcome{\varepsilon}{\assigns{\rho}}) &= \val{\pyinline{None}} \\*
\result(\outcome{\varepsilon}{\aborts{\kappa}}) &= \aborts{\kappa}

\end{defalign}
Comprehensions likewise evaluate the body in a fresh extension of the environment for each element, where
Python updates the comprehension variables in place; the two agree because lambdas are not permitted to capture generator
variables (\secref{no-loops}).

\subsubsection{Pattern matching}
\label{sec:eval-patterns}

Matching a pattern against a value has three possible outcomes: a match, which binds the pattern variables;
no match; or an abort. A literal pattern matches a value by equality with the literal, so matching aborts when
that equality is undefined, and matching also aborts when a pattern is matched against a value ruled out by
typing, such as a list pattern against a tuple (\secref{departures}).
A \pyinline{match} statement then evaluates the body of the first case whose pattern matches the value, completes
normally with no bindings if every case fails to match, and aborts if matching aborts. The rule \ruleName{eval-match}
passes the bindings of the selected case to its body and includes them in the outcome of the statement, so
pattern variables remain bound after the match, in keeping with the static treatment of patterns as assignments
(\secref{pattern-binding}):
\begin{mathpar}
\small
\inferrule*[lab={\ruleName{eval-match}}]
{
  \rho, e \Rightarrow \val{v} \\
  \dispatch(\rho, v, \seq{p}, \seq{s}) = (\rho', s') \\
  \rho \override \rho', s' \Rightarrow o
}
{
  \rho, \exMatch{e}{\exCase{p_1}{s_1}\;\ldots\;\exCase{p_{n+1}}{s_{n+1}}} \Rightarrow \outcome{\varepsilon}{\assigns{\rho'}} \mathbin{\override} o
}

\end{mathpar}

\subsection{Modules and programs}\label{sec:eval-programs}

Module and program evaluation
are defined in full in \specfigref{eval-modules}. A program runs each module body once, after its imports have loaded,
in \emph{load order}. Load order is fixed by the imports alone, since imports
precede statements and so cannot depend on the outcome of a statement. Module evaluation
$q, \mathcal{L} \Rightarrow_{\mathsf{mod}} o$ runs the body of module $q$ given the \emph{loaded module environments}
$\mathcal{L}$, a finite map from module names to the environments of the modules loaded so far. The body runs in the
environment corresponding to the context in which the body was checked.

Evaluation of a sequence of module bodies extends $\mathcal{L}$ with the environment of each module in
turn. The environment of a module $q$ consists of a stub for each submodule of $q$, overridden by the environment
assigned by the body of $q$. The program rules start from the environments $\mathcal{E}(\mathcal{A})$ of the predefined modules, given
command-line arguments $\mathcal{A}$, a sequence of strings beginning with the file name of the main module, as per
\pyinline{sys.argv}.

\subsubsection{Program results and conformance}

A program evaluates to a \emph{program result} $(\seq{v}, \kappa)$, pairing its output $\seq{v}$ with a termination
kind $\kappa$ (\figref{eval-results}). The output is the concatenation of the values printed by the module bodies, and the
termination kind is $\errExit{0}$ if every module body completes normally, and otherwise the kind of the first module body to abort,
after which nothing more is printed. $\errExit{n}$ is a run that exited with status $n$.
An implementation \emph{conforms} to the semantics (\secref{python-compatibility}) if, for every well-formed program $\mathcal{M}$, arguments $\mathcal{A}$
and program result $(\seq{v}, \kappa)$ with $\mathcal{M}, \mathcal{A} \Rightarrow \seq{v}, \kappa$ and
$\kappa \neq \errUndef$, a run of the implementation on $\mathcal{M}$ with arguments $\mathcal{A}$ writes the values
$\seq{v}$ in order, each as by Python's \pyinline{str} followed by a newline, and reports termination kind $\kappa$. The form in which an implementation reports the termination kind is not prescribed.

An implementation also conforms if it meets this definition with the result of \pyinline{**} on floats being the nearest float below or above the exact power, not necessarily the nearer of the two. Python implementations conform, since they compute \pyinline{**} on floats with functions such as \pyinline{pow} in C and \pyinline{Math.pow} in Java, which meet this requirement.

\subsubsection{Reference interpreter}
\label{sec:mechanisation}

The evaluation judgements are mechanised as inductive relations, which are then shown to be deterministic
(\mechref{program_det}). The reference interpreter is generated from \mechref{run_program}, a recursive function
with a fuel argument which, for a well-formed program, returns a result at some fuel if and only if the big-step
semantics relates the program to that result (\mechref{program_soundness}, \mechref{checked_program_completeness}).
A front end parses source files into the abstract syntax of the mechanisation using the \pyinline{ast} module of
the Python standard library.

\subsubsection{Soundness}
\label{sec:metatheory}

Typing rules out four of the termination kinds.

\begin{theorem}[Type soundness; \mechref{type_soundness}]
\label{thm:type-soundness}
If $\vdash \mathcal{M}$ and $\mathcal{M}, \mathcal{A} \Rightarrow \seq{v}, \kappa$ then
$\kappa$ is not $\errType$, $\errAttr$, $\errName$ or $\errExcluded$.
\end{theorem}

\noindent The environment typing judgement $\vdash \rho : \Gamma$ says that every value in $\rho$ is
well-typed at the corresponding entry in $\Gamma$ (\specfigref{value-env-typing}). The proof relies on the
predefined environments $\mathcal{E}(\mathcal{A})$ being well-typed by construction and the environment loaded for
a module with signature $\Gamma$ being well-typed at $\Gamma$ (\mechref{predefined_env}, \mechref{loaded_module}).
The \ruleName{var} rule requires $x$ to be definitely assigned; since no value other than
$\Unbound$ is well-typed at $\Unbound$ or $\DU{\tau}$ (\mechref{wf_env_lookup}, \mechref{wf_unbound_ty}),
well-formed programs never abort with $\errName$.

\section{Experimental evaluation}
\label{sec:evaluation}
\input{generated/fig/evaluation-effort\anononly{-anon}-tables}

We compare generating \PurePy with generating Typed Python, which separates the effect of the further
restrictions of \PurePy from the effect of types alone, and Typed Python with Python. We ask two questions: how
often a model produces a correct \PurePy solution, at what cost, and how much of the extra cost is due to the
design of \PurePy rather than to features not yet in the specification (\rqdef{effort}); and how correct \PurePy
solutions compare in size and running time (\rqdef{solutions}).

\subsection{Experimental setup}
\label{sec:evaluation-setup}

We use HumanEval+ and MBPP+ benchmarks from EvalPlus~\citep{liu2023}, providing problems over small functions, builtin types, and the standard library.
\MBPPPlusTypeExcluded{} MBPP+ problems are excluded
as they use unsupported types, e.g., sets, so no \PurePy solution can exist.
EvalPlus records no outcome for \HumanEvalPlusExcluded{} HumanEval+ problem, so is also excluded, leaving
\HumanEvalPlusEvaluated{} HumanEval+ and \MBPPPlusEvaluated{} MBPP+ problems. The models are
\evaluationModels, with reasoning at high effort for \evaluationReasoningModels, and an output
limit of \evaluationOutputTokens{} tokens.

A \emph{scenario} is one of: \PurePy, checked by our reference implementation; Typed Python, checked by mypy
in strict mode; and Python, unchecked. The model is prompted with the problem and the rules of the target
language (for \PurePy a summary of its restrictions with examples, for Typed Python the mypy strict-mode
requirements), and a program extracted from the response. If the static check fails, the first diagnostic is
returned to the model and a new attempt made, for at most \evaluationRepairRounds{} rounds. The accepted
program is run against the official tests, which the model does not see.

The token limit, output format and repair budget are the same in every scenario. A response which ends at the
token limit or breaks the output format is a failure, neither checked nor repaired, and a
failure of the model API, type checker
or test harness invalidates the run, which is repeated.
The reference implementation classifies each rejection as: excluded by design, such as a loop; omitted from this
version, such as slicing or the builtin \pyinline{ord}; ill-formed; or syntax error. Programs rejected for using a feature omitted from this version are repaired like any other, since a
solution without the feature may exist. The prompt lists the builtins omitted from this version, such as \pyinline{sorted},
so a model is effectively required to define them if needed. \PurePy has no loops, so iteration must be expressed
using recursion or a comprehension, and since CPython has no tail-call optimisation, recursion over a large
input can exceed its recursion limit. Such failures count against the current design and are
reported as a category of their own (\secref{evaluation-effort}).

\subsection{Correctness and cost of \PurePy solutions\texorpdfstring{ (\rqref{effort})}{}}
\label{sec:evaluation-effort}

\begin{figure}[t]
\begin{minipage}{\linewidth}
\centering
\footnotesize
\effortAcceptanceTable
\subcaption{Problems with an accepted program and with a correct solution (\%)}
\label{fig:evaluation-effort-acceptance}
\end{minipage}
\par\medskip
\begin{minipage}{\linewidth}
\centering
\includegraphics[width=0.75\linewidth]{generated/fig/evaluation-effort\anononly{-anon}}
\subcaption{Output-token ratios}
\label{fig:evaluation-effort-ratios}
\end{minipage}
\caption{Acceptance and cost of generating solutions (\rqref{effort})}
\label{fig:evaluation-effort}
\end{figure}

A program is \emph{accepted} if the type checker accepts it within the repair budget; every Python program
is accepted. A \emph{correct solution} is an accepted program which passes the official tests. Cost is measured in output tokens, including the tokens spent on reasoning, summed over the first attempt and the
repairs up to acceptance or exhaustion of the budget. Token counts are only compared between scenarios for individual models, since models differ in verbosity and
tokenisation.

\paragraph{Correctness}
\figref{evaluation-effort-acceptance} shows the percentage of problems with an accepted program and with a
correct solution. The models fall into two groups. For the more capable models, \evaluationCapableModels{}, at
least \evaluationCapableAcceptedMin\% of the \PurePy programs are accepted, and
\evaluationCapableCorrectRange\% of problems have a correct \PurePy solution, at most
\evaluationCapableCorrectGapMax{} points fewer than for Typed Python. For the less capable models,
\evaluationLessCapableModels{}, \evaluationLessCapableAcceptedRange\% of the \PurePy programs are accepted,
and \evaluationLessCapableCorrectRange\% of problems have a correct \PurePy solution, against
\evaluationLessCapableTypedCorrectRange\% for Typed Python.

Of the \PurePy failures,
\evaluationFailuresTestsPercent\% are accepted programs which fail the tests, \evaluationFailuresRejectedPercent\% are programs
still rejected after \evaluationRepairRounds{} repairs,
\evaluationRejectedLessCapablePercent\% of them from the less capable models, and
\evaluationFailuresUncheckedPercent\% are responses which reach the token limit or break the output format
and so are not checked, \evaluationUncheckedModelPercent\% of them from \evaluationUncheckedModel{}. Of the
\evaluationFailingCandidates{} programs which fail the tests, \evaluationRecursionFailures{}
exceed the recursion limit of CPython, and \evaluationIndexFailures{} raise \pyinline{IndexError},
\evaluationIndexTupleFailures{} of them because the program gives a tuple type of fixed length, such as $\tyTuple{\tyInt, \tyInt, \tyInt}$,
to a parameter which takes tuples of any length; this version of the specification does not support
variable-length tuple types.

\paragraph{Cost}
\figref{evaluation-effort-ratios} shows the tokens spent on Typed Python
relative to Python and on \PurePy relative to Typed Python. Typed Python takes \evaluationTypedPythonRatioRange{} times the tokens of Python. \PurePy uses considerably more tokens than Typed Python, but part of
the difference is spent on problems with no accepted program. On the problems with an accepted \PurePy program
from every model, which are likely to be the easier problems, \PurePy takes
\HumanEvalPlusCommonRatios{} times the tokens of Typed Python on HumanEval+, and \MBPPPlusCommonRatios{} on
MBPP+.

\begin{figure}[t!]
\begin{minipage}[b]{0.36\linewidth}
\centering
\footnotesize
\effortSharesTable
\par\smallskip
\effortSharesNote
\caption{Sources of extra output tokens, \PurePy vs.~Typed Python (\%, \rqref{effort})}
\label{fig:evaluation-shares}
\end{minipage}\hfill
\begin{minipage}[b]{0.6\linewidth}
\centering
\includegraphics[width=0.92\linewidth]{generated/fig/evaluation-outcomes\anononly{-anon}}
\caption{Size and running time of correct solutions (\rqref{solutions}), averaged over models; one dot per
benchmark, with 95\% confidence interval}
\label{fig:evaluation-outcomes}
\end{minipage}
\end{figure}

\paragraph{Extra cost by kind of rejection}
\figref{evaluation-shares} attributes each repair, and its tokens, to the rejection which prompted
it, after scaling the tokens of each model by its Typed Python total. Repairs of features excluded from this
version, most often \evaluationFrequentVersionRejections{}, are \evaluationShareVersion\% of the extra cost.
Longer first attempts, which include any definitions written for missing builtins such as \pyinline{sorted},
are \evaluationShareFirstAttempts\%. Repairs of features excluded by design, most often
\evaluationFrequentDesignRejections{}, are \evaluationShareDesign\%, and repairs of ill-formed programs and
syntax errors are the remaining \evaluationShareOther\%.

\paragraph{Answer to \rqref{effort}}
The most capable models produce correct \PurePy solutions on most problems, at a few times the tokens of
Typed Python, whereas the less capable models fall well short. The design of \PurePy accounts for
\evaluationShareDesign\% of the extra cost. Most of it is due to features missing from this version, and so is
expected to fall as the specification grows.

\subsection{Size and running time of correct solutions\texorpdfstring{ (\rqref{solutions})}{}}
\label{sec:evaluation-solutions}

The left panel of \figref{evaluation-outcomes} compares the sizes of correct solutions, in Python lexical
tokens, over the problems with a correct solution in both languages. Typed Python solutions are
\HumanEvalPlusSizeTypes{} and \MBPPPlusSizeTypes{} times the size of Python solutions on HumanEval+ and
MBPP+, and \PurePy solutions are \HumanEvalPlusSizeRestrictions{} and \MBPPPlusSizeRestrictions{} times
the size of Typed Python solutions. The growth is from helper functions. Over the
\evaluationAllCorrect{} model-problem pairs correct in all three languages, \aPurePy
solution defines \evaluationDefinitionsRestricted{} functions on average and a Typed Python solution
\evaluationDefinitionsTyped{}, mostly missing builtins and recursion in place of loops.

The second panel compares the running times of correct \PurePy and Python solutions on the official tests,
measured on an Apple M4 Pro under CPython 3.12, as the median of \evaluationRuntimeRepetitions{} repetitions
of each program. \PurePy solutions take \HumanEvalPlusRuntimeRatio{} times as long as Python solutions on
HumanEval+ (95\% confidence interval \HumanEvalPlusRuntimeLower{} to \HumanEvalPlusRuntimeUpper{}) and
\MBPPPlusRuntimeRatio{} times as long on MBPP+ (\MBPPPlusRuntimeLower{} to \MBPPPlusRuntimeUpper{}).
The slowdown is concentrated in a few programs. The median \PurePy solution is \evaluationRuntimeMedian{} times
slower than the Python solution; the slowest tenth account for \evaluationRuntimeTailPercent\% of the extra
running time. On geometric average, solutions with a directly recursive function are
\evaluationRuntimeRecursive{} times slower than the Python solutions, and those without
\evaluationRuntimeNonRecursive{} times slower. The slowest solutions also use less efficient algorithms, since
comprehensions have no equivalent of \pyinline{break} and builtins such as \pyinline{sorted} are missing.

\paragraph{Answer to \rqref{solutions}}
Correct \PurePy solutions are about twice the size of Typed Python solutions, mostly because of helper
functions, and two to three times slower than Python solutions. Both costs have largely the same sources,
the definitions written for missing builtins and recursion in place of loops. Adding the missing builtins is
therefore expected to reduce both.

\FloatBarrier

\section{Related work}
\label{sec:related-work}

\subsection{\PurePy-based projects}
\label{sec:purepy-projects}

Two research languages for scientific computing, developed in parallel by the authors, are built on \PurePy: \Cosi and
\Fluid\anononly{, with their names withheld for anonymous review}.
By being \PurePy-compliant, a new user can take any \PurePy program and,
in principle, run it through Python or either of these languages and
get the same result, providing a starting point for them learning the
additional features that the respective languages provide, lowering
barrier to entry.

\subsubsection{\Cosi}
\label{sec:cosi}

\Cosi is a statically typed research language for scientific and numerical computing, with a Python-like
syntax. Its distinctive feature is a system of extensible \emph{graded numerical types}. Types are indexed and carry structure,
so domain concepts such as dimensionality and units-of-measure (akin to the scheme of~\cite{mcbride2021type}) and process/object identity are expressible as types and enforced by the type checker. For example, the program on the left is a valid
\PurePy program accepted by \Cosi. On the right, is a
\Cosi program that goes outside of the \PurePy subset, augmenting the types
with additional information about the scientific intent:
\begin{listingrow*}
\begin{listingcol}{0.3\textwidth}
\begin{python}[numbers=left, numbersep=0.5em, xleftmargin=1.2em]
def vel(x : float,
        t : float)
       -> float:
  return (x / t)
\end{python}
\end{listingcol}
\begin{listingcol}{0.77\textwidth}
\begin{python}[numbers=left, numbersep=0.5em, xleftmargin=1.5em]
def vel[Obj](x, t) -> Float[Dimension[L / T] & Basis[Obj]]:
  x : Float[Dimension[L] & Basis[Obj]]
  t : Float[Dimension[T] & Basis[Obj]]
  return (x / t)
\end{python}
\end{listingcol}
\end{listingrow*}
\iflongversion
The initial version of \Cosi had a custom syntax but it has now evolved
to be compliant with a subset of \PurePy in order to lower the barrier to adoption
for computational scientists.
\fi

\subsubsection{\Fluid}
\label{sec:fluid}

\Fluid is a functional language for transparent research outputs, built on \PurePy, with a semantics extended
to track the provenance of outputs such as figures and summaries. \Fluid also extends the syntax in two ways. \emph{Partial application} allows a function to be applied to fewer arguments than it declares,
returning a function of the remaining arguments:
\label{sec:extension-partial-application}

\begin{listingrow*}
\begin{listingcol}{0.44\textwidth}
\begin{python}[numbers=left, xleftmargin=1.5em]
from typing import Callable
def add(x: int, y: int) -> int:
    return x + y
\end{python}
\end{listingcol}
\begin{listingcol}{0.51\textwidth}
\begin{python}[numbers=left, firstnumber=4, xleftmargin=1.5em]
inc: Callable[[int], int] = add(1)
inc(5)     # 6
add(1)(2)  # 3
\end{python}
\end{listingcol}
\end{listingrow*}

\noindent
For \pyinline{add(1)},
Python raises a \pyinline{TypeError} and \PurePy rejects it
statically. In \Fluid, a callee $\tyCallable{\sigma_1, \ldots, \sigma_n}{\tau}$ with $k < n$
arguments has a function type for the remaining parameters:
\begin{mathpar}
\small
\inferrule*[lab={\ruleName{call-partial}}]
{
  \Sigma; \Gamma \vdash e, e_1, \ldots, e_k \synth \sigma_1, \ldots, \sigma_n, \tau \\
  k < n \\
  \Sigma; \Gamma \vdash e_i \checks \sigma_i \quad (1 \leq i \leq k)
}
{
  \Sigma; \Gamma \vdash \exCall{e}{e_1, \ldots, e_k} \synth \tyCallable{\sigma_{k+1}, \ldots, \sigma_n}{\tau}
}
\end{mathpar}
\noindent A call with more than $n$ arguments applies the result to the remaining arguments.

\label{sec:extension-piecewise}
A \emph{piecewise function definition} consists of contiguous clauses whose parameters are patterns; the
clauses must agree in arity and annotations, and desugar to a single definition which matches the patterned
parameters in a \pyinline{match} statement, as on the right:

\begin{listingrow}
\begin{listingcol}{0.47\textwidth}
\begin{python}
def f(k: int, [x]: list[int]) -> int:
    return k * x
def f(k: int, xs: list[int]) -> int:
    return 0
\end{python}
\end{listingcol}
\begin{listingcol}{0.47\textwidth}
\begin{python}
def f(k: int, $2: list[int]) -> int:
    match $2:
        case [x]: return k * x
        case xs:  return 0
\end{python}
\end{listingcol}
\end{listingrow}

\subsection{Other Python-based language projects}
\label{sec:other-python-projects}

\subsubsection{Language subsets}

Various Python subsets have been defined for specific use cases. For example, ChocoPy~\citep{padhye2019} is a
statically typed subset used in compiler-construction courses. RPython~\citep{ancona2007} is a statically
typed subset compiled to common runtimes by the PyPy project~\citep{rigo2006}. The tool
dafny-of-python~\citep{cheema2021} verifies a typed subset by translation to the Dafny
verifier~\citep{leino2010}. Each of these subsets is defined from scratch; \PurePy offers a formally defined
core on which future subsets of this kind can be built.

\subsubsection{Functional dialects}

\citet{sunderraman2025} defines a functional subset of Python for introductory courses which omits statements
such as loops and conditionals; \PurePy encloses more of the language by supporting conditional statements within
a functional discipline. Related efforts
sit outside the subset discipline. Coconut\footnote{\url{https://coconut-lang.org}} adds pattern
matching, partial application and pipeline operators to Python and compiles to it.
Bend~\citep{bend2026} is a pure, linear language with Python-like syntax and
dependent types, in which the compiler checks proofs of stated laws so that generated code can be trusted without
being read. Within Python itself, JAX~\citep{bradbury2018}, the leading framework for numerical computation, applies
transformations such as differentiation and vectorisation to observationally pure Python functions. Functional
pipelines have likewise been proposed for scientific computation~\citep{zhang2024}. A recent proposal would add
deeply immutable objects to the language itself~\citep{johnson2025}.

\subsubsection{Typed dialects}

Static Python~\citep{lu2023} is a gradually typed Python dialect,
 enforcing type annotations at runtime. Codon~\citep{shajii2023} and
Mojo\footnote{\url{https://www.modular.com/mojo}} are statically typed Python-like languages compiled ahead-of-time for performance. Mojo adds ownership and aims to become a superset of Python. \PurePy mandates typing,
requiring annotations and excluding \pyinline{Any}; as a subset, \aPurePy program is well-typed Python and runs
unchanged on any Python implementation.

\subsection{Formal semantics of Python}

Several works formalise Python itself: an embedding~\citep{guth2013} in the $\mathbb{K}$
framework~\citep{rosu2010}, a structural operational semantics~\citep{kohl2021}, a reduction of much of the
language to a core calculus~\citep{politz2013}, an executable semantics aimed at optimising
compilers~\citep{melancon2023}, and a skeletal semantics of a fragment of Python~\citep{andrieux2024}. These formalisations
describe Python behaviour, or of part of it, \emph{as is}. \PurePy instead prescribes a subset, excluding
behaviour that is hard to reason about and defining a functional semantics for that subset, shown to be
operationally equivalent to Python's imperative semantics. \PurePy, like Clight~\citep{blazy2009} and
CakeML~\citep{kumar2014}, is a subset meant to be programmed in, and the reference implementation is generated
from the mechanised semantics.

\section{Conclusions and future work}
\label{sec:conclusion}

\PurePy is already expressive enough to serve as the common core of two of our own research languages for scientific
computing (\secref{purepy-projects}), and our experimental study suggests that capable models produce correct
\PurePy solutions on most problems (\secref{evaluation}). Our study also suggests that performance is harder to
obtain as Python implementations are not optimised for purity. Recursion in
place of loops is slow under CPython and exceeds its recursion limit on large inputs, so correct \PurePy solutions
can be two or three times slower than Python solutions. Ruling out loops and in-place update entirely is
therefore likely to be unrealistic for a more performant future version of \PurePy.

We therefore anticipate extending the \PurePy dynamic semantics and type system so that selected functions may use
local mutation, provided they can be verified statically to be observationally pure.
This would allow \PurePy libraries to implement key operations efficiently and \PurePy programs to take advantage
of platforms such as JAX~\citep{bradbury2018}, which are designed around pure functions in this sense.

We also plan to extend the scope of the specification substantially, so that the residual excluded features are mostly
excluded by design. Scientific computing in Python rests on libraries such as NumPy and Pandas; both have substantial
mutation-free subsets, which we have begun to formalise as \PurePy libraries. Support for Python~3.14 is planned pending
adoption by GraalPy, which remains on 3.12. Other priority features include exceptions and general-purpose classes, which
provide the standard extension points of Python.

\section*{AI Use}

The AI coding agent Claude Code was used to draft and maintain technical LaTeX definitions, the conformance suite, the
Isabelle/HOL mechanisation and the evaluation pipeline. All AI-generated content was subject to multiple
rounds of human auditing and review before being incorporated.

% End of the text counted against the page limit
\label{references}
\clearpage
\section*{Data-Availability Statement}

The artifact will be submitted for artifact evaluation and archived with a DOI. It comprises:
\begin{itemize}
\item \PurePy specification, version \versionstring
\item Isabelle/HOL mechanisation of the static and dynamic semantics, release \mechanisationVersion
\item reference interpreter and type checker generated from the mechanisation
\item conformance suite
\item evaluation pipeline and result files of \secref{evaluation}
\item interactive playground
\end{itemize}
\ifdefined\anonmode
The specification is included in the supplementary material as \filename{spec.pdf}, and the mechanisation under
\filename{mechanisation/}, with the conformance suite as a Python wheel; the build of the mechanisation generates
the reference type checker and interpreter. The playground is at \url{\siteurl}.
\else
The specification is published at \url{\specurl}, the mechanisation as release v\mechanisationVersion{} of
\url{https://github.com/purepy-org/isabelle-purepy}, with the reference interpreter and type checker as a Python wheel
attached to the release, and the conformance suite as a Python wheel attached to release v\versionstring{} of
\url{https://github.com/purepy-org/purepy-spec}; the playground is at \url{\siteurl}.
\fi

\bibliographystyle{ACM-Reference-Format}
\bibliography{paper/zotero-export,paper/additional-refs}

\end{document}